\documentclass[preprint,12pt]{elsarticle}
\usepackage[version=4]{mhchem}
\usepackage{mathtools}
\usepackage{graphicx}
\usepackage{float}
\usepackage{dcolumn}
\usepackage{bm}
\usepackage{color}
\usepackage[table,xcdraw,dvipsnames]{xcolor}
\usepackage{multirow}
\usepackage{array}
\usepackage{booktabs}
\usepackage{siunitx}[=v2]
\DeclareSIUnit{\rydberg}{Ry}
\usepackage[breaklinks]{hyperref}
\usepackage{amssymb}
\usepackage{amsmath}
\usepackage{fullpage}
\usepackage{diffcoeff}
\usepackage{fvextra}
\usepackage{csquotes}
\usepackage{needspace}
\definecolor{ivory}{RGB}{255,255,240}
\input{code/borland-style.tex}
\usepackage{etoolbox}
\usepackage{flafter}
\usepackage{placeins}
\usepackage[normalem]{ulem}
\usepackage{xurl}

\renewcommand{\Im}{\operatorname{Im}}
\renewcommand{\Re}{\operatorname{Re}}

\DeclareMathOperator*{\Tr}{Tr}

\DeclarePairedDelimiter{\bra}{\langle}{\rvert}
\DeclarePairedDelimiter{\ket}{\lvert}{\rangle}

\DeclarePairedDelimiter{\pqty}{(}{)}
\DeclarePairedDelimiter{\bqty}{[}{]}
\DeclarePairedDelimiter{\vqty}{\vert}{\vert}
\DeclarePairedDelimiter{\Bqty}{\lbrace}{\rbrace}
\DeclarePairedDelimiterX{\braket}[2]{\langle}{\rangle}{#1\,\delimsize\vert\,\mathopen{}#2}
\DeclarePairedDelimiterX{\mel}[3]{\langle}{\rangle}{#1\,\delimsize\vert\,\mathopen{}#2\,\delimsize\vert\,\mathopen{}#3}
\DeclarePairedDelimiter{\norm}{\|}{\|}

\newcounter{bla}

\journal{Computer Physics Communications}

\makeatletter
\patchcmd{\pprintMaketitle}{\normalsize\elsauthors}{\includegraphics[width=36mm]{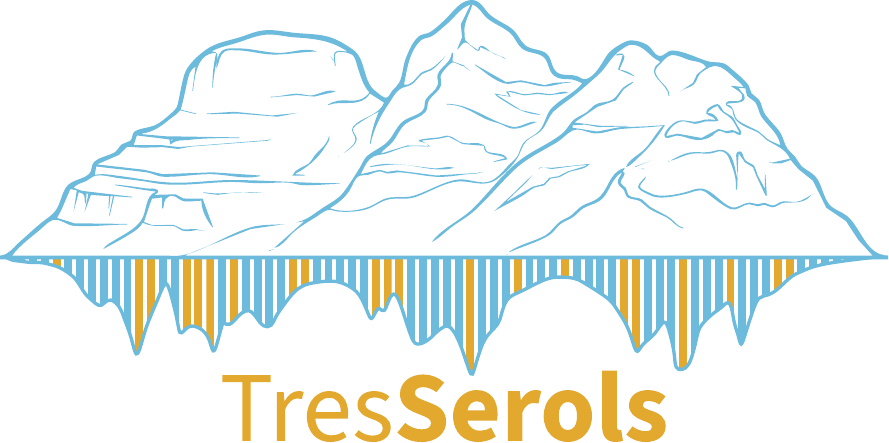}\par\vskip8pt\normalsize\elsauthors}{}{\PackageError{TresSerols-arXiv}{Cannot insert title logo}{Check the elsarticle title layout.}}
\patchcmd{\pprintMaketitle}{\Large\@title\par\vskip18pt}{\Large\@title\par\vskip9pt}{}{\PackageError{TresSerols-arXiv}{Cannot adjust title spacing}{Check the elsarticle title layout.}}
\patchcmd{\pprintMaketitle}{\footnotesize\itshape\elsaddress\par\vskip36pt}{\footnotesize\itshape\elsaddress\par\vskip12pt}{}{\PackageError{TresSerols-arXiv}{Cannot adjust address spacing}{Check the elsarticle title layout.}}
\makeatother

\begin{document}
\begin{frontmatter}



\title{\textsc{TresSerols}: High-Fidelity Band Integration for Densities of States, Green's Functions, and Phonon Scattering}


\author[zaragoza]{Jesús Carrete\corref{author}}
\author[berlin]{Martí Raya-Moreno}

\cortext[author] {Corresponding author.\\\textit{E-mail address:} jcarrete@unizar.es}
\address[zaragoza]{\textit{Instituto de Nanociencia y Materiales de Aragón, CSIC-Universidad de Zaragoza, 50009 Zaragoza, Spain}}
\address[berlin]{Department of Physics and CSMB, Humboldt-Universität zu Berlin, 12489 Berlin, Germany}

\begin{abstract}
Densities of states and Green's functions connect band structures to thermodynamics, transport and scattering. Computing them accurately often requires dense reciprocal-space grids, even when band velocities are available. Conventional tetrahedron integration leaves these velocities unused and gives the wrong phonon Debye limit on every finite mesh. We present \textsc{TresSerols}, an open-source library that uses band values and velocities to obtain accurate spectral quantities from coarse grids without artificial smearing. Its general per-band engine constructs local tricubic Hermite interpolants to capture band curvature. Octree subdivision identifies regions where analytic line integration can be combined with numerical transverse quadrature, allowing both parts of the retarded Green's function to be evaluated directly, without a numerical Hilbert transform. For phonons, fixed-size matrix models treat neighbouring bands jointly and incorporate acoustic behaviour near $\Gamma$. Dedicated treatments for layers and wires recover the low-frequency behaviour of flexural modes. Projected spectra, real-space Green's matrices and reusable integration weights support thermodynamics and isotope, defect and three-phonon scattering. For neutral carbon substitution in BAs, a $16^3$ grid reproduces an independent scattering-rate reference within \SI{0.2}{\percent} across the tested low-frequency interval, where tetrahedron integration of squared frequencies substantially underestimates the rates. Three-phonon phase spaces also converge on markedly coarser grids than calculations using adaptive Gaussian broadening. Electronic examples for silicon and iron demonstrate improvements in densities of states, transport distributions and occupied-state observables. A C++ implementation with Python, C and Fortran interfaces supports integration into electronic-structure and lattice-dynamics software.

   \end{abstract}
\end{frontmatter}
\clearpage

\section{Introduction}
\label{sec:introduction}

Phonon calculations routinely supply frequencies, eigenvectors, and group velocities on regular reciprocal-space grids. Spectral integration usually makes less use of these data than it could: conventional tetrahedron methods interpolate band values linearly and leave the velocities unused. Dense meshes compensate for the lost curvature, but they are an expensive basis for calculations involving eigenvector products or pairs of phonon wavevectors. Moreover, on any finite mesh, the tetrahedron method gives an incorrect low-frequency limit for the acoustic density of states. \textsc{TresSerols} uses values and derivatives together to obtain accurate densities of states (DOS), retarded Green's functions, and scattering weights from coarse input grids.

The DOS is often an intermediate representation for thermodynamics and transport. Integrating it against energy-dependent kernels gives occupations, chemical potentials, internal energies, and heat capacities. Accuracy in the part selected by that kernel matters more than the appearance of the complete spectrum: a semiconductor's band edge controls dilute carriers, while the acoustic DOS controls low-temperature phonon thermodynamics. In three dimensions, an error in the Debye coefficient propagates directly into the coefficient of the $T^3$ heat capacity. In a stress-free harmonic layer, quadratic flexural modes instead have a non-vanishing DOS at zero frequency, with important consequences for scattering~\cite{lindsay2010,lindsay2014}. Calculations of impurity levels and repeated scattering by defects require both the real and imaginary parts of the Green’s function~\cite{koster1954,economou2006}.

The tetrahedron method~\cite{jepsen1971,lehmann1972,lambin1984} is attractive because its integrals are analytic and require no artificial broadening. The Bl\"ochl correction improves occupied-state integrals, while optimized tetrahedra reduce curvature errors using additional band values~\cite{bloechl1994,kawamura2014}. Higher-order interpolation has also been developed from values alone~\cite{macdonald1979,methfessel1983,boon1986,wiesenekker1988,wiesenekker1991,zaharioudakis2004}. The kernel polynomial method evaluates Chebyshev expansions through matrix--vector products rather than diagonalization, making it effective for large sparse or disordered systems~\cite{weisse2006}. For periodic phonons, these expansions act on the dynamical matrix: integration over wavevectors remains necessary, explicitly or through the discrete wavevectors of a finite periodic supercell. The finite expansion and reconstruction kernel also impose spectral broadening, whose convergence must be assessed together with the wavevector sampling.

For integration from sampled bands, derivatives provide additional local information. They are available in phonon calculations and in electronic workflows that calculate momentum or velocity matrix elements. Band derivatives also underpin adaptive smearing, where velocities and grid spacings determine local broadening widths~\cite{yates2007,li2012}. Examples include phonon scattering in \textsc{ShengBTE}~\cite{li2014} and electronic spectra in \textsc{PAOFLOW}~\cite{buongiornonardelli2018}. A different use of band derivatives is to constrain a Fourier interpolation of electronic bands, as in \textsc{BoltzTraP2}~\cite{madsen2018}. \textsc{TresSerols} instead constructs local Hermite interpolants and integrates their curved isosurfaces directly, without replacing the delta function by a finite-width kernel.

Retaining curvature makes the integrals harder. Our strategy is heavily inspired by Robert Saye's quadrature for implicitly defined domains~\cite{saye2015,saye2022}: recursive subdivision identifies regions with a monotonic coordinate, allowing dimension reduction. The specialization to polynomial bands permits analytic line integration, including principal values; numerical transverse quadrature resolves changes in the isosurface geometry. The general per-band engine needs no interpolated matrix whose size grows with the system. Its phonon extensions exploit additional information about the vibrational spectrum through models of small groups of bands. Isolated pairs near band contacts are treated jointly in $2\times2$ blocks, while a $3\times3$ model incorporates the known long-wavelength behaviour of the three acoustic branches near $\Gamma$. The latter resolves low-frequency isosurfaces and their polarization even when the surfaces lie entirely between input nodes, supplying the spectral information needed for thermodynamics and scattering.

The examples below assess how accurately \textsc{TresSerols} resolves spectra from coarse input grids without a broadening parameter. Bulk-silicon spectra quantify accuracy per input point; independent acoustic references test limits that dense uniform grids cannot establish. Neutral carbon substitution in \ce{BAs} carries this accuracy through to a nonperturbative scattering rate. Three-phonon weights improve mode-resolved convergence inside \textsc{ShengBTE}, and layer and nanotube examples test flexural branches. The same per-band engine also improves electronic DOS, transport distributions, and occupied-state observables. The electronic examples include both a common \textsc{BoltzTraP2} band fit and direct ferromagnetic-iron DFT data, separating integration accuracy from the choice of an electronic interpolator.

\textsc{TresSerols} is a C++ library with Python, C, and Fortran interfaces. Its flexible input conventions support integration into a broad range of electronic-structure and lattice-dynamics workflows. The examples in this article illustrate that flexibility through direct use with \textsc{Phonopy} and \textsc{BoltzTraP2}, analysis of \textsc{VASP} output, and replacement of energy-shell integration in \textsc{ShengBTE}~\cite{togo2023,madsen2018,kresse1996,li2014}. Models and DFT settings are collected in \mbox{\ref{app:models}}; the supplementary material adds detailed derivations, extended comparisons, and independent-reference protocols.

\section{Quantities and the general integration engine}
\label{sec:general-engine}
\subsection{Input data and normalization}
\label{sec:inputs-normalization}

Let $\bm{u}$ denote reduced reciprocal coordinates, $\bm{q}=\sum_j u_j\bm{b}_j$, with direct ($\bm{a}_i$) and reciprocal ($\bm{b}_j$) lattice vectors related by $\bm{a}_i\cdot\bm{b}_j=2\pi\delta_{ij}$. We integrate over one periodic reciprocal cell using the normalized measure $\dl{\mu}=\dl{u_1,u_2,u_3}=\Omega_c\dl{q_1,q_2,q_3}/\pqty*{2\pi}^3$, where $\Omega_c$ stands for the unit-cell volume, so each band contributes one state per cell. In reduced dimensions the measure includes only the periodic directions. Spin multiplicities are explicit.

The index $b$ labels a band at a given wavevector; a complete phonon mode is denoted by $\lambda=\pqty*{\bm{u},b}$. The per-band engine takes band values and reduced-coordinate gradients on a uniform periodic grid, with no duplicated boundary nodes. Shifted grids are allowed~\cite{monkhorst1976}. For electronic energies $E_b$, $\diffp{E_b}{u_j}=\hbar\bm{b}_j\cdot\bm{v}_b$, where $\bm{v}_b$ is the group velocity and $\hbar$ is the reduced Planck constant. For phonon angular frequencies $\omega_b$, the interpolated variable is $W_b=\omega_b^2$, with $\diffp{W_b}{u_j}=2\omega_b\bm{b}_j\cdot\bm{v}_b$.

\subsection{Spectral quantities}
\label{sec:calculation-paths}

Write $E_b\pqty*{\bm{u}}$ for a band's dispersion in the chosen spectral variable, which is energy for electrons and squared angular frequency for phonons, and $E$ for the query value. The integrated state count $N$, DOS $g$, and retarded trace Green's function $G$ are~\cite{economou2006}
\begin{equation}
  \begin{aligned}
    N\pqty*{E}&=\sum_b\int\Theta\pqty*{E-E_b\pqty*{\bm{u}}}\dl{\mu},\\
    g\pqty*{E}&=\diff{N}{E}=\sum_b\int\delta\pqty*{E-E_b\pqty*{\bm{u}}}\dl{\mu},\\
    G\pqty*{E}&=\sum_b\int\frac{\dl{\mu}}{E+i0^+-E_b\pqty*{\bm{u}}}
       =\operatorname{PV}\sum_b\int\frac{\dl{\mu}}{E-E_b}-i\pi g\pqty*{E}.
  \end{aligned}
  \label{eq:scalar-count-dos}
\end{equation}
Here $\Theta$ is the Heaviside step function, $\delta$ is the Dirac delta, PV denotes the Cauchy principal value, and $i0^+$ denotes the limit of a positive imaginary part, specifying the retarded response. All wavevector integrals use the reciprocal cell and normalization defined above. The DOS path returns $N$ and $g$; the Green's-function path evaluates both parts of $G$ directly, without a numerical Hilbert transform. The DOS path avoids principal-value work.

The coarea formula expresses a spectral integral as an integral over the constant-energy surface $\Sigma_b\pqty*{E}=\Bqty*{\bm{u}:E_b\pqty*{\bm{u}}=E}$~\cite{federer1996}. For a regular value of $E$ and a band-dependent weight $A_b$, the coarea formula reads
\begin{equation}
  g_A\pqty*{E}=\sum_b\int A_b\pqty*{\bm{u}}\delta\pqty*{E-E_b\pqty*{\bm{u}}}\dl{\mu}
    =\sum_b\int_{\Sigma_b\pqty*{E}}\frac{A_b\pqty*{\bm{u}}}{\norm*{\nabla_{\bm{u}}E_b}}\dl{S_{\bm{u}}}.
  \label{eq:coarea-spectral}
\end{equation}
The surface measure $\dl{S_{\bm{u}}}$ and gradient both refer to reduced-coordinate Euclidean space; in two dimensions the surface becomes a contour, and in one dimension the integral becomes a sum over crossing points. Choosing $A_b=1$ recovers the DOS. The inverse gradient explains why slowly dispersing regions carry large spectral weight. At critical energies, where this regular-surface expression can become singular, the spectral definitions in Eq.~\eqref{eq:scalar-count-dos} still apply. The equivalent energy-integration form is
\begin{equation}
  \sum_b\int A_b\pqty*{\bm{u}}F\pqty*{E_b\pqty*{\bm{u}}}\dl{\mu}
      =\int g_A\pqty*{\epsilon}F\pqty*{\epsilon}\dl{\epsilon}.
  \label{eq:coarea-energy}
\end{equation}
Thus one weighted spectrum can serve different occupation or temperature kernels $F$. For $A_b=1$, the kernel $F\pqty*{\epsilon}=\pqty*{E+i0^+-\epsilon}^{-1}$ gives the trace Green's function. Local parameterizations of the same surfaces underlie the line and transverse integrations below.

For stable phonons the Green's function is queried in $W$, whereas the DOS interface accepts angular frequency and returns
\begin{equation}
  N_\omega\pqty*{\omega}=N_W\pqty*{\omega^2},\qquad
  g_\omega\pqty*{\omega}=2\omega g_W\pqty*{\omega^2}
       =-\frac{2\omega}{\pi}\Im G\pqty*{\omega^2}.
  \label{eq:phonon-dos-conversion}
\end{equation}
Imaginary frequencies, customarily represented by negative numbers, use $W=\omega\vqty*{\omega}$ and Jacobian $2\vqty*{\omega}$.

For phonons, the heat-capacity kernel is $k_{\mathrm{B}}x^2e^x/\pqty*{e^x-1}^2$, with $x=\hbar\omega/\pqty*{k_{\mathrm{B}}T}$, Boltzmann constant $k_{\mathrm{B}}$, and temperature $T$. In three dimensions, the low-frequency acoustic DOS $g_\omega\sim B_{\mathrm{D}}\omega^2$ determines the Debye coefficient $B_{\mathrm{D}}$ and the low-temperature heat capacity,
\begin{equation}
  C_V\sim\frac{4\pi^4}{15}B_{\mathrm{D}}k_{\mathrm{B}}\pqty*{\frac{k_{\mathrm{B}}T}{\hbar}}^3.
  \label{eq:debye-heat-capacity}
\end{equation}
Polarization or velocity dependence requires weighted spectra.

For velocity-dependent quantities, the library provides the transport DOS, the symmetric tensor
\begin{equation}
  M_{ij}\pqty*{E}
    =\sum_b\int_{\mathrm{BZ}}
        \diffp{E_b}{u_i}\diffp{E_b}{u_j}
        \delta\pqty*{E-E_b\pqty*{\bm{u}}}\dl{\mu},
  \label{eq:velocity-dos}
\end{equation}
in one, two, and three dimensions. It is evaluated at the quadrature points of $g$, with the gradient at each point taken from the Hermite model introduced below. With the direct-lattice vectors as the rows of $\bm{L}$, the Cartesian tensor of wavevector derivatives is $\bm{L}^{\mathsf{T}}\bm{M}\bm{L}/\pqty*{2\pi}^2$. Electronic physical velocity products require an additional factor $1/\hbar^2$. For stable phonons at $\omega>0$, Eq.~\eqref{eq:phonon-dos-conversion} gives $\bm{M}_\omega\pqty*{\omega}=\bm{M}_W\pqty*{\omega^2}/\pqty*{2\omega}$. If relaxation times depend on each mode only through its frequency, the Cartesian tensor can be integrated against the modal heat capacity and relaxation time. In three dimensions, division by $\Omega_c$ then gives the lattice thermal conductivity in the relaxation-time approximation. Section~\ref{sec:electronic-bands} applies the electronic analogue.

\subsection{Hermite interpolation}
\label{sec:hermite}
\label{sec:octree}

In each three-dimensional cell, local coordinates $\bm{x}\in\bqty*{0,1}^3$ give a tricubic polynomial
\begin{equation}
  P\pqty*{\bm{x}}=\sum_{i,j,k=0}^{3}c_{ijk}x_1^i x_2^j x_3^k.
  \label{eq:tricubic-patch}
\end{equation}
The $64$ coefficients are fixed by values, first derivatives, and mixed derivatives at the eight corners. Mixed derivatives are estimated with periodic centred finite differences. Cell-local derivatives include the appropriate grid-spacing factors. For smooth bands, the resulting values are fourth-order accurate in the mesh spacing and gradients are third-order accurate. Shared corner data make the band and its gradient continuous across cell faces. Curvature is retained locally, without a global Fourier fit or additional evaluations between nodes (Fig.~\ref{fig:engine}).

\subsection{Reduction to line integrals}

Even with a tricubic interpolant, integrating over the implicitly defined, curved isosurfaces remains a demanding numerical problem. Integrating out one coordinate first gives a practical form of the coarea formula. For a grid cell $C$ with reduced-coordinate side lengths $h_1,h_2,h_3$, the transformation to the unit cube gives $\dl{\mu}=J_C\dl{x_1,x_2,x_3}$, where $J_C=h_1h_2h_3$. Write $P\pqty*{x_1;\bm{y}}$ for the interpolant of one band $b$ in this cell, with transverse coordinates $\bm{y}=\pqty*{x_2,x_3}$. Its DOS contribution is
\begin{equation}
  \begin{aligned}
    g_{Cb}\pqty*{E}
      &=J_C\int_{\bqty*{0,1}^2}\bqty*{\int_0^1\delta\pqty*{E-P\pqty*{x_1;\bm{y}}}\dl{x_1}}\dl{x_2,x_3}\\
      &=J_C\int_{\bqty*{0,1}^2}\sum_i\frac{1}{\vqty*{\diffp{P}{x_1}[x_1=x_{1,i}]}}\dl{x_2,x_3}.
  \end{aligned}
  \label{eq:cell-dos-reduction}
\end{equation}
For fixed $\bm{y}$, the sum runs over the simple crossings $x_{1,i}\pqty*{\bm{y}}\in\pqty*{0,1}$ satisfying $P\pqty*{x_{1,i};\bm{y}}=E$. Boundary crossings are understood through limiting values. Let $\ell_E\pqty*{\bm{y}}$ denote the total length of the portions of $x_1\in\bqty*{0,1}$ on which $P\pqty*{x_1;\bm{y}}<E$. The corresponding count and retarded Green's-function contributions are
\begin{equation}
  \begin{aligned}
    N_{Cb}\pqty*{E}
      &=J_C\int_{\bqty*{0,1}^2}\ell_E\pqty*{\bm{y}}\dl{x_2,x_3},\\
    G_{Cb}\pqty*{E}
      &=-i\pi g_{Cb}\pqty*{E}\\
      &\quad+J_C\int_{\bqty*{0,1}^2}\bqty*{\operatorname{PV}\int_0^1\frac{\dl{x_1}}{E-P\pqty*{x_1;\bm{y}}}}\dl{x_2,x_3}.
  \end{aligned}
  \label{eq:cell-count-green-reduction}
\end{equation}
Summing these contributions over all grid cells and bands gives the interpolated $N$, $g$, and $G$ of Eq.~\eqref{eq:scalar-count-dos}. If the interpolated band lies below $E$ throughout a cell, that cell contributes $J_C$ to the cumulative state count for that band. The cell volumes sum to one.

These line integrals are simpler when $\diffp{P}{x_1}$ has one sign and is bounded away from zero throughout the box. Each line then intersects a given isosurface at most once, and its inverse-derivative weight remains finite. This condition need not hold throughout a grid cell, so the cell is subdivided as necessary and the integration axis chosen locally.

\subsection{Geometric subdivision and choice of integration axis}

A box is accepted if a partial derivative of $P$ has one strict sign throughout it. This gives the height-function representation used in Saye's dimension reduction~\cite{saye2015,saye2022}. To test the sign, the patch and its derivatives are expressed in the Bernstein basis. The basis functions are nonnegative and sum to one, so each polynomial's value lies between the smallest and largest coefficients throughout the box~\cite{farouki1988}. Among the certified directions, we choose the one with the largest guaranteed minimum magnitude of the derivative. If no axis can be certified the box is subdivided into eight children, whose coefficients follow from those of the parent by repeated midpoint averaging---\textit{i.e.} de Casteljau subdivision~\cite{farin2002}. Subdivision stops at a maximum depth (six by default); the remaining uncertified leaves are treated as described below.

This certification process establishes the monotonicity of accepted boxes. At the depth limit, residual uncertified leaves use midpoint samples to construct a continuous, piecewise-linear spectral density. Its cumulative integral, value, and analytic principal value supply the residual count, DOS, and real Green's function. This local approximation is tested by increasing depth; certified regions retain their direct line integration. No global broadening width is ever prescribed.

This procedure is heavily inspired by Robert Saye's work and his \textsc{Algoim} library~\cite{algoim}. The routines for restricting Bernstein polynomials to sub-boxes and computing their derivative coefficients are adapted from \textsc{Algoim} and distributed under its BSD-style licence, but \textsc{Algoim} is not a build or runtime dependency. \textsc{Algoim}'s general level-set integrator uses longest-axis binary bisection; our octree halves all three local coordinates together, preserving the reference-cell shape and providing a common refinement scale in all directions.

Saye's polynomial quadrature resolves multivalued isosurfaces through projected boundaries, discriminants, and resultants~\cite{saye2022}. Here we favour an energy-independent subdivision reusable across spectral queries, avoiding the degree growth of elimination polynomials for the effective matrix blocks. We evaluate the line integrals analytically, including their Cauchy principal values, and split the transverse integration domain at crossings and turning points.

\subsection{Line integration and transverse quadrature}
\label{sec:line-integrals}
\label{sec:transverse}

Along the certified coordinate, $P$ is a cubic $A\pqty*{x;\bm{y}}$, where $\bm{y}$ denotes the transverse coordinates. Certification reduces the crossing sum in Eq.~\eqref{eq:cell-dos-reduction} to at most one term per line. If $A\pqty*{x_*}=E$ has a root between the endpoints $\ell$ and $r$, the line's DOS contribution is
\begin{equation}
  L_g\pqty*{E;\bm{y}}=\frac{1}{\vqty*{\diff{A}{x}[x=x_*]}}.
  \label{eq:line-count-dos}
\end{equation}
Otherwise, the DOS contribution vanishes. The count contribution is the length of the portion of the line where the interpolated band lies below $E$. Transverse integration with the appropriate cell-volume factor gives the contributions in Eqs.~\eqref{eq:cell-dos-reduction} and~\eqref{eq:cell-count-green-reduction}. Thus the DOS is evaluated directly at the requested energy. For distinct roots $z_\nu$ of $A-E$, partial fractions give the principal value
\begin{equation}
  L_G=-\Re\sum_\nu\frac{1}{\diff{A}{x}[x=z_\nu]}
       \log\pqty*{\frac{r-z_\nu}{\ell-z_\nu}}.
  \label{eq:line-principal-value}
\end{equation}
The two endpoint values determine whether a crossing exists. Cardano's formula supplies the complex roots needed by the principal-value kernel, with additional refinement for close roots and limiting expressions for nearly coincident poles. Safeguarded Newton iteration refines the real crossing within its bracket. The imaginary part is assembled as $-\pi g$, avoiding logarithm-branch ambiguities. Smooth off-spectrum lines use a bounded Gauss rule instead of roots and logarithms.

Analytic line integration leaves transverse integrands whose behaviour changes when an isosurface crosses an end face or develops a turning point. A fixed quadrature over that changing domain can produce spurious oscillations in the spectrum even when every line integral is accurate. We therefore partition the transverse plane at face crossings and turning points. Regular intervals use Gauss--Legendre quadrature directly; intervals ending at a singularity use a graded change of variable, concentrating nodes where the integrand varies most rapidly. This selective treatment preserves the accuracy of the plain rule on smooth pieces.

Nearby singularities outside the integration region also require attention. A turning point just beyond a face can make the DOS weight vary sharply even though the band is certified monotonic inside the box. The real Green's function can likewise vary sharply where the DOS vanishes locally. Exterior turning points and nearby real or complex roots of the end-face polynomials therefore guide local grading and additional changes of variable. Increasing the maximum octree depth refines uncertified regions, but does not change the quadrature on already certified leaves. The supplementary material describes the transformations, coincident-event handling, and independent quadrature controls (Secs.~\ref{S-sec:octree}--\ref{S-sec:transverse} and~\ref{S-app:scalar-oracle}).

\begin{figure*}[tbp]
  \centering
  \includegraphics[width=\textwidth]{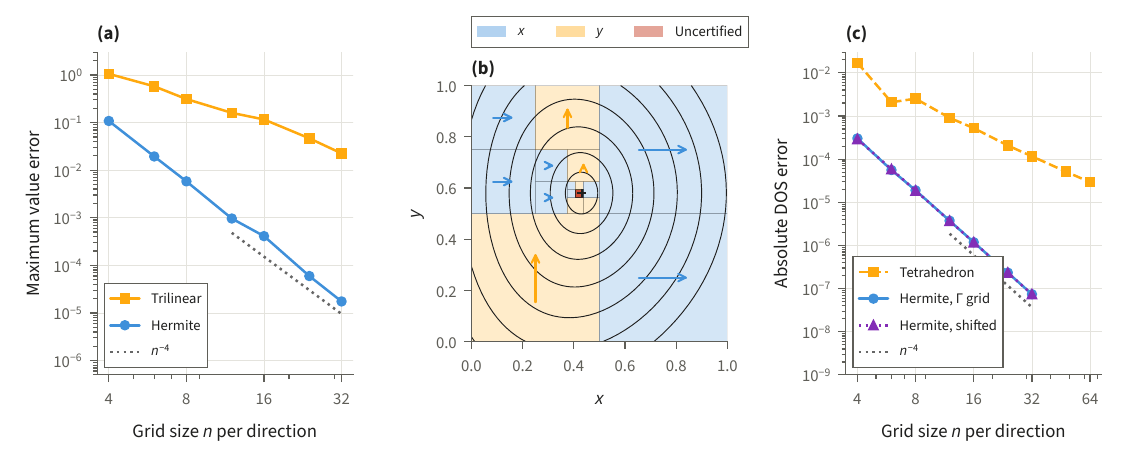}
  \caption{Illustrative results from the per-band engine. (a) Value-interpolation errors for the smooth periodic test band specified in Supplementary Sec.~\ref{S-sec:hermite}. (b) Two-dimensional illustration of local subdivision: fill and arrows identify certified monotonic directions; red marks the unresolved region. (c) DOS convergence at $E=2$ for $E=4\sum_a\sin^2\pqty*{\pi u_a}$, against an independent convolution reference.}
  \label{fig:engine}
\end{figure*}

For a query outside a cell or leaf's Bernstein range enclosure, that region contributes zero DOS, and its count contribution is either zero or its full normalized volume per band. At sufficient separation, the resolvent is smooth enough to integrate directly over the volume, bypassing line integration. An analytic error bound on a product of Bernstein ellipses selects a tensor Gauss--Legendre rule, with at most $32$ nodes per axis~\cite{trefethen2019}. This avoids the sampled spectral approximation for sufficiently separated queries on unresolved leaves. The same rule can integrate whole scalar cells on the Green's-function path when that treatment is cheaper than leaf quadrature. If the bound cannot be met with an available rule, the usual leaf treatment is retained.

\section{Phonon-specific models and projected quantities}
\label{sec:phonon-refinements}
\subsection{Periodic gauge and dynamical-matrix conventions}
\label{sec:periodic-gauge}

Phonon eigenvectors depend on which part of the Bloch phase is included in their definition. Let $\bm{n}$ label a direct-lattice translation in integer coordinates and $\bm{r}_\kappa$ the reduced position of atom $\kappa$ within the input unit cell. For wavevector $\bm{u}$ in reduced reciprocal coordinates, the displacement pattern can be written with a cell phase $e^{2\pi i\bm{u}\cdot\bm{n}}$ or with an atomic-position phase $e^{2\pi i\bm{u}\cdot\pqty*{\bm{n}+\bm{r}_\kappa}}$. The corresponding mass-weighted dynamical matrices are
\begin{equation}
  \begin{aligned}
    D^{\mathrm{P}}_{\kappa a,\kappa' b}\pqty*{\bm{u}}
      &=\sum_{\bm{n}}C_{\kappa a,\kappa' b}\pqty*{\bm{n}}
          e^{2\pi i\bm{u}\cdot\bm{n}},\\
    D^{\mathrm{A}}_{\kappa a,\kappa' b}\pqty*{\bm{u}}
      &=\sum_{\bm{n}}C_{\kappa a,\kappa' b}\pqty*{\bm{n}}
          e^{2\pi i\bm{u}\cdot\pqty*{\bm{n}+\bm{r}_{\kappa'}-\bm{r}_\kappa}},
  \end{aligned}
  \label{eq:dynamical-matrix-gauges}
\end{equation}
where $C_{\kappa a,\kappa' b}\pqty*{\bm{n}}=\Phi_{\kappa a,\kappa' b}\pqty*{\bm{n}}/\sqrt{m_\kappa m_{\kappa'}}$, $\bm{\Phi}$ couples atom $\kappa$ in cell zero to atom $\kappa'$ in cell $\bm{n}$, and $a,b$ label Cartesian components. \textsc{ShengBTE} uses the cell-translation convention~\cite{li2014}, whereas \textsc{Phonopy} uses the atomic-position convention~\cite{togo2023}. The basis-position offsets distinguish the two conventions; the Fourier sign must also be consistent with the ordering of the force-constant indices.

Let $\bm{U}^{\mathrm{P}}$ and $\bm{U}^{\mathrm{A}}$ contain the orthonormal dynamical-matrix eigenvectors as columns in the two conventions. Writing $\bm{P}\pqty*{\bm{u}}$ for the diagonal matrix with entries $e^{2\pi i\bm{u}\cdot\bm{r}_\kappa}$ repeated over the Cartesian components gives
\begin{equation}
  \bm{D}^{\mathrm{P}}=\bm{P} \bm{D}^{\mathrm{A}}\bm{P}^\dagger,
  \qquad \bm{U}^{\mathrm{P}}=\bm{P} \bm{U}^{\mathrm{A}}.
  \label{eq:periodic-gauge-transformation}
\end{equation}
The frequencies are identical. For integer reciprocal translations $\bm{m}$, $\bm{D}^{\mathrm{P}}\pqty*{\bm{u}+\bm{m}}=\bm{D}^{\mathrm{P}}\pqty*{\bm{u}}$, while $\bm{D}^{\mathrm{A}}$ returns to itself only after the corresponding diagonal unitary transformation. We call the first representation the periodic gauge. It is the convention used in the classic symmetry analysis of lattice vibrations by Maradudin and Vosko~\cite{maradudin1968}, where reciprocal-space periodicity is central to treating normal modes and their symmetry at the Brillouin-zone boundary.

The periodic gauge ensures that the same isolated spectral subspace is represented at periodically identified grid nodes. It does not fix the arbitrary phases of individual eigenvectors, or the arbitrary rotations within a degenerate eigenspace. The local frame construction in Sec.~\ref{sec:touching-pairs} handles rotations within each jointly integrated subspace. For separately integrated bands, nodal weights are averaged over degenerate groups by default to address the basis dependence of projected quantities, as discussed in Sec.~\ref{sec:projected-greens}. Removing the atomic-position phases first is essential for a stencil that wraps across the boundary of the reciprocal cell and for the lattice-phase factors used in real-space Green's functions.

The phonon derivative input is $\bm{V}_j=\bm{U}^\dagger\pqty*{\diffp{\bm{D}}{u_j}}\bm{U}$, with units of squared frequency per reduced coordinate. Its diagonal gives the band gradients; off-diagonal entries supply derivatives within an aligned subspace. Dynamical-matrix derivatives must be converted along with the eigenvectors. Define $\bm{V}_j^{\mathrm{A}}=\pqty*{\bm{U}^{\mathrm{A}}}^\dagger\pqty*{\diffp{\bm{D}^{\mathrm{A}}}{u_j}}\bm{U}^{\mathrm{A}}$ and let $\bm{X}_j$ be diagonal with entries $r_{\kappa j}$. Differentiating Eq.~\eqref{eq:periodic-gauge-transformation} gives, in the corresponding eigenbases,
\begin{equation}
  V^{\mathrm{P}}_{j,mn}=V^{\mathrm{A}}_{j,mn}
      +2\pi i\pqty*{W_n-W_m}
         \bqty*{\pqty*{\bm{U}^{\mathrm{A}}}^\dagger \bm{X}_j \bm{U}^{\mathrm{A}}}_{mn}.
  \label{eq:periodic-gauge-velocities}
\end{equation}
The correction vanishes on the diagonal, so band gradients and group velocities are unchanged. Its off-diagonal elements are needed for consistent derivatives of the effective blocks. The \textsc{Phonopy} adapter applies both transformations; the \textsc{ShengBTE} example constructs the matrix directly with cell-translation phases. All subsequent eigenvectors, matrix numerators, and velocity matrices use the same periodic convention.

The off-diagonal velocity data increasingly available for Wigner transport~\cite{simoncelli2022} are closely related to these derivatives. In a fixed phase convention, the reduced-coordinate velocity-operator elements are $v^{\mathrm{op}}_{j,mn}=V_{j,mn}/\pqty*{\omega_m+\omega_n}$ when the denominator is nonzero; diagonal elements give frequency gradients. The Wigner formulation uses the atomic-position convention for its physical transport operator. Imported velocity-operator components must therefore be expressed in reduced coordinates and multiplied by $\omega_m+\omega_n$ to recover $\bm{V}^{\mathrm{A}}_j$, then converted to the periodic gauge through Eq.~\eqref{eq:periodic-gauge-velocities}.

\subsection{Smooth subspaces at band contacts}
\label{sec:touching-pairs}

Sorted bands can have cusps at a contact even when the underlying dynamical matrix is smooth. For example, the smooth block $W_0\bm{I}_2+x\bm{\sigma}_z$ has sorted eigenvalues $W_0\pm\vqty*{x}$. A finite gap removes the cusp, but the bands can still vary rapidly over a wavevector interval smaller than the grid spacing. The pair model is therefore useful near close bands even where they do not touch. We interpolate the isolated pair's subspace~\cite{kato1995}, using the periodic gauge just defined. Local alignment handles the remaining phase and frame freedom.

For a pair, let $\bm{U}_B$ contain its two eigenvectors as columns. The reference frame $\bm{T}$ is this matrix evaluated at $\bm{x}=\pqty*{0,0,0}$, the origin of the cell's local unit-cube coordinates. The polar factor of $\bm{U}_B^\dagger\bm{T}$ gives a unitary rotation $\bm{Q}$ such that $\bm{F}=\bm{U}_B\bm{Q}$ is the closest frame to $\bm{T}$~\cite{higham1986}. In this frame,
\begin{equation}
  \bm{H}_B=\bm{Q}^\dagger\operatorname{diag}\pqty*{W_b,W_{b+1}}\bm{Q}
       =\frac{S\bm{I}_2+\bm{v}\cdot\bm{\sigma}}{2},\qquad
  W_\pm=\frac{S\pm\norm*{\bm{v}}}{2}.
  \label{eq:pair-pauli}
\end{equation}
Here $S$ is the trace, $\bm{\sigma}$ contains the three Pauli matrices, and the real vector $\bm{v}$ describes the splitting. The square root in $\norm*{\bm{v}}=\sqrt{\sum_a v_a^2}$ can produce sharp variation of the eigenvalues while $S$ and $v_a$ remain smooth. Hermite interpolation of those four components captures both contacts and narrow avoided crossings through smooth coefficients (Fig.~\ref{fig:pair-selection}a). The avoided-crossing example in Supplementary Sec.~\ref{S-sec:touching-pairs} makes the associated length scale explicit. The determinant $\det\pqty*{W\bm{I}_2-\bm{H}_B}$ is a polynomial of degree at most six along a line. The DOS path isolates real crossings directly. Principal-value integrals use partial fractions and complex roots found by Aberth iteration~\cite{aberth1973}. The iteration separates coincident root estimates to avoid false convergence. Bernstein inequalities test the monotonicity of the eigenvalue sheets. For uncertified blocks, all real crossings are included. Increasing the pair subdivision depth provides a quadrature convergence check.

Pair selection starts from nodes where the gap and its gradient indicate that the two bands approach closely on the grid scale. Connected groups extending across several cells define candidate regions. A pair is accepted only if it stays separated from other bands and spans a sufficiently consistent subspace over the neighbouring nodes used to construct the interpolant. Figure~\ref{fig:pair-selection}b shows how this check can return part of a candidate region to scalar interpolation. When candidates share a band in a cell, priority goes to the pair with the smallest minimum gap over its eight corners; further disjoint pairs remain eligible. Compact point contacts in three dimensions, rejected pairs, and bands left unassigned use the scalar engine (Fig.~\ref{fig:pair-selection}c). Every band in every cell receives one treatment, avoiding double counting. This procedure avoids classification by little-group irreducible representations, which we have found to be less reliable in our experiments. The detector and block quadrature are detailed in Supplementary Secs.~\ref{S-sec:pair-selection} and~\ref{S-sec:pair-integration}.

Supplying the matrices $\bm{V}_j$ gives the derivatives of the aligned block directly. With eigenvectors alone, pair gradients are estimated by finite differences of the aligned matrices. The three-dimensional acoustic model below requires both eigenvectors and velocity matrices.

\begin{figure*}[tbp]
  \centering
  \includegraphics[width=\textwidth]{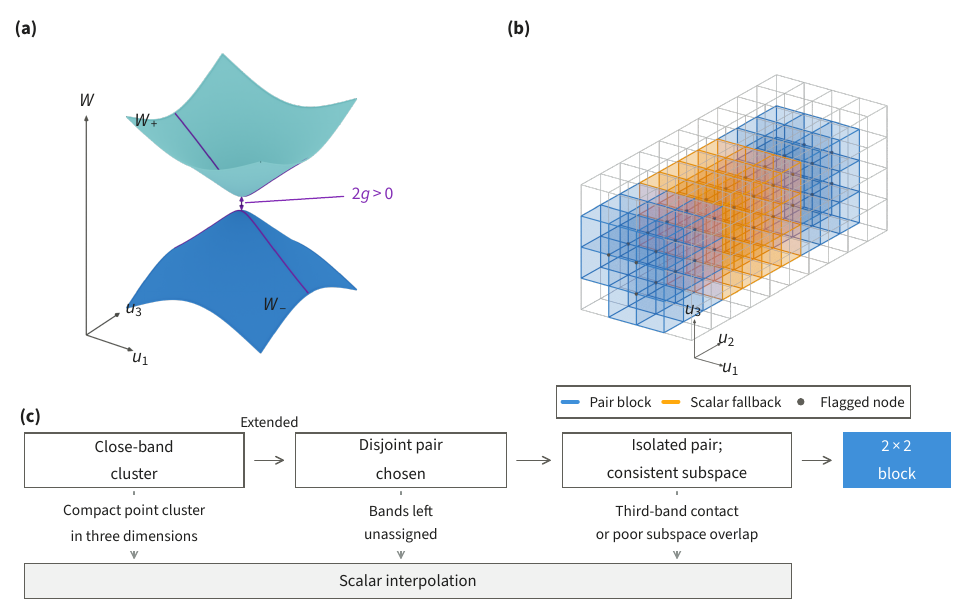}
  \caption{Selection of a two-band model in three dimensions. (a) Eigenvalue sheets of the periodic avoided-crossing model defined in Supplementary Sec.~\ref{S-sec:touching-pairs}, shown near one gap minimum. The purple section passes through the finite gap $2g$; no real contact is required. (b) Actual cell assignments on shifted $16^3$ inputs, showing a segment along $u_2$. Blue cells use the pair block; orange cells return to scalar interpolation because a rapid subspace rotation fails the overlap check. The eigenvalues are unchanged by that rotation. Dots mark flagged input nodes, and grey wireframes show ordinary scalar cells. (c) Selection logic with eigenvectors supplied, outside the dedicated acoustic region. Competing candidates are ordered by their smallest corner gap; unassigned bands and pairs failing the checks use scalar interpolation. The two-band treatment in a cell always replaces both scalar bands.}
  \label{fig:pair-selection}
\end{figure*}

\subsection{The acoustic origin and the Debye limit}
\label{sec:acoustic-gamma}

\begin{figure}
    \centering
    \includegraphics[width=\linewidth]{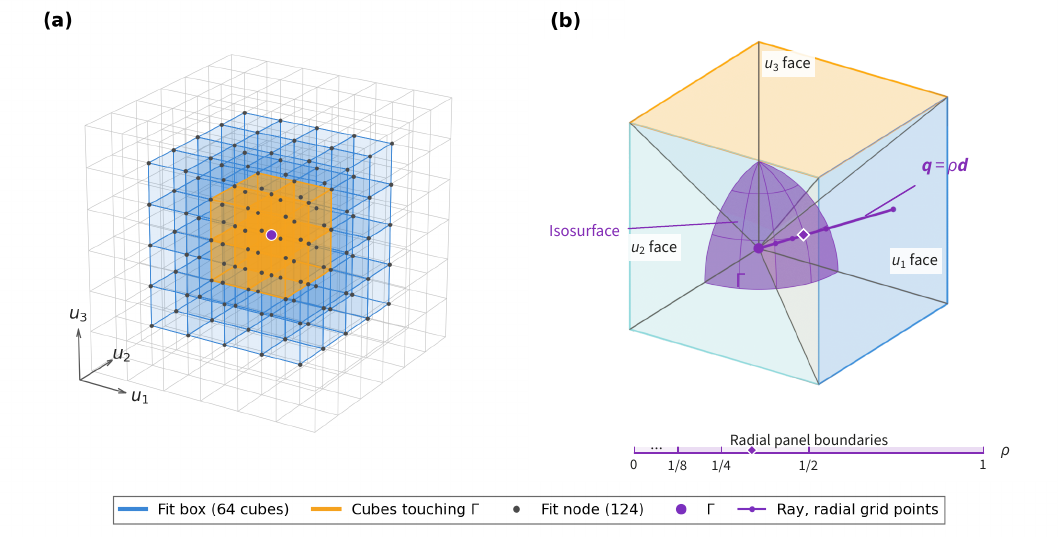}
    \caption{Treatment of the acoustic bands near $\Gamma$. (a)~The $5\times5\times5$ stencil around $\Gamma$: the $124$ other nodes (dots) determine the acoustic fit. The blue box contains the $64$ cubes within two grid steps of $\Gamma$, where the model replaces ordinary interpolation. The eight cubes touching $\Gamma$ (purple) are highlighted in orange. (b)~One of the eight octants, split into three pyramids with apex at $\Gamma$ and the coloured far faces as bases ($24$ pyramids in total). A purple ray intersects an illustrative spherical isosurface at the diamond. Circles mark radial panel boundaries, not additional input samples. The radial coordinate is normalized to $\rho=1$ at the far face. The inset shows the outer panels $\bqty*{2^{-k-1},2^{-k}}$; the remaining smaller panels include a final interval reaching the origin.}
    \label{fig:gamma-model}
\end{figure}

Near $\Gamma$, squaring removes the cone in frequency but does not make each sorted $W_s$ twice differentiable in an anisotropic solid. A low-frequency isosurface can also lie wholly between the first input nodes. The library fits the complete three-dimensional acoustic subspace, aligned to the mass-weighted rigid translations at $\Gamma$, by a small Hermitian polynomial matrix:
\begin{equation}
  \bm{H}_A\pqty*{\bm{q}}=\sum_{n=2}^{8}\bm{H}_A^{\pqty*{n}}\pqty*{\bm{q}},\qquad
  \bm{H}_A^{\pqty*{n}}\pqty*{t\bm{q}}=t^n\bm{H}_A^{\pqty*{n}}\pqty*{\bm{q}}.
  \label{eq:acoustic-polynomial}
\end{equation}
Omitting constant and linear terms enforces the translational acoustic limit. The eigenvalues of its quadratic term along a unit direction are the squared sound speeds, retaining anisotropy and polarization mixing. Values and velocity matrices on the supplied $5\times5\times5$ stencil determine the fit; no additional dynamical-matrix evaluations are needed. The model replaces the inner box extending two spacings from $\Gamma$, with optional $3\times3$ Hermite blocks around it (see Fig.~\ref{fig:gamma-model}).

Pyramids with apex at $\Gamma$ turn the integral into radial line integrals and directional quadrature. Along $\bm{q}=\rho\bm{d}$, roots of $\det\pqty*{W\bm{I}_3-\bm{H}_A\pqty*{\rho\bm{d}}}$ locate arbitrarily small acoustic shells. The radial volume factor is proportional to $\rho^2\dl{\rho}$. Poles are extracted analytically and the smooth remainder integrated numerically. Directional partitions include closed face contours and radial folds, not only edge intersections. This resolves the acoustic origin with the same relative spatial resolution as the frequency decreases.

The failure of linear tetrahedra in the Debye limit can be demonstrated without a material-specific calculation. Consider one isotropic acoustic branch $\omega\pqty*{\bm{q}}=c\norm*{\bm{q}}$, with $\Gamma$ at a mesh vertex. Below all nonzero corner frequencies, only tetrahedra incident on $\Gamma$ contribute. In one such tetrahedron, with normalized volume $v_\tau$ and nonzero corner frequencies $\omega_1,\omega_2,\omega_3$, linear frequency interpolation gives
\begin{equation}
  N_\tau\pqty*{\omega}
      =v_\tau\frac{\omega^3}{\omega_1\omega_2\omega_3}.
  \label{eq:tetrahedron-acoustic-count}
\end{equation}
Thus the quadratic DOS power is recovered. The coefficient, however, is set by a polyhedron whose vertices lie on the exact spherical isosurface and whose faces are flat. Its volume is strictly smaller than the sphere's for any finite nondegenerate triangulation. Both volumes scale as $\omega^3$, so their ratio is also the ratio of the DOS coefficients and remains below one as $\omega\to0$.

For a uniform cubic mesh split into six tetrahedra per cube along a body diagonal, $24$ tetrahedra meet at $\Gamma$. In units of the grid spacing, the three nonzero corner distances are $1,\sqrt2,\sqrt3$ in twelve of them and $1,1,\sqrt2$ in the other twelve. Their contributions to Eq.~\eqref{eq:tetrahedron-acoustic-count}, divided by the spherical volume, give
\begin{equation}
  r_{\mathrm{tet}}
     =\lim_{\omega\to0}
       \frac{g_{\omega,\mathrm{tet}}\pqty*{\omega}}
            {g_{\omega,\mathrm{exact}}\pqty*{\omega}}
     =\frac{3}{2\pi}\pqty*{\frac{1}{\sqrt2}+\frac{1}{\sqrt6}}
     \simeq\num{0.533}.
  \label{eq:tetrahedron-debye-ratio}
\end{equation}
The grid spacing cancels: even exact nodal data for a Debye cone produce limiting DOS and heat-capacity coefficients about \SI{47}{\percent} too small in this example. The numerical ratio depends on the local triangulation and the acoustic anisotropy; this value is not assigned to silicon. For interpolation of squared frequency, the same simplex-volume argument gives $N_\tau\propto W^3\propto\omega^6$ and $g_\omega\propto\omega^5$, so the acoustic contribution to the heat capacity scales as $T^6$ at sufficiently low temperature. With frequency interpolation the $T^3$ power survives, but its coefficient is incorrect.

Uniform refinement at fixed nonzero frequency can converge because the isosurface eventually spans many cells. Taking the low-frequency limit first confines it to the same finite set of directions about $\Gamma$, retaining the facet error. The two limits therefore do not commute for a fixed local triangulation. This distinction is essential when a DOS is used as an intermediate in temperature-dependent integrals: cooling at a fixed mesh eventually probes the biased asymptote, even if a broad-spectrum comparison appears converged.

A mesh excluding $\Gamma$ instead introduces an artificial low-frequency gap. These biases also affect acoustic scattering. The independent contour reference used below avoids tetrahedron interpolation altogether; its construction and convergence checks are given in Supplementary Sec.~\ref{S-app:low-frequency-reference}.

\begin{figure}[tbp]
  \centering
  \includegraphics[width=90mm]{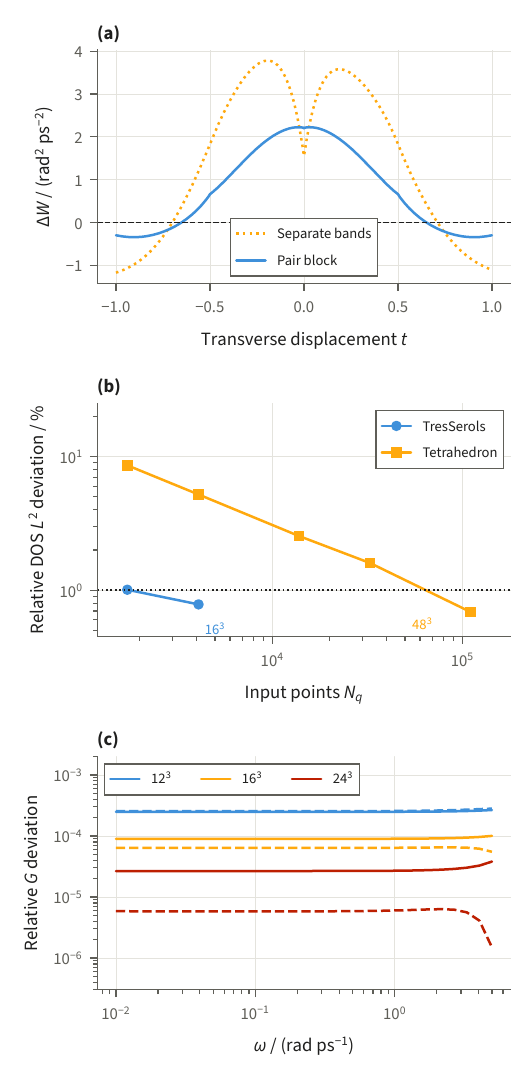}
  \caption{Bulk silicon from the \textsc{almaBTE} force constants (\ref{app:phonon-inputs}). (a) Signed interpolation deviations from direct phonons along a transverse cut through a touching acoustic pair on $12^3$ inputs. The joint block reduces the curvature error of separate scalar fits. (b) Relative DOS discrepancies against the same $64^3$ tetrahedron reference at $401$ common squared-frequency queries, with $W>\SI{30}{\radian\squared\per\pico\second\squared}$ in the norm. Horizontal line: the \SI{1}{\percent} threshold. (c) Relative real and spectral Green's-function deviations from an independent acoustic contour reference, including the acoustic-region boundary. Solid lines denote $\Re G$; dashed lines denote $\Im G$.}
  \label{fig:bulk-phonons}
\end{figure}

Silicon demonstrates two separate kinds of gains (Fig.~\ref{fig:bulk-phonons}). On identical $12^3$ inputs, the broad-spectrum DOS discrepancy is \SI{1.01}{\percent}, versus \SI{8.59}{\percent} for tetrahedra. Against this same reference, a purely per-band treatment, without the pair plan, yields a \SI{1.64}{\percent} discrepancy. A \SI{1}{\percent} threshold is reached on $16^3$ with \textsc{TresSerols} and $48^3$ with tetrahedra: $4096$ versus $110592$ input wavevectors, a factor of $27$. The acoustic model's distinct benefit is established by an independent low-frequency test, where the Green's-function errors decrease with input refinement and the correct Debye coefficient is preserved. Broad-spectrum norms alone give little weight to this regime.

\subsection{Projected quantities and reusable node weights}
\label{sec:projected-greens}
\label{sec:node-weights}

Projected spectra and defect scattering need eigenvector products as well as eigenvalues. For a displacement coordinate $a$, combining an atom and a Cartesian component, the projected DOS is
\begin{equation}
  g_{\omega,a}\pqty*{\omega}
    =2\omega\sum_b\int
      \vqty*{U_{ab}\pqty*{\bm{u}}}^2
      \delta\pqty*{\omega^2-W_b\pqty*{\bm{u}}}\dl{\mu}.
  \label{eq:projected-dos}
\end{equation}
Summing over an atom's three coordinates gives its contribution; summing over all coordinates recovers the total DOS. In the periodic gauge, the Green's-function  block between input unit cells separated by the integer lattice vector $\bm{R}$ is
\begin{equation}
  \bm{G}_{\bm{R}}\pqty*{W}
    =\int e^{2\pi i\bm{u}\cdot\bm{R}}\bm{U}
       \bqty*{\pqty*{W+i0^+}\bm{I}-\bm{\Lambda}}^{-1}\bm{U}^\dagger\dl{\mu}
    =\bm{\Gamma}_{\mathrm{PV},\bm{R}}-i\pi\bm{\Gamma}_{\delta,\bm{R}},
  \label{eq:real-space-green}
\end{equation}
with $\bm{\Lambda}=\operatorname{diag}\pqty*{W_b}$. On a finite set of sites, the assembled principal-value and spectral matrices are Hermitian and can have complex off-diagonal entries. The two terms in the decomposition give the Hermitian and anti-Hermitian parts of $\bm{G}$. The lattice phase is integrated as an exponential, including its value at each pole.

Apart from that phase, the numerators are the polarization factors multiplying the spectral kernels: $\vqty*{U_{ab}}^2$ for the projected DOS and $U_{ab}U_{cb}^*$ for a matrix element of the Green's function. Ordinary scalar cells interpolate these products trilinearly and use polynomial moments of the same line integrals. In a cell treated jointly, however, the individual eigenvectors can rotate abruptly near a band contact. We therefore use the aligned subspace basis introduced in Secs.~\ref{sec:touching-pairs} and~\ref{sec:acoustic-gamma} for the numerator as well as the band model.

The two or three columns of $\bm{F}$ form an orthonormal basis for the selected band subspace. They are aligned to a common reference so that the basis varies smoothly, and need not themselves be eigenvectors of the dynamical matrix. A mode's physical polarization $\bm{e}_s$ has coordinates $\bm{z}_s$ in this basis, with $\bm{e}_s=\bm{F}\bm{z}_s$. For an operator $\bm{A}$ acting on the physical displacement coordinates, the change of basis gives
\begin{equation}
  \widetilde{\bm{A}}=\bm{F}^\dagger\bm{A}\bm{F},\qquad
  \bm{e}_s^\dagger\bm{A}\bm{e}_s
    =\bm{z}_s^\dagger\widetilde{\bm{A}}\bm{z}_s.
  \label{eq:block-frame-numerator}
\end{equation}
For the projected DOS on coordinate $a$, $\bm{A}$ projects onto that coordinate, so $\widetilde A_{ij}=F_{ai}^*F_{aj}$ and the contraction returns $\vqty*{e_{as}}^2$. For Green's-function element $ac$, take $\bm{A}=\ket*{c}\bra*{a}$, where $\ket*{a}$ is the unit vector along displacement coordinate $a$; the contraction gives $e_{as}e_{cs}^*$. Choosing $\bm{A}=\bm{I}$ gives unit weight for each normalized mode and recovers the total DOS.

For ordinary pair and $3\times3$ Hermite-block cells, the numerator approximation is equivalent to interpolating the corner matrices $\widetilde{\bm{A}}$ trilinearly. The eigenvectors $\bm{z}_s$ of the fitted small band matrix then determine the mode weights through Eq.~\eqref{eq:block-frame-numerator}. Off-diagonal entries are retained because a mode generally combines several frame basis vectors; they encode the interference terms in its polarization weight. This interpolates a smooth operator matrix while the fitted band model determines the mixing of the modes. For these ordinary cells, smooth numerators have generally second-order interpolation accuracy, distinct from the fourth-order band values.

Near $\Gamma$, the numerator interpolation must also preserve any cancellations imposed by rigid translations. The three-dimensional acoustic model therefore uses a fit anchored at $\Gamma$:
\begin{equation}
  \widetilde{\bm{A}}_{\mathrm{fit}}\pqty*{\bm{x}}
     =\widetilde{\bm{A}}\pqty*{0}
       +\sum_{1\le\vqty*{\bm{\alpha}}\le4}\bm{C}_{\bm{\alpha}}\bm{x}^{\bm{\alpha}}.
  \label{eq:anchored-acoustic-numerator}
\end{equation}
The fit uses differences between the nodal operator matrices and the exact matrix at $\Gamma$. If a wavevector-independent Hermitian $\bm{A}$ annihilates rigid translations, smoothness gives $\widetilde{\bm{A}}=O\pqty*{\norm*{\bm{x}}^2}$. A free constant in the fit could overwhelm this vanishing weight even when the total DOS is accurate. Anchoring retains the cancellation; the BAs rates below test it in a physical observable. Input translational constraints must already be satisfied, and polynomial numerator fits do not guarantee positivity on every finite grid.

The implementation accumulates these moments as reusable nodal weights, allowing an operator to be supplied after the energy-shell integration. For a band treated entirely by ordinary scalar interpolation, let $\phi_m$ be the periodic trilinear nodal basis function associated with node $m$, supported on the eight grid cells sharing that node in three dimensions. Let $P$ denote the piecewise tricubic band interpolant. Then
\begin{equation}
  w_{m,\delta}\pqty*{E}
    =\int\phi_m\pqty*{\bm{u}}\delta\pqty*{E-P\pqty*{\bm{u}}}\dl{\mu},\qquad
  \int F\pqty*{\bm{u}}\delta\pqty*{E-P}\dl{\mu}
    \simeq\sum_m w_{m,\delta}\pqty*{E}F\pqty*{\bm{u}_m}.
  \label{eq:weighted-node-sum}
\end{equation}
The weight $w_{m,\delta}$ already includes the accumulated contributions of those cells, including periodic neighbours, each evaluated with its own band interpolant. These scalar weights are nonnegative and sum to the band's DOS. Contracting these weights with the nodal values of a numerator integrates its trilinear interpolant. For joint subspaces, band-space matrix weights retain the corresponding operator contractions. If $\bm{\mathsf{W}}_{m,\delta}$ denotes the matrix spectral weight accumulated at node $m$, an operator's integral is
\begin{equation}
  \mathcal{I}_A\pqty*{W}\simeq
    \sum_m\Tr\bqty*{\bm{\mathsf{W}}_{m,\delta}\pqty*{W}
                  \bm{U}_m^\dagger\bm{A}_m\bm{U}_m}.
  \label{eq:matrix-weight-contraction}
\end{equation}
Scalar weights occupy diagonal entries; small off-diagonal blocks retain coherence inside joint subspaces. The acoustic fit remains linear in the nodal operator values, so its anchored stencil supports the same contraction. Choosing the identity recovers the DOS. Weights can be reused with different matrix elements or occupation factors without repeating the energy-shell geometry. Conversely, a velocity numerator derived from the band model is evaluated directly from the patch gradients, avoiding the lower-order interpolation of nodal squared velocities. Supplementary Sec.~\ref{S-sec:projected-greens} gives the construction and contraction checks.

At a degenerate input node, separately integrated bands can receive unequal weights, making their projected contribution depend on the arbitrary eigenvector basis returned by the eigensolver. By default, their scalar-channel weights are replaced by the group mean before contraction. Their sum is preserved, while the scalar contribution becomes proportional to the projector onto the degenerate subspace. Joint-block weights are unchanged. If a degenerate eigenspace spans distinct joint blocks, rotations mixing those blocks can change their fitted contributions. The grouping criterion and scope are specified in Supplementary Sec.~\ref{S-sec:projected-greens}.

\section{Phonon scattering on coarse grids}
\subsection{Isotopes and the defect \texorpdfstring{$t$}{t} matrix}
\label{sec:defect-tmatrix}

For an incident mode $\lambda=\pqty*{\bm{u},b}$ and outgoing mode $\lambda'$, a mass substitution on atom $\kappa$ has polarization overlap $A^\kappa_{\lambda'\lambda}=\bm{e}_{\kappa\lambda'}^\dagger\bm{e}_{\kappa\lambda}$. In host mass coordinates its single-site wave-equation perturbation is $-W\Delta m_\kappa\bm{I}_3/\overline m_\kappa$. Independent isotope averaging gives the Born transition kernel~\cite{tamura1983}
\begin{equation}
  \mathcal{W}^{\mathrm{iso}}_{\lambda'\leftarrow\lambda}
    =\frac{\pi}{2}\omega_\lambda^2\sum_\kappa\eta_\kappa
       \vqty*{A^\kappa_{\lambda'\lambda}}^2
       \delta\pqty*{\omega_\lambda-\omega_{\lambda'}},\qquad
  \eta_\kappa=\sum_s f_{\kappa s}\pqty*{1-\frac{m_{\kappa s}}{\overline m_\kappa}}^2.
  \label{eq:tamura-transition-kernel}
\end{equation}
Here $f_{\kappa s}$ are abundances and $\overline m_\kappa=\sum_s f_{\kappa s}m_{\kappa s}$. Eigenvectors have unit norm per input unit cell and final-state integrals use the normalized measure above. Integrating over outgoing modes gives the Tamura formula for the isotope scattering rate,
\begin{equation}
  \tau_{\lambda,\mathrm{iso}}^{-1}
    =\pi\omega_\lambda^3\sum_\kappa\eta_\kappa
       \bm{e}_{\kappa\lambda}^\dagger
       \bm{\Gamma}_{\delta,\kappa\kappa}\pqty*{\omega_\lambda^2}
       \bm{e}_{\kappa\lambda}.
  \label{eq:tamura-rate}
\end{equation}
\begingroup
\setlength{\emergencystretch}{2em}
The extra frequency factor converts the squared-frequency spectral matrix to a frequency shell. Its acoustic contribution scales as $\omega^4$, with a coefficient determined by the polarization-weighted Debye DOS. The InAs example in Supplementary Fig.~\ref{S-fig:isotope-scattering} compares isotope-scattering rates obtained with \textsc{TresSerols} and Gaussian broadening using the same \textsc{ShengBTE} phonon inputs (\ref{app:phonon-inputs}).
\par\endgroup

General defects additionally change force constants. For host masses $\bm{M}_0$, the perturbation and repeated-scattering matrix on the finite support $C$ are~\cite{economou2006}
\begin{equation}
  \begin{aligned}
    \bm{V}\pqty*{W}&=\bm{M}_0^{-1/2}\Delta\bm{\Phi}\bm{M}_0^{-1/2}
           -W\bm{M}_0^{-1/2}\Delta\bm{M}\bm{M}_0^{-1/2},\\
    \bm{t}\pqty*{W}&=\bqty*{\bm{I}-\bm{V}\pqty*{W}\bm{g}_C\pqty*{W}}^{-1}\bm{V}\pqty*{W}.
  \end{aligned}
  \label{eq:defect-tmatrix}
\end{equation}
The real Green's function shifts resonances through the inverse, while its spectral part supplies the outgoing states. This distinction matters for bond defects beyond a mass-only model, as demonstrated for \ce{SiC}, \ce{GaN}, and dichalcogenide monolayers~\cite{katre2017,katre2018,mahendran2024}. Related Green's-function treatments include dislocations~\cite{wang2017}. The defect inversion scales with its physical support and is external to the library's fixed-size interpolation blocks.

Let $\bm{\psi}_{C\lambda}$ be the Bloch displacement restricted to $C$, with components $e^{2\pi i\bm{u}\cdot\bm{n}}\bm{e}_{\kappa\lambda}$ and the factor $N_c^{-1/2}$ omitted. We project the cluster $t$ matrix onto the incident mode $\lambda$ and outgoing mode $\lambda'$, defining
\begin{equation}
  t_{\lambda'\lambda}=\bm{\psi}_{C\lambda'}^\dagger\bm{t}\bm{\psi}_{C\lambda}.
  \label{eq:defect-transition-amplitude}
\end{equation}
For Bloch states normalized over $N_c$ unit cells, each state contributes a factor $1/\sqrt{N_c}$, so the corresponding matrix element is $t_{\lambda'\lambda}/N_c$. For dilute uncorrelated defects of concentration $c_d=N_d/N_c$, the transition kernel is
\begin{equation}
  \mathcal{W}^{\mathrm{def}}_{\lambda'\leftarrow\lambda}
    =\frac{\pi c_d}{2\omega_\lambda\omega_{\lambda'}}
       \vqty*{t_{\lambda'\lambda}\pqty*{\omega_\lambda^2}}^2
       \delta\pqty*{\omega_\lambda-\omega_{\lambda'}}.
  \label{eq:defect-transition-kernel}
\end{equation}
The optical theorem compresses the total rate into either of two equivalent contractions~\cite{katre2018,mahendran2024}:
\begin{equation}
  \begin{aligned}
    -\frac{\bm{t}-\bm{t}^\dagger}{2i}&=\pi\bm{t}^\dagger\bm{\Gamma}_{\delta,C}\bm{t},\\
    \tau_{\lambda,\mathrm{def}}^{-1}
      &=\frac{\pi c_d}{\omega_\lambda}\bm{\psi}_{C\lambda}^\dagger
          \bm{t}^\dagger\bm{\Gamma}_{\delta,C}\bm{t}\bm{\psi}_{C\lambda}
       =-\frac{c_d}{\omega_\lambda}\Im t_{\lambda\lambda}.
  \end{aligned}
  \label{eq:optical-theorem-rate}
\end{equation}
All matrices are evaluated at $W=\omega_\lambda^2$. We calculate the rates from the spectral contraction, which is explicitly nonnegative. The forward amplitude provides a consistency check, although extracting its small imaginary part can lead to a loss of relative precision. Replacing $\bm{t}$ by $\bm{V}$ gives the Born approximation, whose isotope average recovers Eq.~\eqref{eq:tamura-rate}. The normalization and single-isotope resummation are detailed in Supplementary Sec.~\ref{S-sec:defect-tmatrix}.

\subsubsection{An independent test: neutral carbon in BAs}
\label{sec:bas-example}

\begin{figure}[tbp]
  \centering
  \includegraphics[width=90mm]{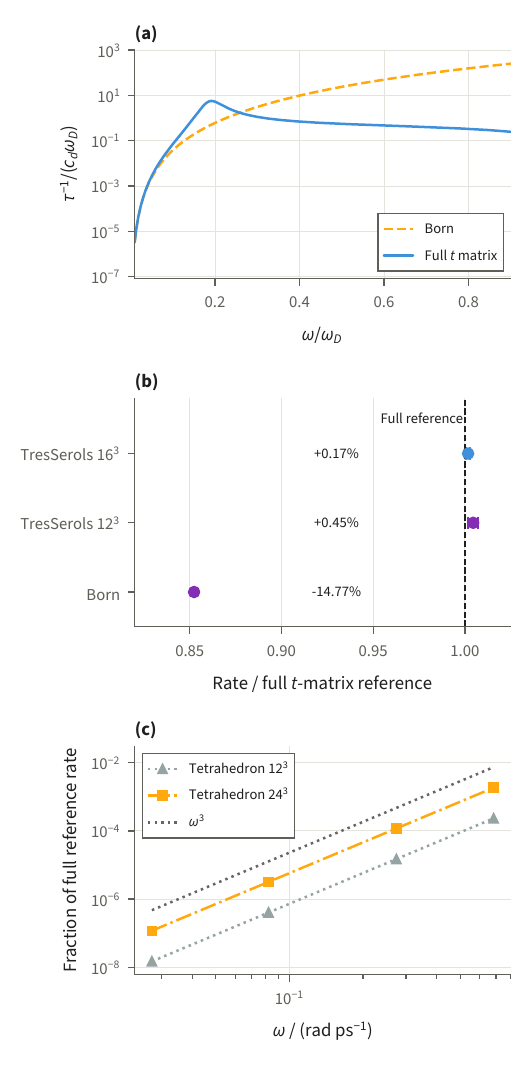}
  \caption{(a) Born and full $t$-matrix elastic scattering rates for the illustrative Debye host with $m_d=10m$, scaled by defect fraction and $\omega_D$. (b) Neutral $\mathrm{C}_{\mathrm{B}}$ rates in \ce{BAs} at \SI{0.2738}{\radian\per\pico\second}, divided by the full contour reference. The Born point uses the independently integrated spectral matrix. (c) Fractions of the full reference recovered by tetrahedra interpolating $W$, on the same fixed defect model.}
  \label{fig:defects}
\end{figure}

An analytic Debye host illustrates the effect of repeated scattering through the inverse $\bqty*{\bm{I}-\bm{V}\bm{g}_C}^{-1}$ in Eq.~\eqref{eq:defect-tmatrix} (Fig.~\ref{fig:defects}a). For one normalized branch and substituted mass $m_d=10m$, $V=-9\omega^2$ (\ref{app:analytic-models}). The zero of the real part of $1-VG$ creates a resonance that a Born calculation misses. This model provides a transparent illustration; the realistic accuracy test uses neutral carbon substitution on the boron site of cubic \ce{BAs}, with published pristine and defective force constants~\cite{fava2021} (\ref{app:defect-inputs}).

The BAs perturbation contains mass and bond changes on $159$ sites, giving a $477\times477$ external scattering problem. \textsc{Phonopy} supplies the periodic-gauge host matrices and derivatives. \textsc{TresSerols} constructs the Green's matrix from $12^3$ and $16^3$ inputs. An independent contour calculation of the interatomic force-constant (IFC) Fourier sum supplies the reference; an \textsc{almaBTE} adapter provides the separate tetrahedron comparison, using identical host frequencies, eigenvectors, phases, and perturbation. The physical cutoffs are fixed throughout. Rates are evaluated at the $24$ distinct equivalent incident wavevectors and averaged afterwards; Green's matrices are not point-group averaged. The plotted whiskers show the range of individual rates.

Along the lowest acoustic branch at $\bm{u}=s\pqty*{0.031,0.017,0.009}$, for $s=0.01,0.03,0.1,0.25$, the frequencies span \SIrange{0.0274}{0.684}{\radian\per\pico\second}. Full-rate discrepancies are approximately \SI{0.45}{\percent} on $12^3$ and \SI{0.17}{\percent} on $16^3$; Born discrepancies remain below \SI{0.11}{\percent} and \SI{0.008}{\percent}. Repeated scattering raises the rate by about \SI{17}{\percent} over Born, while bond changes raise it by roughly three orders of magnitude over a mass-only model. Reproducing these scattering rates requires accurate evaluation of both the principal-value part of the host Green's function and its small projected acoustic spectral weight.

Both tetrahedron grids, $12^3$ and $24^3$, underestimate the full rates by more than \SI{99.8}{\percent} throughout this interval. Their recovered fraction decreases approximately as $\omega^3$ towards zero (Fig.~\ref{fig:defects}c), reflecting interpolation of squared frequency and its acoustic bias. All sampled \textsc{TresSerols} rates are positive without clipping, and their relative errors remain bounded as frequency decreases. The independent reference changes by less than \SI{0.02}{\percent} under the tested refinements. This establishes numerical accuracy for the fixed perturbation in the acoustic regime; physical-cutoff convergence and the complete heat-carrying spectrum are separate questions. Broader incident-mode comparisons are provided in Supplementary Sec.~\ref{S-app:bas-modes}.

\subsection{Three-phonon processes}
\label{sec:three-phonon}

Three-phonon scattering couples two wavevectors through energy and crystal-momentum conservation~\cite{broido2007,li2014}. For incident $\lambda=\pqty*{\bm{u},b}$, write $s=+1$ for absorption and $s=-1$ for emission. The second and third phonons obey
\begin{equation}
  \bm{u}''=\bm{u}+s\bm{u}'-\bm{m},\qquad
  \omega_\lambda+s\omega_{\lambda'}=\omega_{\lambda''},\qquad
  \bm{m}\in\mathbb{Z}^3.
  \label{eq:three-phonon-momentum}
\end{equation}
The integer vector $\bm{m}$ folds the third wavevector into an arbitrarily chosen primitive cell of reciprocal space. Processes conventionally labelled \enquote{normal} or \enquote{umklapp} enter exactly the same integration rule. This cell-dependent classification should not be mistaken for an intrinsic division into non-resistive and resistive scattering~\cite{maznev2014}.

Let $\mathcal{V}^{s}_{\lambda\lambda'\lambda''}$ denote the contraction of mass-normalized third-order force constants with the three polarization vectors. Its Fourier and conjugation conventions are specified in Supplementary Eq.~\eqref{S-eq:three-phonon-vertex}. For Bose--Einstein occupations $n_\lambda^0$ at temperature $T$, write $\mathcal{B}^+_{\lambda'\lambda''}=n_{\lambda'}^0-n_{\lambda''}^0$ and $\mathcal{B}^-_{\lambda'\lambda''}=1+n_{\lambda'}^0+n_{\lambda''}^0$. The equilibrium kernels entering the linearized phonon collision operator are
\begin{equation}
  \Gamma^s_{\lambda\lambda'\lambda''}
     =\frac{\pi\hbar}{4\omega_\lambda\omega_{\lambda'}\omega_{\lambda''}}
       \vqty*{\mathcal{V}^s_{\lambda\lambda'\lambda''}}^2
       \mathcal{B}^s_{\lambda'\lambda''}
       \delta\pqty*{\omega_\lambda+s\omega_{\lambda'}-\omega_{\lambda''}}.
  \label{eq:three-phonon-kernel}
\end{equation}
These occupation factors include the equilibrium balance of forward and reverse processes. With the normalized reciprocal-space measure, their contribution to the diagonal relaxation rate is
\begin{equation}
  \tau_{\lambda,\mathrm{3ph}}^{-1}
     =\sum_{b',b''}\int_{\mathrm{BZ}}
        \pqty*{\Gamma^+_{\lambda\lambda'\lambda''}
                         +\frac12\Gamma^-_{\lambda\lambda'\lambda''}}
                         \dl{\mu'},
  \label{eq:three-phonon-rate}
\end{equation}
Here the third wavevector in each term is fixed by its sign in Eq.~\eqref{eq:three-phonon-momentum}. The factor $1/2$ avoids counting the two outgoing phonons twice in emission. The integral is already normalized per input unit cell, so no additional wavevector-count factor is required. The same weights can integrate redistribution terms beyond the relaxation-time approximation.

Widely used codes integrate the energy constraint with adaptive Gaussians or linear tetrahedra~\cite{li2012,li2014,togo2015,togo2023}. Here it becomes another curved isosurface of the composite frequency band
\begin{equation}
  \mathcal{E}^{s}_{b'b''}\pqty*{\bm{u}';\bm{u}}
     =\omega_{b''}\pqty*{\bm{u}+s\bm{u}'}
           -s\omega_{b'}\pqty*{\bm{u}'}.
  \label{eq:composite-frequency}
\end{equation}
For incident grid nodes, its values and gradients follow from the existing phonon arrays, without additional dynamical-matrix evaluations. Frequencies must be used because they add in the conservation law.

\Needspace{8\baselineskip}
The incident mode $\lambda=\pqty*{\bm{u},b}$ is held fixed, so $\bm{u}$ is a parameter and $\bm{u}'$ the integration variable. The per-band engine supplies sparse nonnegative weights for
\begin{equation}
  \int F^s_{b'b''}\pqty*{\bm{u}';\bm{u}}
     \delta\pqty*{\omega-\mathcal{E}^{s}_{b'b''}\pqty*{\bm{u}';\bm{u}}}\dl{\mu'}
       \simeq\sum_m w^s_{b'b'',m}\pqty*{\omega;\bm{u}}
                        F^s_{b'b''}\pqty*{\bm{u}'_m;\bm{u}}.
  \label{eq:three-phonon-contraction}
\end{equation}
The caller supplies the vertex, occupation, and frequency-prefactor part of Eq.~\eqref{eq:three-phonon-kernel} as $F$, and evaluates the weights at $\omega=\omega_\lambda$. The returned weights are purely geometric: they contain no Bose factors or inverse-frequency prefactors, and they are defined even when one of the phonons corresponds to a translation. Processes involving exactly zero-frequency acoustic modes are excluded.

A node at which the frequency of the second or third phonon vanishes is an acoustic tip; these occur at $\bm{u}'=0$ and $\bm{u}+s\bm{u}'=0$, respectively. These tips cannot be represented by the tricubic patches. Therefore, cubes containing a tip are partitioned into pyramids with that apex, with an initial octant split when two distinct tips occur. Radial panels resolve the linear frequency cone and its shrinking isosurfaces, including the volume Jacobian. Composite patches on these panels use the acoustic block model for the tipped branches and ordinary frequency patches elsewhere. The integrator reuses its grid and acoustic preparation across incident modes and signs. Variation of the supplied numerator still requires convergence independently of the energy shell.

\begin{figure}[tbp]
  \centering
  \includegraphics[width=90mm]{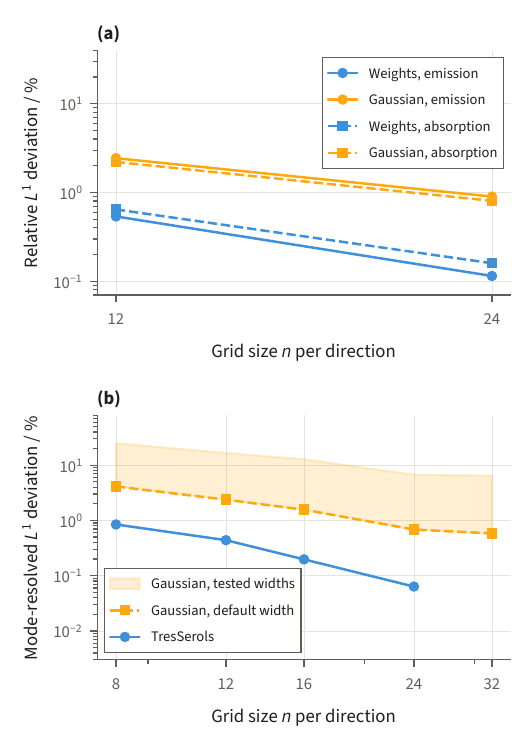}
  \caption{Three-phonon convergence for the same Si force constants. (a) Integrated discrepancies of emission and absorption two-phonon DOS at $\bm{u}=\pqty*{1/4,1/4,0}$, against the $32^3$ weight reference over \SIrange{0}{200}{\radian\per\pico\second}. (b) Mode-resolved phase-space discrepancies at shared $4^3$ wavevectors inside \textsc{ShengBTE}, with degenerate-subspace averages. Gaussian curves are normalized for the truncated tails; the shading spans the tested widths. Neither panel includes anharmonic vertices or occupation factors.}
  \label{fig:three-phonon}
\end{figure}

For Si at $\bm{u}=\pqty*{1/4,1/4,0}$, the two-phonon DOS is obtained by summing the weights~\cite{lindsay2008}. Relative integrated differences from the $32^3$ weight reference are \SI{0.54}{\percent} for emission and \SI{0.64}{\percent} for absorption on $12^3$, already smaller than the \SI{0.90}{\percent} and \SI{0.81}{\percent} of adaptive Gaussians on $24^3$ (Fig.~\ref{fig:three-phonon}a). Supplementary Sec.~\ref{S-sec:three-phonon} specifies the sampling and Gaussian-width conventions.

The same replacement is tested through the coupling to \textsc{ShengBTE} 2.1.0. Using its phonon arrays, the current weight engine is compared with the solver's Gaussian results on a common grid of $4^3$ incident wavevectors. Mode-resolved $L^1$ discrepancies from its $32^3$ \textsc{TresSerols} reference fall from \SI{0.44}{\percent} on $12^3$ to \SI{0.20}{\percent} on $16^3$ and \SI{0.064}{\percent} on $24^3$. The default-width Gaussian results give \SI{2.37}{\percent} on $12^3$ and \SI{0.58}{\percent} on $32^3$, after correcting the known tail loss: \textsc{ShengBTE} discards the Gaussian tails beyond twice the width parameter $\sigma$, removing about \SI{0.47}{\percent} of the total weight. It does not rescale the truncated Gaussian to restore unit normalization. Correcting this fixed normalization bias leaves a clear mode-resolved convergence advantage. Even after normalization, every tested Gaussian width on $32^3$ is less accurate than the $12^3$ weights (Fig.~\ref{fig:three-phonon}b).

The benefit of that reduction is substantial in transport because every incident node couples to the second-phonon grid. Halving each grid dimension reduces the number of nodes eightfold and candidate wavevector pairs $64$-fold. The phase-space results provide a basis for testing such savings in complete Boltzmann transport calculations.

\section{One-dimensional systems}
\label{sec:one-dimensional}

The per-band method reduces to cubic Hermite segments in one dimension, with no transverse quadrature. All real roots within each segment supply the DOS, and the same partial fractions supply the principal value. Crossings at shared endpoints are counted once. This construction first appeared in \textsc{almaBTE}~\cite{carrete2017}; \textsc{TresSerols} additionally retains the exponential lattice phase in Green's functions instead of interpolating its nodal values. It resolves the inverse-square-root singularity of a nondegenerate band edge without a prescribed width.

Decimation provides another route to bulk and surface Green's functions by recursively eliminating coupled layers, using the force constants directly~\cite{guinea1983,mingo2003}. It is particularly useful for semi-infinite leads, but within the spectrum the standard recursion requires a finite positive imaginary part of the squared-frequency argument, producing Lorentzian smearing of the DOS. Resolving the sharp one-dimensional band edges then requires convergence as this width is reduced; \textsc{TresSerols} evaluates the real-axis integrals directly from sampled bands.

\begin{figure}[tbp]
  \centering
  \includegraphics[width=90mm]{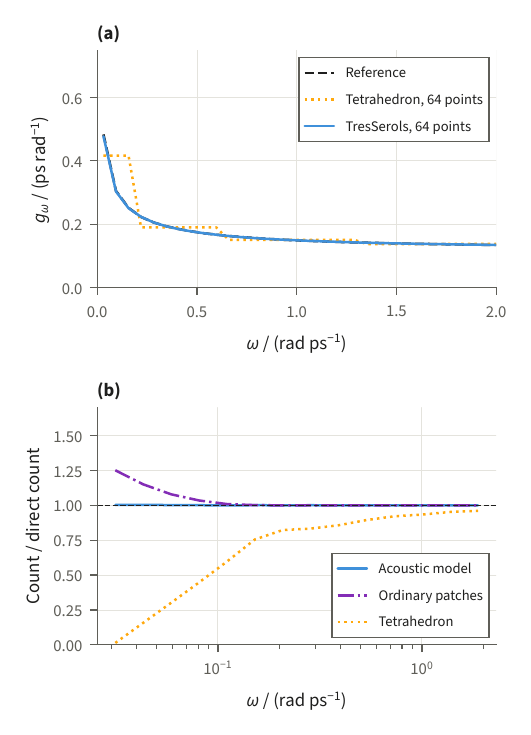}
  \caption{Flexural phonons of a $(6,6)$ \ce{WS2} nanotube from $64$ input points. (a) Low-frequency DOS against the $4096$-point reference. (b) Count divided by the direct count of the four lowest sorted branches, with absolute counting resolution $1/8000$ per branch. The low optical doublet is included where it enters those branches. The same coarse data supply all interpolated curves.}
  \label{fig:nanotube}
\end{figure}

The $(6,6)$ \ce{WS2} nanotube has $36$ atoms and $108$ modes per primitive cell (\ref{app:phonon-inputs}). On $64$ input points, \textsc{TresSerols} gives a \SI{3.56}{\percent} normalized mean absolute DOS discrepancy from a $4096$-point reference, compared with \SI{9.92}{\percent} for tetrahedra on the same coarse grid. Figure~\ref{fig:nanotube} resolves the flexural spectrum and the low-frequency count. Within the acoustic window, projected operators use an aligned frame and symmetric polynomial interpolation, preserving cancellations that linear nodal interpolation would spoil. The detailed construction and count resolution are given in Supplementary Secs.~\ref{S-sec:one-dimensional} and~\ref{S-app:lowdim-counts}.

\section{Two-dimensional systems}
\label{sec:two-dimensional}

The triangle method is the two-dimensional counterpart of tetrahedron integration: bands and numerator factors are interpolated linearly within triangles, allowing analytic DOS and Green's-function integrals~\cite{ashraff1987,wang2017}. The \textsc{Phonopy} tetrahedron reference used for our monolayer \ce{MoS2} example reduces to this construction because the frequencies are independent of the nonperiodic reciprocal coordinate.

In \textsc{TresSerols}, two-dimensional bands use bicubic patches, quadtree subdivision, and locally refined transverse quadrature. Linear acoustic branches give $g_\omega\propto\omega$, whereas a quadratic flexural branch gives a nonzero constant. This spectral weight is particularly important for scattering and thermal transport: long-wavelength ZA modes do not become scarce as their frequency decreases~\cite{lindsay2010,lindsay2014}. Their occupation factors and matrix elements supply additional frequency dependences, so the total DOS alone does not determine a lifetime. Preserving the plateau and its polarization is an essential input to those calculations.

The acoustic window uses even scalar polynomials through degree eight, with degree-two terms omitted for a designated flexural branch, or a joint acoustic matrix when the subspace data permit it. Radial integration carries the area element $r\dl{r}$; for an even scalar model, $s=r^2$ reduces the radial denominator to degree at most four. Angular quadrature is partitioned at window-boundary crossings. Projected acoustic numerators are anchored at $\Gamma$ when a resolved joint subspace or an individually isolated sector permits that construction; otherwise the polar fallback warns that its low-frequency projections need checking.

We include an intentional, inexpensive specialization for horizontal reflection symmetry ($\sigma_h$). In planar graphene and similar systems it completely decouples in-plane and out-of-plane displacements at every wavevector. The library resolves the mirror operator within degenerate eigenspaces and interpolates the sectors separately. This avoids unnecessary joint treatment at opposite-sector crossings and improves accuracy as well as efficiency. General irrep classification is not attempted. When reflection exchanges atoms, the sector label describes the full displacement pattern and need not imply purely in-plane or out-of-plane motion.

\begin{figure}[tbp]
  \centering
  \includegraphics[width=90mm]{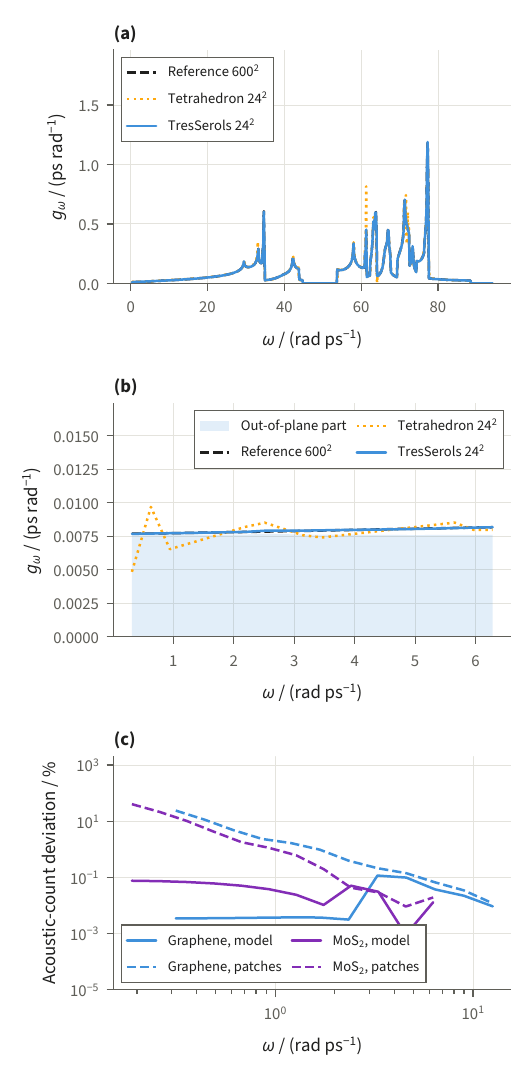}
  \caption{Coarse-grid layer phonons from $24^2$ inputs. (a) \ce{MoS2} DOS against the $600^2$ reference, using rotationally enforced constants. (b) Graphene's finite low-frequency DOS; shading is the out-of-plane part, dominated here by ZA. (c) Relative acoustic-count deviations from independent contour references for graphene and \ce{MoS2}. Solid lines use the acoustic models and dashed lines ordinary patches. The complete spectra and rotational-invariance diagnostic are shown in the supplementary material.}
  \label{fig:layers}
\end{figure}

On $24^2$ inputs (\ref{app:phonon-inputs}), the normalized DOS discrepancies from $600^2$ references are \SI{0.99}{\percent} for graphene and \SI{0.19}{\percent} for \ce{MoS2}; tetrahedra on the same inputs give \SI{8.19}{\percent} and \SI{7.33}{\percent}. Without mirror separation the graphene discrepancy rises to \SI{1.62}{\percent}. Figure~\ref{fig:layers} combines the \ce{MoS2} spectral comparison with a direct view of graphene's finite flexural DOS and the acoustic-count accuracy. For \ce{MoS2}, the model's count differs from the independent radial-contour reference by at most \SI{0.077}{\percent}, versus \SI{40.3}{\percent} for ordinary bicubic patches.

Rotationally consistent force constants are a prerequisite. Violations can make ZA apparently linear or imaginary and distort its scattering phase space~\cite{carrete2016,lin2022}. We use the matched \ce{MoS2} exports before and after enforcement from Ref.~\cite{mahendran2024}, with \textsc{hiPhive}~\cite{eriksson2019}; the former has an imaginary near-$\Gamma$ branch and the latter a real quadratic one. The direct-dispersion and mirror-sector diagnostics are in Supplementary Sec.~\ref{S-sec:two-dimensional}. The acoustic model fits the supplied nodes; it does not correct a true instability or the distortion of the dispersion due to an applied tension. The analogous input constraints apply to the nanotube, whose constants were corrected with \textsc{Pulgon-tools}~\cite{cen2026tools}.

\section{General per-band applications to electronic structure}
\subsection{Silicon DOS and transport distribution}
\label{sec:electronic-bands}

The electronic examples use the general per-band engine with band energies and gradients as inputs. The joint models introduced above are specialized for phonons and use additional information about their eigenvector subspaces and band groupings. Separate interpolation of sorted electronic bands can lose accuracy near contacts, so convergence must be checked in these regions. \textsc{TresSerols} and \textsc{BoltzTraP2} can exploit band velocities, but their input requirements and integration procedures differ. \textsc{BoltzTraP2} fits a smooth Fourier expansion to band energies, including velocity constraints when available~\cite{madsen2018}. Its fit accepts unstructured sets of wavevectors and can be constructed with or without derivatives. Its standard integration path evaluates the fitted bands and velocities on a dense FFT mesh, then accumulates the DOS and transport distribution in energy bins. \textsc{TresSerols} requires values and gradients on a full uniform periodic grid and integrates local Hermite interpolants of those data.

The packages are complementary in electronic transport calculations. A \textsc{BoltzTraP2} fit can supply the energies and gradients required by \textsc{TresSerols}, including on grids finer than the original DFT sampling. With matching units and normalization, the DOS and transport distribution computed by \textsc{TresSerols} can be passed back to \textsc{BoltzTraP2}'s Fermi-integral routines, which perform the remaining energy integrals at specified temperatures and chemical potentials. Its Onsager-coefficient routines then convert the resulting moments into electrical conductivity, the Seebeck coefficient, and electronic thermal conductivity in the constant-relaxation-time approximation. This combination replaces the histogram stage while retaining \textsc{BoltzTraP2}'s band fitting and transport analysis.

The Si benchmark uses the eight-band \textsc{VASP} dataset distributed with \textsc{BoltzTraP2}: energies and velocities at $165$ irreducible points of a $17^3$ mesh (\ref{app:electronic-inputs}). We evaluate the Fourier fit and its gradients at all $17^3$ nodes to supply the full periodic arrays required by \textsc{TresSerols}. Every method in the comparison integrates the same fitted band structure. The comparison thus measures the accuracy of the integration step for a common band model, separately from the quality of the Fourier fit.

The reference integrates that series on an $81^3$ grid and is cross-checked with tetrahedron integration on a $193^3$ grid. Its residual discrepancies are below \num{8e-4} in the comparison norm. All methods use the same \SI{10}{\milli\electronvolt} energy sampling over \SIrange{-13}{5}{\electronvolt} relative to the valence-band maximum. We measure normalized $L^1$ discrepancies, $\sum_j\vqty*{g_j-g_{\mathrm{ref},j}}/\sum_jg_{\mathrm{ref},j}$, evaluating histograms as piecewise-constant functions. Linear, Bl\"ochl-corrected, and optimized tetrahedra use the same input nodes; implementations are checked against \textsc{Phonopy} and \textsc{libtetrabz}~\cite{togo2023,kawamura2014}.

\begin{figure*}[tbp]
  \centering
  \includegraphics[width=\textwidth]{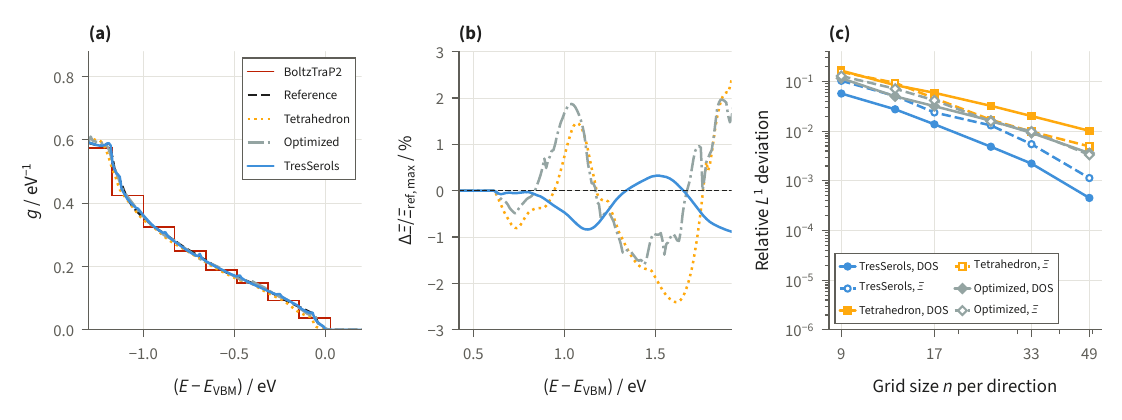}
  \caption{The general engine on a common Si electronic band fit. (a) Valence-edge DOS on $17^3$ nodes and (b) conduction-edge transport-distribution deviations from the reference, divided by its maximum within the displayed window. Panel (a) includes the default \textsc{BoltzTraP2} histogram; panel (b) resolves differences between the three continuous interpolation methods shown with the same colours and line styles. (c) Normalized $L^1$ discrepancies over the full comparison interval: filled symbols denote DOS and open symbols transport DOS. All curves integrate the same Fourier series; the reference uses an $81^3$ grid, with a denser tetrahedron cross-check. Supplementary Fig.~\ref{S-fig:silicon-electronic-dos} resolves the contributions of different energy ranges and histogram choices to these discrepancies.}
  \label{fig:electronic}
\end{figure*}

On $17^3$, the DOS discrepancy is \SI{1.4}{\percent} for \textsc{TresSerols}, \SI{5.9}{\percent} for tetrahedra and the default \textsc{BoltzTraP2} histogram, and \SI{3.2}{\percent} for optimized tetrahedra. A finer histogram reduces its discrepancy to \SI{3.1}{\percent}, trading bin bias for sampling noise. Figure~\ref{fig:electronic} shows the band-edge shapes and convergence. At $49^3$, \textsc{TresSerols} reaches \SI{0.045}{\percent}, versus \SI{1.0}{\percent} and \SI{0.36}{\percent} for tetrahedra and optimized tetrahedra. The observed order is below four because sorted bands are not smooth at all crossings and extrema. The Bl\"ochl correction improves occupied-state weights but leaves the DOS unchanged.

For a cubic crystal, the transport distribution is proportional to
\begin{equation}
  \mathit{\Xi}\pqty*{E}=\frac13\sum_b\int
     \norm*{\nabla_{\bm{k}}E_b}^2
       \delta\pqty*{E-E_b}\dl{\mu}.
  \label{eq:transport-distribution}
\end{equation}
Here $\bm{k}$ is the Cartesian electronic wavevector. The numerator is evaluated from the Hermite gradient at the quadrature points, retaining the band model's derivative accuracy. On $17^3$, its discrepancy is \SI{2.4}{\percent}, compared with \SI{4.6}{\percent}, \SI{5.4}{\percent}, and \SI{4.2}{\percent} for the three tetrahedron variants. The advantage is largest in the valence band, \SI{0.62}{\percent} against \SI{2.5}{\percent} for the best tetrahedron variant. At $49^3$, it reaches \SI{0.11}{\percent} against \SI{0.33}{\percent} for optimized tetrahedra. A trilinear contraction with nodal squared velocities instead gives \SI{5.0}{\percent} on $17^3$: the numerator representation matters as much as the energy shell. General crossings can still limit transport-DOS convergence; the fuller analysis and all histogram variants are in Supplementary Sec.~\ref{S-sec:electronic-bands}.

\subsection{Occupied states from direct iron DFT data}
\label{sec:iron}

Ferromagnetic bcc iron tests the general driver with unfitted \textsc{VASP} eigenvalues and gradients (\ref{app:electronic-inputs}). All grids are extracted from the same original calculation using non-self-consistent runs at fixed electronic density. Integrating the count determines the zero-temperature Fermi level at the prescribed electron number; integrating energy times the DOS gives the occupied band energy. This directly tests the observables targeted by the Bl\"ochl correction. The $81^3$ reference is checked with $65^3$ data and optimized tetrahedra, as detailed in Supplementary Sec.~\ref{S-sec:iron}.

\begin{figure*}[tbp]
  \centering
  \includegraphics[width=\textwidth]{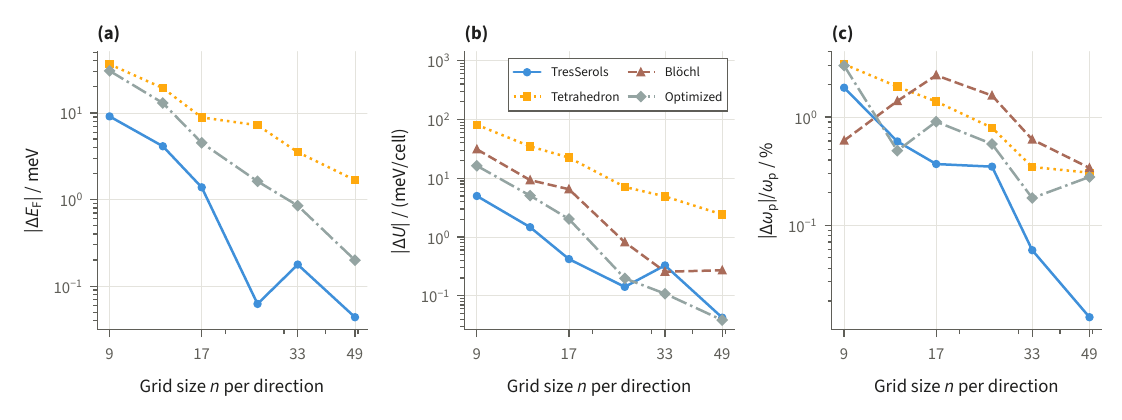}
  \caption{Direct DFT integration for ferromagnetic bcc Fe. Absolute deviations from the $81^3$ reference in (a) Fermi level, (b) occupied band energy per primitive cell, and (c) plasma frequency. The underlying signed values and the spin-moment and Fermi-level DOS comparisons are supplied in the supplementary material.}
  \label{fig:iron}
\end{figure*}

On $9^3$, \textsc{TresSerols} gives Fermi-level and band-energy deviations of \SI{-9.1}{\milli\electronvolt} and \SI{5.0}{\milli\electronvolt}, compared with \SI{-30.6}{\milli\electronvolt} and \SI{16.3}{\milli\electronvolt} for optimized tetrahedra. From $25^3$, both \textsc{TresSerols} deviations remain below \SI{0.4}{\milli\electronvolt}. The velocity numerator also improves the plasma frequency, reaching \SI{0.06}{\percent} from $33^3$, while the tetrahedron variants remain about \SI{0.3}{\percent} off at $49^3$ (Fig.~\ref{fig:iron}). These advantages do not extend uniformly to every observable: the spin moment converges comparably with optimized tetrahedra, and the pointwise DOS at the Fermi level is less regular for every method. The full results, including those for fixed-width smearing, are provided in Supplementary Table~\ref{S-tab:iron}; finite-width bias is separated there from grid convergence.

\section{Implementation, computational cost, and scope}
\label{sec:implementation}
\label{sec:accuracy-cost}
\label{sec:runtime-memory}

The C++17 core accepts arrays and exposes interfaces for Python 3.12 or newer, C, and Fortran. Building the core requires a compiler with \textsc{OpenMP} support. A minimal Python calculation is
\begin{Verbatim}[commandchars=\\\{\},frame=lines,bgcolor=ivory]
\PY{k+kn}{from}\PY{+w}{ }\PY{n+nn}{tres\PYZus{}serols}\PY{+w}{ }\PY{k+kn}{import} \PY{n}{BandGrid}\PY{p}{,} \PY{n}{band\PYZus{}dos}\PY{p}{,} \PY{n}{band\PYZus{}greens}

\PY{n}{grid} \PY{o}{=} \PY{n}{BandGrid}\PY{p}{(}\PY{n}{values}\PY{p}{,} \PY{n}{gradients}\PY{p}{)}
\PY{n}{d} \PY{o}{=} \PY{n}{band\PYZus{}dos}\PY{p}{(}\PY{n}{grid}\PY{p}{,} \PY{n}{energies}\PY{p}{,} \PY{n}{degeneracy}\PY{o}{=}\PY{l+m+mi}{2}\PY{p}{,} \PY{n}{num\PYZus{}threads}\PY{o}{=}\PY{l+m+mi}{4}\PY{p}{)}
\PY{n}{g} \PY{o}{=} \PY{n}{band\PYZus{}greens}\PY{p}{(}\PY{n}{grid}\PY{p}{,} \PY{n}{energies}\PY{p}{,} \PY{n}{degeneracy}\PY{o}{=}\PY{l+m+mi}{2}\PY{p}{,} \PY{n}{num\PYZus{}threads}\PY{o}{=}\PY{l+m+mi}{4}\PY{p}{)}
\end{Verbatim}

The factor of two applies only when spin is not already represented. The phonon interface adds eigenvectors for pair and projected calculations, and velocity matrices for the three-dimensional acoustic model; the latter is enabled explicitly. An isolation or frame-continuity failure raises an error. The public API documentation and Supplementary Sec.~\ref{S-sec:implementation} give sampling examples, input shapes, and compiled-language calls. \textsc{Eigen} and optional single-threaded \textsc{OpenBLAS} supply linear algebra, \textsc{pybind11} the Python binding, and \textsc{CMake} the compiled build~\cite{eigen,wang2013,pybind11}. The source uses the Apache License, Version 2.0.

The examples presented here demonstrate several forms of interoperability. The optional \textsc{Phonopy} adapter, \texttt{phonopy\_grid}, calls its Python interfaces and converts units and gauge to construct the grid input. The electronic example calls \textsc{BoltzTraP2} to read \textsc{VASP} output and evaluate its fit. The isotope example reads \textsc{ShengBTE} inputs and its exported results; the three-phonon comparison replaces an integration stage inside \textsc{ShengBTE}'s modular 2.x implementation~\cite{shengbte2}. Prepared integration data and node weights can be reused independently of the program that generated the bands.

The coarse-grid advantage can extend to integration cost. The Si DOS comparison in Fig.~\ref{fig:bulk-phonons}b meets its \SI{1}{\percent} broad-spectrum threshold with $27$ times fewer input wavevectors, with integration taking \SI{50.2}{\second} on $16^3$, compared with \SI{67.9}{\second} for tetrahedra on $48^3$, using two native threads. Total savings in applications depend on the cost of obtaining the richer inputs and on subsequent matrix-element contractions. Detailed accuracy--cost results are provided in Supplementary Table~\ref{S-tab:silicon-matched-cost}.

The cost depends strongly on the requested kernel and energy range. On an Intel Core i7-13700H, with \textsc{GCC} 15.2.0, \texttt{-O3}, four \textsc{OpenMP} threads, and single-threaded \textsc{BLAS}, the $12^3$ Si DOS scan at $1000$ queries takes \SI{37.8}{\second} for separate bands and \SI{85.8}{\second} with the full phonon treatment; the trace Green's function at $999$ queries takes \SI{258.0}{\second}. These full-spectrum scans differ from the acoustic BAs requests, where optical bands supply a smooth principal-value background. Its four host Green's matrices take \SI{29.2}{\second} on $12^3$ and \SI{43.0}{\second} on $16^3$, with process peaks of \SI{526}{MiB} and \SI{754}{MiB}. Each request assembles a full $1296\times1296$ spatial matrix before extracting the $477$ defect coordinates. Query lists, environment, and workload definitions are recorded in Supplementary Tables~\ref{S-tab:silicon-cost}--\ref{S-tab:projected-cost}.

Most of the Si DOS time is spent in pair and acoustic regions, whose matrix roots and radial partitions cost more than scalar cubic line integrals. \textsc{OpenMP} distributes work over cells, bands, acoustic pyramids, or energies. The contributions are accumulated in a fixed order, making repeated calculations bitwise reproducible across thread counts for a given build and machine. Projected calculations additionally parallelize integration along acoustic rays and the assembly of contributions for different lattice vectors. Three-dimensional projected paths integrate slabs, contract completed node planes with the eigenvectors, and release their weights; at most three planes and the local acoustic weights are retained. Energy chunks further bound temporary storage. The memory option controls the allocation of temporary weight buffers. Eigenvectors and velocity matrices require $O\pqty*{n^2N_q}$ input storage, and the returned matrices contribute additional memory. Optional progress callbacks identify stages and query chunks and support cancellation.

The automated test suite covers the numerical building blocks and their use through the public interfaces. Tests verify that Hermite patches reproduce the supplied values and gradients, that Bernstein bounds enclose the derivatives, and that polynomial roots and line integrals agree with known solutions or independent numerical calculations. Transverse-quadrature tests include energies at and immediately beside face extrema and saddles in every coordinate orientation, exercising coincident crossings and nearly singular limits. Closed-form geometries also test turning points just outside integration intervals in two and three dimensions, including two-dimensional pair and acoustic models. End-to-end tests compare DOS and Green's functions with analytic models and direct numerical integration in one, two, and three dimensions. The real part of the Green's function is checked separately, using numerical Hilbert transforms and independently evaluated principal-value integrals. Phonon tests exercise touching pairs, the acoustic block at $\Gamma$, flexural branches, and mirror sectors. They also check that changing eigenvector phases or the basis within a treated subspace does not change the calculated observables.

Further tests check physical normalization and consistency between outputs: each band contains one state, projected densities sum to the total DOS, and the trace of a Green's matrix agrees with the scalar Green's function. Integration weights must reproduce the corresponding spectra when contracted with the appropriate numerators. Rotations within degenerate eigenspaces test the basis dependence of projected results and trace preservation under nodal averaging. Three-phonon tests check state counts for composite bands and agreement between sparse and dense weight arrays. Software tests cover input validation, array layouts, and agreement between language interfaces. Tests also check bitwise agreement across \textsc{OpenMP} thread counts for spectra, transport tensors, and projected quantities. Stored reference outputs provide regression checks against unintended changes. These automated checks complement the material-specific convergence studies presented here; the independent reference calculations for those studies are described in Supplementary Sec.~\ref{S-app:reference-data}.

\subsection{Applicability and limitations}
\label{sec:limitations}

\textsc{TresSerols} is most effective for smooth bands and isolated subspaces of the sizes treated explicitly. Resolving competing pair assignments does not provide a general block model for contacts involving more than two bands away from $\Gamma$: bands without an accepted pair remain scalar. Non-smooth composite bands likewise require convergence checks. Transverse quadrature and numerical tracing of small fold features are not certified by the scalar monotonicity test. Acoustic fits require a smooth isolated subspace and physically consistent force constants. The three-dimensional acoustic model does not supply nonanalytic electrostatic corrections. Ordinary polynomial band interpolation cannot represent a direction-dependent optical limit at $\Gamma$. We also tested an extension with an explicit angular term near $\Gamma$ that reproduces this behaviour, but it did not improve the results on the grids examined. This extension will be included in a future release.

If the user provides a non-primitive description of a crystal as input, band folding can reduce interpolation accuracy even though the exact DOS per unit volume is unchanged. At comparable physical wavevector spacing, folding mainly affects local per-band interpolation where the band ordering changes across the corners or derivative stencil of a cell. Band reordering across cell corners also affects tetrahedron integration. A global per-band Fourier fit such as \textsc{BoltzTraP2}'s additionally has fewer input wavevectors constraining each folded band, since the smaller reciprocal cell distributes the samples among more separately fitted bands~\cite{madsen2018}. Keeping the same number of grid points instead increases the physical sampling density, so cell size alone does not determine the interpolation error.

For phonons, \textsc{TresSerols} can treat isolated two-band contacts jointly, but returns a pair to scalar interpolation if other bands prevent its isolation. A repeated cell still has three rigid-translation modes at $\Gamma$, but folding can bring additional branches into contact with the acoustic branches inside the fitting stencil. \textsc{TresSerols} rejects the acoustic treatment if it cannot isolate those three branches over the required stencil. Using a primitive-cell description avoids contacts introduced solely by folding.

These limitations make convergence of the requested observable essential, especially a small projected spectral weight. The defect benchmarks validate the integration for a fixed perturbation, while the three-phonon comparisons test convergence of the bare phase space. Complete transport calculations also require convergence of the physical inputs and matrix-element-weighted scattering rates.

\section{Conclusions}
\label{sec:conclusions}

\textsc{TresSerols} shows that accurate densities of states and Green's functions can be obtained from the grids already affordable in phonon calculations. Its local Hermite interpolation uses both frequencies and velocities to capture band curvature. We then evaluate the spectral integrals directly, obtaining both parts of the retarded Green's function without artificial broadening or a numerical Hilbert transform. For phonons, we extend this general per-band approach by treating selected groups of bands jointly. Small, fixed-size matrix models exploit the smoothness of their shared subspaces near band contacts and incorporate the known behaviour of the acoustic branches near $\Gamma$. These refinements resolve spectral features and low-frequency limits that individual-band interpolation handles poorly. Together, the interpolation and integration methods improve the accuracy obtained from each input wavevector, reducing the need for dense sampling in spectral and scattering calculations.

For lattice dynamics, the consequences reach from low-temperature thermodynamics to nonperturbative scattering. The bulk, layer, and nanotube examples resolve Debye and flexural behaviour on sparse grids, including the non-vanishing low-frequency DOS of quadratic flexural modes in layers. Projected acoustic quantities require the same attention to their numerators as to their isosurfaces: preserving the translational cancellations at $\Gamma$ is essential when small spectral weights determine a scattering rate. Neutral carbon substitution in \ce{BAs} tests this requirement directly, with full low-frequency rates within \SI{0.2}{\percent} of an independent reference on a $16\times16\times16$ grid. The \textsc{ShengBTE} comparison likewise demonstrates that more faithful energy-shell weights improve three-phonon phase-space convergence. These results establish a basis for carrying coarse-grid accuracy through to the quantities used by transport calculations.

The general per-band driver gives this approach a wider scope than lattice dynamics. It accepts band values and gradients independently of their physical origin, without constructing an interpolated matrix whose dimension grows with the number of atoms or orbitals. In the electronic examples, the same local band representation improves DOS, transport distributions, and occupied-state observables: the silicon transport-distribution error is nearly halved relative to the best tested tetrahedron variant on the standard DFT grid, and the iron benchmark demonstrates gains directly from unfitted eigenvalues and derivatives. Hybrid-functional and quasiparticle spectra are attractive further applications wherever consistent derivatives can be supplied, because the cost of obtaining additional input points can greatly exceed the cost of their subsequent integration. The \textsc{TresSerols} approach could also serve electronic response functions such as the Lindhard function.

The broader opportunity is to make accurate spectral integration reusable across physical calculations. A host Green's matrix can be reused for several defect models, while nodal weights can be contracted with different matrix elements or occupation factors. This separation is particularly valuable for large primitive cells and coupled scattering processes, where storage and wavevector-pair counts amplify the cost of dense inputs. The low-frequency host matrices in the defect example combine high spectral fidelity with modest time and memory requirements. The computational balance depends on the requested kernel, the cost of generating the inputs, and the scattering workload. Integrating these capabilities into phonon Boltzmann transport solvers is a natural next step, with the prospect of achieving levels of grid convergence that are currently impractical for full transport calculations. Higher-order projected numerators, more general joint-subspace models, and improved local error controls would broaden the range of systems that can benefit. The shared C++ core and Python, C, and Fortran interfaces provide a direct route to embedding these developments in existing software. \textsc{TresSerols} thus offers a foundation for treating high-fidelity DOS, Green's functions, and scattering weights as standard, interoperable components of electronic-structure and lattice-dynamics workflows.

\section*{Data and software availability}
\label{sec:data-software-availability}

The source code and documentation of \textsc{TresSerols} are available at \url{https://github.com/Theory-and-Simulation-at-INMA/TresSerols}. Version \texttt{1.0.0}, used for the calculations reported here, is archived on \href{https://doi.org/10.5281/zenodo.24716915}{Zenodo}. The version of \textsc{ShengBTE} interfaced with \textsc{TresSerols} and used for the three-phonon calculations is available from its own \href{https://doi.org/10.5281/zenodo.24687176}{Zenodo archive}.

\section*{Acknowledgements}
 This research was funded in whole or in part by the Austrian Science Fund (FWF) [10.55776/P36129]. For open access purposes, the author has applied a CC BY public copyright license to any author-accepted manuscript version arising from this submission. It was also supported by the Spanish MICIU/AEI /10.13039/501100011033 and the European union FEDER through project PID2023-148359NB-C21. J.C. acknowledges Grant CEX2023-001286-S funded by MICIU/AEI /10.13039/501100011033.

\appendix
\section{Models, input data, and computational settings}
\label{app:models}

This appendix collects the physical models and input calculations used throughout the paper. Electronic $\bm{k}$-point meshes describe the underlying DFT calculations; phonon integration meshes are specified with each application. All numerical comparisons for a given model hold its physical input fixed.

\subsection{Analytic models}
\label{app:analytic-models}

The scalar tests use one-dimensional cosine bands, their square-lattice and simple-cubic sums, and the smooth periodic and polynomial bands specified in Supplementary Sec.~\ref{S-sec:hermite} and Fig.~\ref{S-fig:subdivision-certification}. In particular, the simple-cubic dispersion is $E\pqty*{\bm{u}}=4\sum_a\sin^2\pqty*{\pi u_a}$. These dimensionless models test interpolation and singular integration without a first-principles input. The controlled three-band model in Fig.~\ref{fig:pair-selection} is specified in Supplementary Sec.~\ref{S-sec:touching-pairs}. The illustrative mass defect in Fig.~\ref{fig:defects}a uses one normalized Debye branch with $g_\omega=3\omega^2/\omega_D^3$ for $0<\omega<\omega_D$ and a substituted mass $m_d=10m$; it is separate from the neutral-carbon calculation in \ce{BAs}.

The CsCl spring model is a synthetic test crystal from the \textsc{TresSerols} test suite, in dimensionless units. Two atoms with masses $1$ and $2.5$ occupy the sites $\pqty*{0,0,0}$ and $\pqty*{1/2,1/2,1/2}$ of a simple-cubic lattice with unit lattice parameter. Central springs connect every pair of atoms closer than $1.05$, namely the eight unlike nearest neighbours at distance $\sqrt{3}/2$ and the six like neighbours at unit distance, with stiffness $1/d^2$ at separation $d$. The model has the full cubic symmetry of the structure and touching optical bands, without the cost of a first-principles calculation.

\subsection{Phonon inputs}
\label{app:phonon-inputs}

Silicon phonon examples use the \texttt{Si} entry of the \href{https://almabte.bitbucket.io/database/}{\textsc{almaBTE} force-constant database}~\cite{carrete2017}, with $5\times5\times5$ harmonic and third-order supercells of the two-atom primitive cell. These force constants come from the original \textsc{ShengBTE} study~\cite{li2014}. The underlying DFT calculations used PW91 exchange and correlation and a plane-wave cutoff of \SI{319.07}{\electronvolt}. Gaussian smearing is \SI{0.01}{\electronvolt} and the electronic energy threshold is \SI{1e-8}{\electronvolt}. The $\Gamma$-centred electronic grids are $11\times11\times11$ for cell relaxation and $1\times1\times1$ for the displaced supercells.

The InAs isotope example uses the harmonic constants and dielectric data distributed in \textsc{ShengBTE}'s \texttt{Test-VASP} example~\cite{li2014}. Its $5\times5\times5$ supercell contains $250$ atoms, and the conventional lattice parameter is \SI{6.059141}{\angstrom}. The matching Born effective charges and dielectric tensor in \texttt{CONTROL} supply the nonanalytic electrostatic correction. For this material, \textsc{VASP} was used with PBE and PAW datasets, a \SI{311}{\electronvolt} cutoff, and an $11\times11\times11$ electronic mesh~\cite{li2014}.

The isotope comparison in Fig.~\ref{S-fig:isotope-scattering} uses $423$ positive squared-frequency queries on the matched $12\times12\times12$ phonon grid. The one-cell host matrices are evaluated in groups of at most $96$ energies, with scalar depth six, pair depth one, acoustic-block depth two, \texttt{gamma\_acoustic\_radius=2}, four native threads, and a \SI{128}{MiB} temporary-weight budget. The calculation record also includes selected $16$-energy controls to distinguish batching effects from changes to the integration kernel.

Graphene uses the two-atom structure and $8\times8\times1$ harmonic force constants from the \textsc{almaBTE} database~\cite{carrete2017}, obtained with the \textsc{VASP} calculation described in Ref.~\cite{lindsay2014}. That study uses PBE, a \SI{40}{\rydberg} plane-wave cutoff, equivalent to \SI{544.23}{\electronvolt}, and a $6\times6\times1$ electronic mesh for the ground-state structure. Force constants are obtained from $\Gamma$-only self-consistent calculations in $128$-atom supercells. The constants used here are corrected for rotational invariance with the internal-coordinate method and software of Ref.~\cite{carrete2016}, yielding the supplied $9\times9\times1$ representation and recovering the quadratic flexural branch. This representation has in-plane lattice parameter \SI{2.468}{\angstrom} and cell height \SI{14.5}{\angstrom}; the original DFT study reports \SI{17}{\angstrom} vacuum spacing between periodic layers~\cite{lindsay2014}.

The monolayer \ce{MoS2} constants are the matched exports before and after rotational enforcement from the calculations of Ref.~\cite{mahendran2024}. The three-atom primitive cell has in-plane lattice parameter \SI{3.14880}{\angstrom} and height \SI{27.14312}{\angstrom}; its $8\times8\times1$ supercell contains $192$ atoms. The pristine force-constant model was fitted with \textsc{hiPhive}~\cite{eriksson2019} using recursive feature elimination and second-, third-, and fourth-order cutoffs of \SI{9}{\angstrom}, \SI{7}{\angstrom}, and \SI{3}{\angstrom}, respectively. Only its harmonic part enters the present calculations. The two sets of harmonic force constants were obtained before and after adjusting the fitted \textsc{hiPhive} parameters to satisfy the Huang and Born--Huang conditions. We use both arrays as supplied, with the rotationally enforced set supplying the DOS and acoustic-count comparisons. The underlying DFT calculations use \textsc{VASP} with PAW datasets and vdW-DF-cx, the cutoff and primitive-cell mesh in Table~\ref{tab:input-dft-settings}, \SI{0.1}{\electronvolt} Gaussian smearing, and a $\Gamma$-centred $2\times2\times1$ electronic mesh for the supercells~\cite{mahendran2024}.

The $\pqty*{6,6}$ \ce{WS2} nanotube uses the pristine force constants of the \textsc{PULGON} transport dataset~\cite{cen2026}, with $36$ atoms per axial unit cell, an axial period of \SI{3.20227}{\angstrom}, and a $1\times1\times4$ supercell. These constants are generated by finite displacements using \textsc{Phonopy} and the \textsc{Allegro} interatomic potential of that work, then corrected for translational and rotational invariance with \textsc{Pulgon-tools}~\cite{cen2026tools}. The potential is trained against \textsc{VASP} PAW calculations with PBE and D3 dispersion with Becke--Johnson damping, a \SI{500}{\electronvolt} cutoff, and a \SI{1e-8}{\electronvolt} electronic threshold~\cite{cen2026}; the single-wall electronic mesh is given in Table~\ref{tab:input-dft-settings}. 

\begin{table}[tbp]
  \centering
  \small
  \caption{Selected DFT settings from the input records and cited studies. MP denotes Monkhorst--Pack sampling. The InAs row records the original \textsc{ShengBTE} study, and the nanotube row describes reference calculations for potential training. The \textsc{almaBTE} Si and graphene rows give ground-state structure meshes; their supercell sampling is described in the text.}
  \label{tab:input-dft-settings}
  \setlength{\tabcolsep}{4pt}
  \begin{tabular}{@{}llrll@{}}
    \toprule
    Input & Functional & $E_{\mathrm{cut}}/\si{\electronvolt}$ & Electronic mesh & Calculation cell \\
    \midrule
    \textsc{almaBTE} Si & PW91 & \num{319.07} & $11\times11\times11$, $\Gamma$ & Primitive cell \\
    InAs~\cite{li2014} & PBE & \num{311} & $11\times11\times11$, MP & Primitive cell \\
    Graphene~\cite{lindsay2014} & PBE & \num{544.23} & $6\times6\times1$ & Primitive cell \\
    \ce{MoS2}~\cite{mahendran2024} & vdW-DF-cx & \num{260} & $12\times12\times1$, $\Gamma$ & Primitive cell \\
    Electronic Si & PBE & \num{306.68} & $17\times17\times17$, $\Gamma$ & Primitive cell \\
    Ferromagnetic Fe & PBE & \num{400} & $16\times16\times16$, $\Gamma$ & Primitive cell \\
    \ce{WS2} training~\cite{cen2026} & PBE-D3(BJ) & \num{500} & $1\times1\times8$, MP & Single-wall nanotube \\
    \bottomrule
  \end{tabular}
\end{table}

\subsection{Electronic inputs}
\label{app:electronic-inputs}

The silicon electronic example is the \texttt{Si.vasp} dataset distributed with \textsc{BoltzTraP2}~\cite{madsen2018}. Its \textsc{VASP} 5.4.4 output records the PBE PAW \texttt{Si 05Jan2001} potential with four valence electrons, eight bands, lattice parameter \SI{5.46711}{\angstrom}, a \SI{306.68}{\electronvolt} plane-wave cutoff, and a $\Gamma$-centred $17\times17\times17$ electronic mesh (Table~\ref{tab:input-dft-settings}). Gaussian smearing is \SI{0.01}{\electronvolt}. Band gradients are supplied by \texttt{LVEL}. This single DFT dataset supplies the common Fourier fit used in Sec.~\ref{sec:electronic-bands}; the grids sampled from that fit are numerical integration grids rather than additional DFT calculations.

For ferromagnetic bcc iron, the spin-polarized self-consistent \textsc{VASP} 6.6.1 calculation~\cite{kresse1996} uses PBE, the \texttt{PAW\_PBE Fe 06Sep2000} potential with eight valence electrons~\cite{bloechl1994paw,kresse1999}, lattice parameter \SI{2.866}{\angstrom}, a \SI{400}{\electronvolt} cutoff, and a $\Gamma$-centred $16\times16\times16$ electronic mesh (Table~\ref{tab:input-dft-settings}). Gaussian smearing is \SI{0.1}{\electronvolt}, the electronic energy threshold is \SI{1e-9}{\electronvolt}, and nonspherical PAW corrections are included. Non-self-consistent calculations retain the converged charge density with \texttt{ICHARG=11}, an electronic threshold of \SI{1e-10}{\electronvolt}, and $\Gamma$-centred $n\times n\times n$ meshes for $n\in\Bqty*{9,13,17,25,33,49,65,81}$. Each calculation includes $16$ bands per spin, of which the lowest $14$ are retained for integration. Gradients include the nonlocal and PAW terms and are obtained with \texttt{LVEL} and \texttt{LOPTICS}; the $48$ cubic operations unfold the irreducible nodes. Structures and input settings accompany the manuscript data.

\subsection{Neutral carbon substitution in BAs}
\label{app:defect-inputs}

The neutral $\mathrm{C}_{\mathrm{B}}$ example uses the pristine and defective force constants published with Ref.~\cite{fava2021}, available from \href{https://doi.org/10.5281/zenodo.4453192}{its data archive}. The $5\times5\times5$ supercell contains $250$ sites, and the conventional lattice parameter is \SI{4.81693}{\angstrom}. The published calculations use \textsc{VASP} with PAW datasets and PBE, finite displacements generated with \textsc{Phonopy}, and \SI{0.2}{\electronvolt} Methfessel--Paxton smearing with \texttt{ISMEAR=1}~\cite{fava2021}. The pristine host masses are \SI{74.9216}{\atomicmassunit} for As and \SI{10.811}{\atomicmassunit} for B; the substituted carbon mass is \SI{12.0107}{\atomicmassunit}. The charge state enters through the defective force constants, while mass normalization uses the pristine species throughout.

\textsc{Phonopy} enforces permutation symmetry and the translational sum rule for the host. Applying the same correction to the defective array preserves the original force-constant difference. We select $159$ sites within \SI{8}{\angstrom} of the substituted atom and retain force-constant differences for pairs separated by at most \SI{6}{\angstrom}. Alternating projections impose the translational sum rule and the pair cutoff before host-mass normalization. The resulting perturbation has $477$ displacement coordinates and is identical in the integration comparisons. These cutoffs define the localized model; the numerical comparisons hold it fixed rather than establishing defect-supercell convergence. Scattering rates are averaged over symmetry-equivalent incident wavevectors only after evaluating the Born or full $t$-matrix expression with the computed host Green\textquotesingle s matrix. The point-group operations must preserve the localized mass and bond perturbations, with basis-site cell shifts included in the real-space symmetry check. The individual rates and their spread are retained as convergence diagnostics; the Green\textquotesingle s matrix entering the scattering calculation is not point-group averaged.

\section{Independent reference validation}
\label{app:reference-data}

Different questions require different references. The broad-spectrum Si comparison uses $64^3$ tetrahedra evaluated directly at the same $401$ queries; its DOS norm excludes $W\le\SI{30}{\radian\squared\per\pico\second\squared}$. All three scalar/pair/acoustic DOS plans in this article are compared against that same evaluation. The separate real-part check uses a Hilbert transform of a finely sampled DOS. Electronic references are converged integrals of a common band fit or fixed DFT potential, cross-checked by denser grids and optimized tetrahedra. The full protocols and numerical residuals are in Supplementary Secs.~\ref{S-app:dense-references} and~\ref{S-sec:electronic-bands}.

For the acoustic limit, direct IFC Fourier sums provide independent contour references for Si and BAs, with no \textsc{TresSerols} interpolation. Angular, radial, contour, and outer-domain refinements test both spectral parts; Si variations are below \num{5e-8} in the real part and \num{2e-10} in the imaginary part at the tested low-frequency points. The BAs full rates vary by less than \SI{0.02}{\percent} under the reference refinements, with separate real-axis checks. An acoustic-slope calculation also tests the Debye coefficient. Contour construction and physical support checks are given in Supplementary Secs.~\ref{S-app:low-frequency-reference} and~\ref{S-app:defect-reference}.

Layer counts locate isofrequency crossings by direct diagonalization along rays and integrate the enclosed area; they do not use bicubic interpolation. Nanotube counts use $8000$ midpoint intervals with time-reversal symmetry, giving an absolute resolution of $1/8000$ per sorted branch. Dense $600^2$ layer spectra are checked against $1200^2$ for \ce{MoS2}, changing the normalized DOS by \SI{0.053}{\percent}. These independent constructions establish the reference accuracy relevant to each test. Stored library results serve merely as regression checks, and not as a measure of accuracy. Supplementary Sec.~\ref{S-app:lowdim-counts} gives the settings and limitations.

\clearpage
\pdfbookmark[0]{Supplementary material}{supplementary-material}
\section*{Supplementary material}
\counterwithout{equation}{section}
\setcounter{section}{0}
\setcounter{subsection}{0}
\setcounter{subsubsection}{0}
\setcounter{equation}{0}
\setcounter{figure}{0}
\setcounter{table}{0}
\renewcommand{\thesection}{S\arabic{section}}
\renewcommand{\theequation}{S\arabic{equation}}
\renewcommand{\thefigure}{S\arabic{figure}}
\renewcommand{\thetable}{S\arabic{table}}
\renewcommand{\theHsection}{supp.\arabic{section}}
\renewcommand{\theHsubsection}{\theHsection.\arabic{subsection}}
\renewcommand{\theHsubsubsection}{\theHsubsection.\arabic{subsubsection}}
\renewcommand{\theHequation}{supp.\arabic{equation}}
\renewcommand{\theHfigure}{supp.\arabic{figure}}
\renewcommand{\theHtable}{supp.\arabic{table}}
\AddToHook{cmd/section/before}{\FloatBarrier}

This supplementary material develops the constructions and validation protocols described in the main text, using its notation and normalization. Polynomial quadrature and smooth phonon numerators come first, followed by scattering conventions, independent references, and electronic controls. The final section records benchmark workloads and calling conventions. Physical models, provenance, and DFT settings are collected in \ref{app:models} of the main text. Numbers prefixed by S refer to this supplementary material; other cross-references refer to the main text.

\section{Polynomial construction and quadrature controls}
\label{S-sec:general-engine}

The main text describes the scalar integration path. This section supplies the derivative construction, polynomial bounds, and transverse partitions used by that path, and distinguishes interpolation error from unresolved integration geometry.

\subsection{Mixed derivatives and continuity}
\label{S-sec:hermite}

The tricubic polynomial in Eq.~\eqref{eq:tricubic-patch} of the main text is determined by its value, three first derivatives, three second mixed derivatives, and third mixed derivative at each corner~\cite{lekien2005}. Their map to the $64$ coefficients is fixed. If $h_a$ is the cell spacing, every derivative is multiplied by its corresponding product of spacings before entering this cell-local map. Only values and first derivatives are supplied. Writing $D_a^0$ for periodic centred differences, the remaining derivatives are estimated from
\begin{equation}
  \widehat{\diffp{E}{u_a,u_b}}
    =\frac12\bqty*{D_a^0\pqty*{\diffp{E}{u_b}}
                    +D_b^0\pqty*{\diffp{E}{u_a}}},\qquad a\ne b.
  \label{S-eq:mixed-derivatives}
\end{equation}
Applying $D_3^0$ to the estimate of $\diffp{E}{u_1,u_2}$ gives the third mixed derivative. The second-order difference errors acquire factors $h_a h_b$ or $h_1h_2h_3$ in local coordinates, preserving fourth-order value accuracy for smooth bands. Shared corner data give continuous values and first derivatives across faces; second derivatives need not be continuous.

The interpolation test in Fig.~\ref{fig:engine}a of the main text uses the nonseparable periodic band $E=3-\sum_{a<b}c_ac_b+\pqty*{1-c_1c_2c_3}/2$, with $c_a=\cos\pqty*{2\pi u_a}$. Errors are maxima at $400$ fixed random points. The corresponding gradients converge at third order. On an $8^3$ grid, the largest face jumps are \num{8.6e-14} in value and \num{1.7e-12} in gradient, consistent with roundoff. The regular-energy simple-cubic test in Fig.~\ref{fig:engine}c of the main text uses both centred grids and grids shifted by one quarter of a spacing in each direction. Its count and DOS approach the independent convolution reference at approximately fourth order. These tests concern smooth bands and regular queries, rather than uniform convergence at critical energies.

\subsection{Bernstein bounds and residual leaves}
\label{S-sec:octree}

After mapping a sub-box $B$ to the unit cube, the same polynomial has the Bernstein form~\cite{farouki1988,saye2022}
\begin{equation}
  P|_B=\sum_{i,j,k=0}^3 b^B_{ijk}B_{i,3}\pqty*{t_1}B_{j,3}\pqty*{t_2}B_{k,3}\pqty*{t_3},\qquad
  B_{i,n}\pqty*{t}=\binom ni t^i\pqty*{1-t}^{n-i}.
  \label{S-eq:bernstein-patch}
\end{equation}
The Bernstein basis functions are nonnegative and sum to one, so the polynomial's value lies between the smallest and largest coefficients throughout the box. Along the first axis, derivative coefficients are $3\pqty*{b^B_{i+1,j,k}-b^B_{ijk}}$. A strict common sign certifies a monotonic direction throughout the box. De Casteljau subdivision restricts the polynomial exactly to the eight children without refitting. The restriction and derivative-coefficient routines are adapted from \textsc{Algoim}~\cite{algoim}, under its BSD-style licence. Among the certified directions, we choose the one with the largest guaranteed minimum magnitude of the derivative, evaluated in box-local coordinates. Subtracting an energy changes no derivative, allowing the decomposition to be reused across queries. These operations implement the height-function reduction described in the main text and motivated by Saye's work~\cite{saye2015,saye2022}.

A critical point prevents certification, so subdivision stops at a finite depth. Unresolved leaves also occur near contacts of sorted bands. For a query energy outside the leaf's Bernstein bounds, the DOS contribution is zero. The leaf contributes zero to the cumulative count below the lower bound and its full normalized volume above the upper bound. A sufficiently separated principal-value query uses a tensor Gauss--Legendre rule, up to $32$ nodes per axis, selected by a bound on a product of Bernstein ellipses~\cite{trefethen2019}. On the Green's-function path, this bound is first tested for the whole scalar cell, so only queries requiring finer treatment reach its leaves. The remaining queries on unresolved leaves use a sampled spectral density, rather than pointwise reciprocal-denominator sums.

For multiple far-spectrum queries, the scalar path reuses Chebyshev moments of the positive quadrature measure. If the polynomial range is enclosed by $\bqty*{c-R,c+R}$ with $R>0$, these moments are sums of $T_k\pqty*{\pqty*{P-c}/R}$ with the rule's weights; constant patches have a direct far-spectrum resolvent. A short resolvent series then replaces a new sum over all quadrature nodes at each query. The omitted series tail has its own bound, in addition to the quadrature bound. Certified leaves can similarly reuse moments of their line rules, but only where bounds exclude both crossings and nearby transverse singularities. This accelerates evaluation of the same scalar interpolant.

For a residual leaf $B$, the interpolant is evaluated at the centres $\bm{x}_s$ of $24^3$ equal sub-cells, each carrying $\Delta v=\vqty*{B}/24^3$. These are midpoint samples; including the leaf faces with the same weights would bias the spatial rule. Let $w_s=P\pqty*{\bm{x}_s}$ span $\bqty*{w_{\min},w_{\max}}$. For a nonconstant sample set, define
\begin{equation}
  h=\frac{w_{\max}-w_{\min}}{48},\qquad
  c_j=w_{\min}+\pqty*{j+1}h,\qquad j=0,\ldots,46.
  \label{S-eq:residual-nodes}
\end{equation}
Each sample shares its mass linearly between its nearest nodes, with shares $\chi_{sj}$ summing to one; samples beyond the first or last node go entirely to that end node. The nodal masses and density are
\begin{equation}
  M_j=\Delta v\sum_s\chi_{sj},\qquad
  \rho_B\pqty*{w}=\sum_j M_j\Lambda_j\pqty*{w},\qquad
  \Lambda_j\pqty*{w}=\frac1h\max\Bqty*{0,1-\frac{\vqty*{w-c_j}}h}.
  \label{S-eq:residual-density}
\end{equation}
The triangular functions $\Lambda_j$, each normalized to unit area, vanish at both endpoints of the sampled energy range and outside it. Thus $\rho_B$ is continuous, nonnegative, and has total mass $\vqty*{B}$. Placing its end nodes inside the range avoids both spectral leakage beyond the samples and density jumps at the endpoints.

The residual count and DOS are the exact integral and value of this approximate density. Its principal value is also analytic:
\begin{equation}
  \begin{aligned}
    N_B\pqty*{E}&=\int_{-\infty}^E\rho_B\pqty*{w}\dl{w},\qquad
    g_B\pqty*{E}=\rho_B\pqty*{E},\\
    \Re G_B\pqty*{E}&=\sum_j\frac{M_j}{h}K\pqty*{\frac{E-c_j}{h}},\\
    K\pqty*{t}&=\varphi\pqty*{t+1}-2\varphi\pqty*{t}+\varphi\pqty*{t-1},\qquad
    \varphi\pqty*{t}=t\log\vqty*{t},\quad\varphi\pqty*{0}=0.
  \end{aligned}
  \label{S-eq:residual-kernels}
\end{equation}
For large $\vqty*{t}$, equivalent \texttt{log1p} expressions avoid cancellation in $K$, which tends to $1/t$. The DOS and principal value are an exact Hilbert pair for this density, without a numerical transform. This statement concerns the residual density model; the separated-energy Gauss rule above continues to integrate the original patch. If all samples coincide, the implementation instead uses a point mass for the count and resolvent and a DOS box of width \num{1e-9} in the supplied spectral units.

Corner and phase-weighted moments use the same construction, with each sample mass multiplied by its nodal shape function and, where needed, its lattice phase. For velocity or three-phonon integrands evaluated at quadrature points, a sample carries $\Delta v\sum_j\chi_{sj}\Lambda_j\pqty*{E}$; only samples within two node spacings can contribute. Summing corner weights therefore recovers the scalar residual density. The energy resolution follows the sampled leaf range and shrinks under spatial refinement; it is independent of the query spacing. Increasing depth tests this approximation, whereas refining only the query list does not.

\begin{figure}[tbp]
  \centering
  \includegraphics[width=90mm]{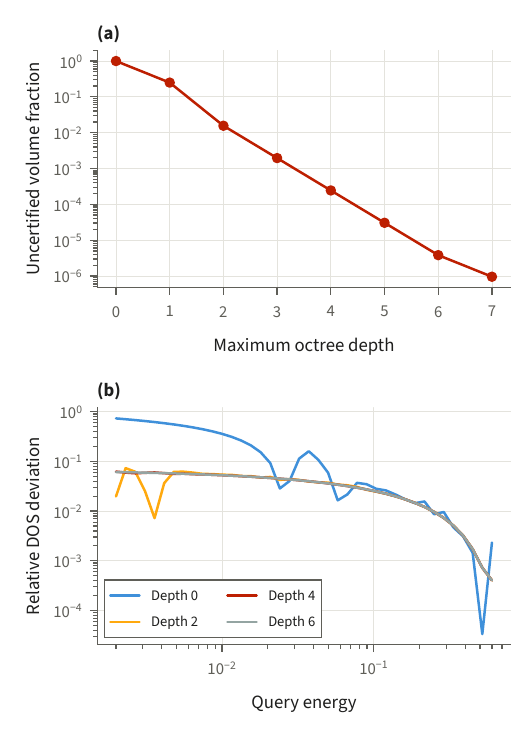}
  \caption{Depth controls for two distinct tests. (a) Uncertified volume for a three-dimensional polynomial with an interior minimum. (b) DOS discrepancy near the minimum of $E=4\sum_a\sin^2\pqty*{\pi u_a}$ on a fixed $8^3$ grid, computed against an independent reference for the exact band. Increasing depth reduces residual-density error while leaving the band-interpolation error.}
  \label{S-fig:subdivision-certification}
\end{figure}

Figure~\ref{S-fig:subdivision-certification} separates the unresolved-volume diagnostic from the actual DOS discrepancy. The latter is measured against the exact band, so its depth dependence eventually exposes the interpolation error left on a fixed input grid. Standard scalar results do not return a separate residual-leaf spectrum; depth and input-grid refinement must therefore be checked separately.

\subsection{Root evaluation}
\label{S-sec:line-integrals}

The scalar line integrals are given in Eqs.~\eqref{eq:line-count-dos} and~\eqref{eq:line-principal-value} of the main text. A certified monotone line crosses the isosurface at most once. Comparisons of the energy with the endpoint values establish whether a crossing exists; safeguarded Newton iteration then finds it within that bracket. This spectral contribution is independent of logarithm branches and of any tolerance used to classify complex roots. For the principal value, Cardano's formula is evaluated in complex arithmetic with a cancellation-resistant radical. Nearly coincident roots use limiting expressions to avoid subtracting large partial fractions. Off-spectrum lines use bounded Gauss rules, caching polynomial values across energies.

The block and projected paths share a treatment of rational line integrals, including polynomial numerators and lattice phases. Roots near the line are refined when necessary before forming residues from the derivative of the denominator. Numerically coincident poles use confluent expressions that evaluate the combined contribution without subtracting large terms. Nearby complex-conjugate poles remain distinct when their separation resolves a narrow physical feature. A pole exactly at a line endpoint uses the finite part of the primitive, consistently on adjacent pieces; this endpoint convention does not remove genuine spectral singularities. The scalar cubic keeps its closed forms, with additional root refinement when two Cardano roots are close. For block face and edge breakpoints, near-real root clusters are refined before their real or complex character is classified, preventing the preceding query's root estimates from changing the transverse partition.

When only real spectral crossings are needed, the pair and acoustic-block lines and acoustic radial panels can search for them directly instead of computing all complex roots. This reduces the cost of root finding by excluding roots that make no contribution to the delta-function integral. Bernstein coefficients of one strict sign exclude a crossing. Otherwise, subdivision and the sign-variation bound isolate simple real roots, which are refined by Newton iteration constrained to their brackets. Rounding bounds enter the sign tests. Endpoint roots, closely spaced roots, and intervals that cannot be resolved safely retain the full complex-root treatment. Principal-value requests continue to use the complex poles; projected spectral moments also retain their full root treatment where required by their numerators.

For ordinary block patches, partial fractions include all poles; without a lattice phase, any polynomial quotient is integrated exactly. Phase-weighted terms combine analytic singular subtraction with quadrature of the smooth remainder, as described in Sec.~\ref{S-sec:projected-greens}. Lines whose poles are all far away instead use a $16$-point Gauss--Legendre rule. The higher-degree acoustic polynomial requires a different choice: roots far from a radial panel can be poorly determined, so only nearby poles are subtracted analytically and the smooth remainder is integrated with the same $16$-point rule. This avoids making the acoustic principal value depend on inaccurate distant roots. These line-integration procedures apply to both scalar spectra and matrix numerators. The remaining transverse integrals use the partitions described below.

\subsection{Transverse quadrature}
\label{S-sec:transverse}

For a leaf with integration coordinate $x\in\bqty*{\ell,r}$ and transverse coordinates $\pqty*{y,z}$, define $P_\ell\pqty*{y,z}=P\pqty*{\ell,y,z}$ and $P_r\pqty*{y,z}=P\pqty*{r,y,z}$. A crossing exists only where the query lies between these face values. Their level curves partition the transverse domain: the line DOS jumps across a face crossing, the count has a kink, and the principal value has a logarithmic singularity. At fixed $z$, cubic equations locate crossings in $y$. The outer interval must also be split when a crossing reaches an edge or two inner roots merge, satisfying
\begin{equation}
  P_b\pqty*{y,z}=E,\qquad \diffp{P_b}{y}=0,\qquad b\in\Bqty*{\ell,r}.
  \label{S-eq:transverse-turning}
\end{equation}
Stationary-point families are traced once per leaf from $33$ initial outer positions, refining changes in root count and extrema of their band values. Per query, bisection locates intersections with the energy, including equality at stored samples, extrema and endpoints. This tracing is numerical; the analytic line integral alone does not resolve the transverse geometry.

The resulting intervals use six-point Gauss--Legendre rules, with transformations selected by the nearby geometry (Table~\ref{S-tab:transverse-cases}). A regular endpoint needs no transformation. For an interval $\bqty*{a,b}$ and a real singular point $s\le a$, grading towards that point uses
\begin{equation}
  q=s+\pqty*{b-s}\tau^k,\qquad
  \tau\in\bqty*{\pqty*{\frac{a-s}{b-s}}^{1/k},1},\qquad
  \dl{q}=k\pqty*{b-s}\tau^{k-1}\dl{\tau}.
  \label{S-eq:graded-quadrature}
\end{equation}
The reflected map treats the right endpoint. At $s=a$, the map softens an endpoint singularity; when $s<a$, its positive lower limit resolves a nearby singularity outside the interval. Inner logarithmic endpoints use $k=4$ on the nearest quarter of the interval and plain quadrature on the remainder, avoiding poor sampling of its far end. Outer turning points use $k=2$, which removes the leading square-root behaviour. If both ends need outer grading, each half is treated towards its respective end.

\begin{table}[tbp]
  \centering
  \small
  \caption{Transverse quadrature on certified three-dimensional scalar leaves. The inner coordinate is integrated first, at each node of the outer rule. Transformations concentrate nodes near actual or nearby singularities; they do not adapt to an estimated integration error.}
  \label{S-tab:transverse-cases}
  \begin{tabular}{@{}p{0.26\textwidth}p{0.32\textwidth}p{0.34\textwidth}@{}}
    \toprule
    Geometry & Behaviour & Treatment \\
    \midrule
    Regular interval & Smooth line integral & Plain six-point Gauss--Legendre rule \\
    Face crossing & DOS jump, count kink, principal-value logarithm & Split at the crossing; fourth-power inner grading near the singular end \\
    Edge crossing or face turning point & Change in the inner partition; algebraic or logarithmic outer behaviour & Split the outer interval; second-power grading \\
    Real crossing just outside an interval & Smooth but rapidly varying principal value & Grade towards its actual location, with a positive transformed lower limit \\
    Turning point just beyond a face & Nearby inverse-square-root singularity in the spectral weight & Estimate its location and refine the neighbouring interval with graded and geometrically spaced pieces \\
    Nearby conjugate roots & Finite, narrow transverse feature & Local hyperbolic-sine transformation \\
    Stationary curve narrowly missing the energy & Sharp outer variation without a real turning point & Locate the near miss from its extremum or endpoint continuation and transform locally \\
    Coincident crossings or endpoints & Limiting singular geometry & Merge partitions while preserving the singular classification \\
    \bottomrule
  \end{tabular}
\end{table}

A nearby conjugate pair $c\pm i d$, with $d>0$, instead motivates
\begin{equation}
  q=c+d\sinh u,\qquad
  u\in\bqty*{\operatorname{arsinh}\pqty*{\frac{a-c}{d}},\operatorname{arsinh}\pqty*{\frac{b-c}{d}}},\qquad
  \dl{q}=d\cosh u\dl{u}.
  \label{S-eq:sinh-quadrature}
\end{equation}
This transforms a factor $\bqty*{\pqty*{q-c}^2+d^2}^{-1/2}\dl{q}$ into $\dl{u}$ and resolves the corresponding logarithm. The implementation applies it over the nearest quarter of a piece, using two six-point rules in the transformed coordinate and plain quadrature on the remainder. Complex roots here describe near singularities of the transverse integrand, not additional physical crossings of a monotone line.

A root is treated as nearby when its Bernstein ellipse parameter, after mapping the interval to $\bqty*{-1,1}$, is below $\rho_*=1.5+\sqrt{1.25}$. This is the ellipse through a real point one quarter of the interval length beyond an end. This geometric threshold determines whether to apply the local quadrature transformation. The far-spectrum quadrature uses the separate error bound described in the main text. Near misses of stationary curves are estimated from their value and curvature at an extremum, or from their value and slope at an endpoint. Conjugate roots whose imaginary separation is less than \num{1e-6} of the coordinate interval are treated as a real limiting turning point. Coincident events retain the singular classification even at natural leaf ends. A limiting double crossing classified as a turning point uses second-power grading, including on the inner axis; this affects quadrature placement, not the endpoint test for a physical line crossing. Crossing and near-miss tests use direct comparisons, avoiding products of small differences that could underflow and conceal a crossing.

An isosurface of the local polynomial can turn just outside the box, where the derivative along the reduction axis vanishes. Inside the box the derivative can remain strictly nonzero, yet its inverse in the line's DOS contribution varies rapidly near the projected turning point. At inner face crossings and outer turning breakpoints, a second-order expansion estimates this exterior point. In three dimensions, Newton iteration refines the estimate by solving the isosurface and zero-derivative equations simultaneously on the tricubic polynomial. Estimates that fail to converge, lie on the wrong side, or cannot be distinguished from roundoff leave the existing rule unchanged. For a sufficiently close exterior point at transverse distance $d$ from an interval end, the nearest piece has length $d/2$, subject to interval and roundoff limits, and is graded towards that end. The power is four on the inner axis and two on the outer axis. Subsequent pieces use plain quadrature and double in length. We search for exterior turning points locally at these breakpoints. In two dimensions, the estimate instead selects second-power grading towards the exterior point over the nearest half of the interval. The same two-dimensional rule is used by scalar leaves, pair models, and acoustic windows, with the turning point estimated from their respective polynomials.

\begin{figure}[tbp]
  \centering
  \includegraphics[width=90mm]{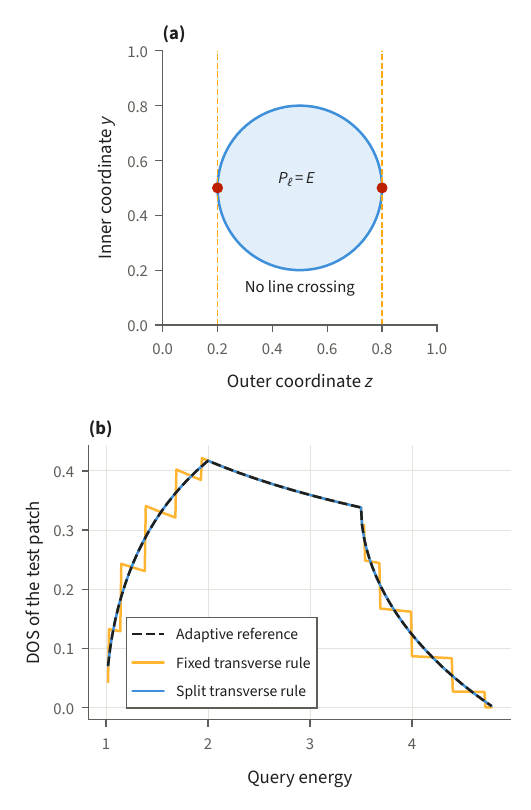}
  \caption{Transverse geometry and its numerical consequence. (a) Lower-face crossing contour for $P=x+\pqty*{y-1/2}^2+\pqty*{z-1/2}^2$ at $E=0.09$; its turning points determine outer splits. (b) A separate monotone patch, $P=1+2x+x^2/2+y^2+0.3xy^2$, integrated with fixed transverse nodes or with partitioning and endpoint smoothing. Independent adaptive quadrature supplies the reference. The panel isolates the effect of partitioning moving support. The two-dimensional production algorithm further refines the transverse rule.}
  \label{S-fig:transverse-quadrature}
\end{figure}

In three dimensions, the DOS and Green's-function paths share the transverse nodes. Pieces without crossings or nearby singular features reuse a prepared $6\times6$ rule. The production quadrature has fixed order: smooth but strongly curved pieces can remain under-resolved, and increasing maximum octree depth does not refine leaves already accepted as monotone. Figure~\ref{S-fig:transverse-quadrature} illustrates the need to partition moving support; Sec.~\ref{S-app:scalar-oracle} describes independent checks of the three-dimensional rules. Summing full leaf volumes recovers one state per band above its interpolated range.

\section{Smooth phonon models and matrix numerators}
\label{S-sec:phonon-refinements}
\label{S-sec:projected}

The phonon models use the periodic dynamical-matrix convention defined in Sec.~\ref{sec:periodic-gauge} of the main text. Their additional constructions concern alignment, local root geometry, and the transfer of smooth operator data into reusable weights.

\subsection{Smooth pair models}
\label{S-sec:touching-pairs}

An avoided crossing illustrates why a joint model can improve interpolation even without a real band contact. In a smooth local frame for an isolated pair, consider
\begin{equation}
  \bm{H}_B\pqty*{x}=W_0\bm{I}_2+a x\bm{\sigma}_z+g\bm{\sigma}_x,\qquad
  W_\pm\pqty*{x}=W_0\pm\sqrt{a^2x^2+g^2},\qquad a,g>0.
  \label{S-eq:avoided-crossing-scale}
\end{equation}
Here $x$ is a local wavevector coordinate, $2g$ is the minimum gap, and $a$ sets the slopes away from the crossing. The coefficients $S=2W_0$ and $\bm{v}=\pqty*{2g,0,2ax}$ are constant or linear. The eigenvalues are smooth for real $x$ when $g>0$, but change slope over a length $g/a$; for example, $\vqty*{\diff[2]{W_\pm}{x}[x=0]}=a^2/g$. If that length is small compared with a grid spacing, separate cubic Hermite interpolants can miss the curvature even with exact nodal values and slopes. Interpolating the matrix coefficients recovers this example exactly, independently of $g$. Fig.~\ref{fig:pair-selection} of the main text uses a periodic version of this construction.

The same scale follows from analytic continuation: the eigenvalue square root has branch points at $x=\pm ig/a$. Nearby complex singularities limit polynomial approximation of analytic functions~\cite{trefethen2019}. Here the polynomial degree is fixed, so the practical consequence is a growing need for grid resolution as $g/a$ decreases. For a general analytic isolated pair, the squared splitting is $\sum_a v_a^2$; its continuation uses these squares without complex conjugation. Its zeros can produce eigenvalue branch points while the matrix components remain analytic in the chosen local frame~\cite{kato1995}. A real contact is the zero-gap limit. Joint interpolation avoids this internal square-root obstruction, but still requires a smooth subspace separated from external bands and adequate integration of its eigenvalue sheets.

Interpolating $S$ and $\det\bm{H}_B$ independently need not preserve the nonnegative squared gap $S^2-4\det\bm{H}_B$. Near a contact, errors in this small difference are amplified by the square root in the eigenvalues. Interpolating the Pauli components instead represents the squared gap as $\sum_a v_a^2$, preserving its nonnegativity for real wavevectors.

In Fig.~\ref{fig:pair-selection} of the main text, the dimensionless periodic model is
\begin{equation}
  \begin{aligned}
    \bm{D}_0\pqty*{\bm{u}}&=\bm{H}_0\pqty*{\bm{u}}\oplus9,\\
    \bm{H}_0\pqty*{\bm{u}}&=4\bm{I}_2+\sin\pqty*{2\pi\pqty*{u_1-1/2}}\bm{\sigma}_z
       +\sin\pqty*{2\pi\pqty*{u_3-1/2}}\bm{\sigma}_x+0.07\bm{\sigma}_y.
  \end{aligned}
  \label{S-eq:pair-selection-model}
\end{equation}
Its two lower bands have finite minimum gap $0.14$ and remain separated from the third band. The input has $16^3$ nodes, spacing $h=1/16$, and shift $0.23h$ along each axis. A real unitary rotation mixing the second basis coordinate with the third gives $\bm{D}=\bm{R}\bm{D}_0\bm{R}^\dagger$, preserving every eigenvalue. Its angle is $\theta\pqty*{u_2}=\SI{80}{\degree}\exp\bqty*{-\pqty*{\sin\pqty*{\pi\pqty*{u_2-u_c}}/\pqty*{0.34\pi h}}^2}$, with $u_c=8.23h$. The narrow rotation changes the pair subspace too rapidly for some interpolation stencils: of $512$ candidate cells, $384$ pass the native overlap check and $128$ return to scalar interpolation. Removing the rotation admits all $512$. The figure uses these driver assignments with the acoustic model disabled, and displays one of the four periodic minimum-gap regions.

For the $n\times2$ eigenvector matrix $\bm{U}_B$ of an isolated pair, the reference $\bm{T}$ is its value at the cell's lowest corner. At each other corner the singular-value decomposition
\begin{equation}
  \bm{U}_B^\dagger\bm{T}=\bm{X}\bm{\Sigma}\bm{Y}^\dagger,\qquad
  \bm{Q}=\bm{X}\bm{Y}^\dagger,\qquad \bm{F}=\bm{U}_B\bm{Q}
  \label{S-eq:pair-frame}
\end{equation}
gives the closest aligned frame by polar decomposition~\cite{higham1986}. Arbitrary phases and degenerate rotations confined to the selected subspace cancel. The resulting block and its Pauli representation are defined in Eq.~\eqref{eq:pair-pauli} of the main text. Gradients of its components use the supplied dynamical-matrix derivatives, including frame changes, or finite differences of the aligned components when those derivatives are unavailable.

\subsection{Integration of pair models}
\label{S-sec:pair-integration}

At a regular isosurface, the pair model can be integrated through its characteristic polynomial:
\begin{equation}
  \mathcal{P}_B=\det\pqty*{W\bm{I}_2-\bm{H}_B},\qquad
  \Tr\bqty*{\pqty*{W\bm{I}_2-\bm{H}_B}^{-1}}
     =\frac{\diffp{\mathcal{P}_B}{W}}{\mathcal{P}_B}.
  \label{S-eq:block-characteristic}
\end{equation}
The polynomial is assembled in the centred form $\mathcal{P}_B=\pqty*{W-S/2}^2-\norm*{\bm{v}}^2/4$. Forming the small difference $W-S/2$ before squaring avoids cancellation between terms of order $W^2$ near an optical contact. The spectral integrand is $\delta\pqty*{\mathcal{P}_B}\vqty*{\diffp{\mathcal{P}_B}{W}}$. Aberth iteration supplies the complex poles of the degree-six line polynomial~\cite{aberth1973}. The iteration separates coincident root estimates to avoid false convergence. Where possible, the DOS path uses the real-crossing isolation described in Sec.~\ref{S-sec:line-integrals}. Two polynomial tests can certify that both sheets are monotonic along $x_a$ in the same direction:
\begin{equation}
  \begin{aligned}
    \mathcal{R}_a&=\pqty*{\diffp{S}{x_a}}^2-\sum_{b=1}^3\pqty*{\diffp{v_b}{x_a}}^2>0,\\
    \text{or}\qquad \mathcal{Q}_a&=\pqty*{\diffp{S}{x_a}}^2\norm*{\bm{v}}^2-\frac14\pqty*{\diffp{\norm*{\bm{v}}^2}{x_a}}^2>0.
  \end{aligned}
  \label{S-eq:pair-monotonicity}
\end{equation}
The first uses $\vqty*{\diffp{\norm*{\bm{v}}}{x_a}}\le\norm*{\diffp{\bm{v}}{x_a}}$ and can certify monotonicity through a contact. The second is less restrictive away from contact. A strict negative bound on $\mathcal{Q}_a$, where $\norm*{\bm{v}}>0$, instead certifies that the sheets are monotonic in opposite directions. Bernstein bounds test these signs throughout a box. Opposite-direction certification stops subdivision only below the original cube level: accepting an entire cube by this test can leave sharply varying principal values under-resolved by its transverse nodes. At the depth limit, a certified opposite direction can also select the reduction axis. Uncertified leaves include all crossings. Pair partitions follow face and edge intersections, whereas the scalar construction also traces stationary points (Sec.~\ref{S-sec:transverse}). Increasing \texttt{pair\_max\_depth} tests the unresolved pair quadrature separately from refining the input grid.

On the fixed $12^3$ silicon grid, increasing pair depth from one to two reduces the relative $L^2$ discrepancy against depth three from \SI{0.30}{\percent} to \SI{0.091}{\percent} for DOS and from \SI{0.26}{\percent} to \SI{0.12}{\percent} for the principal value over the $401$ common queries. These values measure quadrature convergence with the interpolated bands held fixed. The default pair depth is one; deeper subdivision is an observable-specific control, and individual errors need not decrease monotonically.

\subsection{Numerical pair selection}
\label{S-sec:pair-selection}

To identify candidate pairs, the driver estimates the distance to a contact from the local gap $\Delta_b=W_{b+1}-W_b$ and its gradient. With spacings $h_j$ along the reduced-coordinate axes, the dimensionless estimate at a node is
\begin{equation}
  d_b=\frac{\Delta_b}{\sqrt{\sum_j\pqty*{h_j\diffp{\Delta_b}{u_j}}^2}}.
  \label{S-eq:pair-distance}
\end{equation}
For an isotropic cone, $d_b$ gives the distance to the contact in grid units. For more general close bands, we use it as a local indicator for pair selection. A zero gap has $d_b=0$, while a positive gap with vanishing gradient gives no flag. Nodes with $d_b<1$ are clustered using periodic neighbour connections. A cluster spanning at most five nodes along every axis is classified as compact and left scalar in three dimensions; extended clusters select the cells incident on their nodes. Thus candidate cells can surround an exact contact or a sufficiently narrow avoided crossing, as in Fig.~\ref{fig:pair-selection} of the main text, but the detector does not guarantee selection of every close pair.

In each candidate cell, pairs are considered in increasing order of their smallest corner gap. Selecting a pair removes candidates sharing either of its bands, while disjoint pairs remain eligible. Pairs excluded by \texttt{allowed\_pairs} give way to allowed candidates; ties in gap favour the lower band indices. The selected pairs still undergo stencil isolation and overlap checks: an external band degenerate with the pair at a sampled node, or insufficient overlap of its subspace with the reference, returns the cell to scalar interpolation. The stencil includes neighbouring nodes needed for derivatives, so rejected cells can extend beyond the cell containing the rapid subspace change. Unclaimed bands and rejected pairs use the scalar engine. If eigenvectors are absent, candidate pairs also use scalar interpolation. Setting \texttt{resolve\_conflicts=False} instead leaves overlapping proposals scalar. Each band in each cell receives one treatment, so joint and scalar contributions do not overlap. This numerical selection avoids identifying band indices with fixed physical labels along an extended contact.

The Si DOS comparison is shown in Fig.~\ref{fig:bulk-phonons} of the main text. The corresponding real-part control decreases from \SI{2.24}{\percent} for separate bands to \SI{1.48}{\percent} with pairs on $12^3$. Both controls use $401$ common queries and $W>\SI{30}{\radian\squared\per\pico\second\squared}$, but have distinct references: direct-query $64^3$ tetrahedra for DOS and a fine-DOS Hilbert transform for the principal value (Sec.~\ref{S-app:dense-references}).

\subsection{Acoustic fitting and radial folds}
\label{S-sec:acoustic-gamma}

The degree-eight acoustic matrix in Eq.~\eqref{eq:acoustic-polynomial} of the main text is aligned to the mass-weighted translations using the three-column version of Eq.~\eqref{S-eq:pair-frame}. Values and gradients on the nonzero nodes of a $5^3$ stencil enter a weighted least-squares fit, scaled to retain sensitivity to the quadratic term. Omitting constant and linear terms imposes the acoustic origin. The model replaces the $64$ cells within two grid spacings of $\Gamma$; an optional surrounding region uses $3\times3$ Hermite blocks. Input acoustic--optical isolation and frame consistency are checked. A smooth polynomial does not supply direction-dependent polar electrostatic terms~\cite{gonze1997}.

Each octant is partitioned into three pyramids with apex at $\Gamma$, one for each outer face. Logarithmically spaced radial panels resolve the self-similar acoustic shells. For a fixed direction, roots of $\det\pqty*{W\bm{I}_3-\bm{H}_A\pqty*{\rho\bm{d}}}$ locate the shells, and analytic pole extraction precedes quadrature of the smooth principal-value remainder. Bernstein sign bounds on the characteristic polynomial and its first two $W$ derivatives can identify runs of radial panels lying entirely above or below the three sheets. Such runs require no spectral root search; their principal values use Gauss--Legendre rules with a separate error bound. The projected path includes the numerator and lattice phase in that bound. Directional partitions must resolve an isosurface's first contact with a face interior, which can create a closed contour before any edge crossing.

There is a second source of directional singularities. A smooth eigenvalue sheet can have an internal radial extremum where two roots merge. The associated ray directions form a fold curve on the pyramid base, across which the spectral integrand has inverse-square-root behaviour. Radial stationary-value families and their Hellmann--Feynman derivatives are tabulated once. Bicubic Hermite patches seed refinement of $\mathcal{P}_A=\diffp{\mathcal{P}_A}{\rho}=0$ at each energy, with direct root-count searches for changes in branch structure. Sorted-sheet crossings are excluded from this stationary-point construction. Additional transverse splits and endpoint smoothing resolve the folds. Spectra and projected moments use the same partition.

The model remains active over its fixed box, with ordinary interpolation outside; its boundary is included in the Si error curves of Fig.~\ref{fig:bulk-phonons}c of the main text. The independent acoustic reference in Sec.~\ref{S-app:low-frequency-reference} also tests the transport numerator. On $12^3$ at \SI{0.01}{\radian\per\pico\second}, $\Tr\bm{M}_\omega/g_\omega$ agrees with its acoustic-slope limit within \SI{0.13}{\percent}. Without the acoustic model, this low-frequency ratio is poorly resolved on the same mesh. This checks gradients in addition to shell volume.

\subsection{Operator moments and nodal contractions}
\label{S-sec:projected-greens}
\label{S-sec:node-weights}

\begin{figure}[tbp]
  \centering
  \includegraphics[width=90mm]{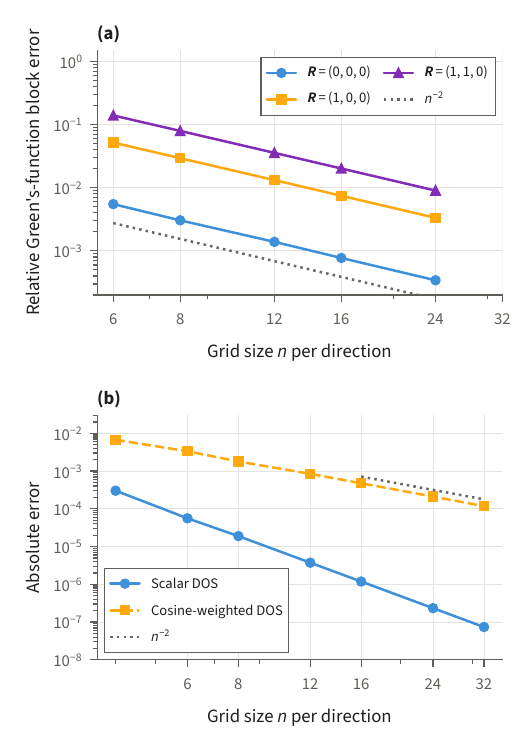}
  \caption{Numerator and phase controls. (a) CsCl on-site and off-site Green's-function blocks (\ref{app:analytic-models}) at $W=-0.3$ and $11$, outside the spectrum, against direct $40^3$ quadrature. Each error is the maximum element deviation divided by the maximum reference element. (b) Simple-cubic scalar DOS error at $E=2$ and DOS errors for a trilinearly interpolated $\cos\pqty*{2\pi u_1}$ numerator, maximized over $E=1,3,5,7$. The quantities use different norms and energies; their refinement trends test the distinct band and numerator accuracies.}
  \label{S-fig:projected-quantities}
\end{figure}

The main text defines projected spectra, Green's-function blocks, and their Hermitian principal-value and spectral parts. Ordinary scalar cells interpolate eigenvector products trilinearly. Their second-order numerator accuracy is distinct from the fourth-order band-value accuracy: it is not improved by solving the same isosurface more accurately. In contrast, the transport numerator follows from the patch gradient. Figure~\ref{S-fig:projected-quantities} tests these distinctions using independent scalar and off-spectrum matrix references (Sec.~\ref{S-app:model-references}). We also check assembly by comparing the graphene projected trace with the scalar DOS. The maximum relative residual is \num{1.8e-14}.

For the ordinary scalar construction, the weight in Eq.~\eqref{eq:weighted-node-sum} of the main text is assembled from individual grid cells. Let $\mathcal{C}_m$ denote the cells sharing node $m$, including periodic neighbours. With $\bm{u}_C\pqty*{\bm{x}}$ the map from the unit cube to cell $C$, write $P_C\pqty*{\bm{x}}=P\pqty*{\bm{u}_C\pqty*{\bm{x}}}$ and $\phi_{mC}\pqty*{\bm{x}}=\phi_m\pqty*{\bm{u}_C\pqty*{\bm{x}}}$. The cell contribution and assembled weight are
\begin{equation}
  \begin{aligned}
    w^C_{m,\delta}\pqty*{E}
      &=J_C\int_{\bqty*{0,1}^3}\phi_{mC}\pqty*{\bm{x}}
        \delta\pqty*{E-P_C\pqty*{\bm{x}}}\dl{x_1,x_2,x_3},\\
    w_{m,\delta}\pqty*{E}
      &=\sum_{C\in\mathcal{C}_m}w^C_{m,\delta}\pqty*{E}.
  \end{aligned}
  \label{S-eq:cellwise-node-weights}
\end{equation}
Here $J_C=h_1h_2h_3$ is the cell's normalized volume, as in the reduction to line integrals in the main text. In three dimensions $\mathcal{C}_m$ contains eight cells; each contributes through its own tricubic interpolant and the trilinear basis function for its corner $m$. The weights are summed, rather than averaged. Within each cell the eight corner basis functions sum to one, so summing the assembled nodal weights recovers the band's DOS without counting any cell volume twice. In two and one dimensions, the analogous construction uses four and two incident cells, respectively, and the corresponding lower-dimensional measure. When scalar and joint treatments coexist, only cells assigned ordinary scalar integration contribute to this scalar sum; the joint contributions are assembled as matrix weights. Acoustic fitting stencils need not be confined to the cells sharing a node, as described below.

Separate band integration can assign different nodal weights to modes with the same eigenvalue. Their sum is basis independent, but contracting unequal weights with individual polarization projectors is not. The \texttt{average\_degenerate} prescription, enabled by default, averages the scalar-channel contributions within each numerically degenerate group $\mathcal{D}$ at node $m$ before contraction. Writing $w^{\mathrm{sc}}_{mb}$ for those contributions at a fixed query gives
\begin{equation}
  \overline{w}_{m\mathcal{D}}=\frac{1}{\vqty*{\mathcal{D}}}\sum_{b\in\mathcal{D}}w^{\mathrm{sc}}_{mb},\qquad
  \sum_{b\in\mathcal{D}}\overline{w}_{m\mathcal{D}}\bm{e}_{mb}\bm{e}_{mb}^\dagger
    =\overline{w}_{m\mathcal{D}}\bm{P}_{m\mathcal{D}},
  \label{S-eq:degenerate-weight-average}
\end{equation}
where $\bm{P}_{m\mathcal{D}}$ is the projector onto the group's subspace. This preserves the summed weight and removes its dependence on the basis chosen inside that subspace. The operation applies separately to the spectral and principal-value weights, including each lattice translation, and does not change the band interpolants or the joint-block contributions.

Groups comprise consecutive bands at a node whose adjacent $W$ gaps do not exceed $\epsilon_{\mathrm{deg}}\max_{m,b}\vqty*{W_b\pqty*{\bm{u}_m}}$, with \texttt{degenerate\_tolerance} $\epsilon_{\mathrm{deg}}=\num{e-8}$ by default. This tolerance controls which near-degeneracies are treated as exact. The averaging is available for projected DOS, real-space Green's matrices, and delta-function weights in all three dimensions, and can be disabled with \texttt{average\_degenerate=False}. It does not apply to the separate composite-band engine for three-phonon processes.

If a degenerate eigenspace spans distinct joint blocks, rotations mixing those blocks can change their fitted contributions. The acoustic principal value can also remain numerically sensitive to the chosen frame. Enabling the averaging increases node-weight storage of the scalar accumulators by roughly one third in three dimensions and a factor of two in one and two dimensions, accommodated by smaller energy chunks within the projected-memory budget. These factors describe the increase in scalar weight-buffer storage.

The projected calculations for the material examples use this default. Averaging final scattering rates over symmetry-equivalent incident modes and degenerate incident subspaces, as done in the examples below, is a completely separate operation.

For a joint block, the operator transformation in Eq.~\eqref{eq:block-frame-numerator} of the main text places the numerator in the same aligned frame as the band model. Let $\bm{z}_s$ be the normalized eigenvectors of the fitted small matrix in this frame, with eigenvalues $W_s$. The corner moment is
\begin{equation}
  \bm{K}_{c,\delta}\pqty*{W}=\int_{\mathrm{cell}}\phi_c\pqty*{\bm{u}}
     \sum_s\bm{z}_s\bm{z}_s^\dagger
       \delta\pqty*{W-W_s}\dl{\mu},\qquad
  \phi_c\pqty*{\bm{x}}=\prod_a x_a^{c_a}\pqty*{1-x_a}^{1-c_a}.
  \label{S-eq:block-node-moment}
\end{equation}
Here $c_a\in\Bqty*{0,1}$. Rotating $\bm{K}_{c,\delta}$ back with $\bm{Q}_c\bm{K}_{c,\delta}\bm{Q}_c^\dagger$ expresses it in the corner's input eigenbasis before accumulation. This gives the band-space matrices in Eq.~\eqref{eq:matrix-weight-contraction} of the main text. Off-diagonal entries retain coherence inside the block; a rotation of the node eigenbasis transforms both factors of the contraction consistently.

The three-dimensional acoustic fit in Eq.~\eqref{eq:anchored-acoustic-numerator} of the main text uses differences between the nodal operator matrices and the exact matrix at $\Gamma$. Its linearity in those data distributes weights over the fitting stencil rather than only a cell's corners. For a wavevector-independent Hermitian operator annihilating translations, $\bm{A}\bm{F}\pqty*{0}=0$ and $\bm{F}\pqty*{\bm{x}}=\bm{F}\pqty*{0}+O\pqty*{\norm*{\bm{x}}}$ imply $\bm{F}^\dagger\bm{A}\bm{F}=O\pqty*{\norm*{\bm{x}}^2}$. The constant and linear terms cancel. Fixing the constant term at its exact value at $\Gamma$ prevents a spurious offset from overwhelming the small numerator. The symmetric fitting stencil captures the leading quadratic dependence on wavevector. Input translational constraints still have to hold, and polynomial fits do not guarantee positive projected weights on every finite mesh.

The lattice phase is kept in exponential form. We integrate the pole terms analytically using the phase at each pole, and evaluate the smooth remainder by numerical quadrature. The far-spectrum tensor bound includes both the polynomial numerator and the phase. For each query sufficiently far from a scalar cell's range, the matrix path can apply that rule to the whole cell when it is cheaper than treating its leaves; other queries retain their leaf integration.

When a line contributes to several lattice vectors, phase-independent pole terms are computed once and reused. Lattice vectors sharing a coordinate reuse its one-dimensional phase factor; the sums over far-spectrum acoustic panels are evaluated as matrix products. Block subdivisions are also reused across energy chunks within a call.

\subsection{Wire numerators}
\label{S-sec:one-dimensional}

Projected quantities require a separate construction because the acoustic eigenvectors at $\Gamma$ are arbitrary within their degenerate subspace, while each band's limiting polarization can depend on the side of the origin. Within two grid spacings of $\Gamma$, an aligned acoustic frame gives a smooth operator $\widetilde{\bm{A}}\pqty*{u}=\bm{F}^\dagger\pqty*{u}\bm{A}\pqty*{u}\bm{F}\pqty*{u}$. It is interpolated by a degree-four polynomial through the five nodes centred on $\Gamma$, including the operator's value at $\Gamma$ itself. Each band's projector in that frame is interpolated quadratically from the first three nonzero nodes on its own side. Contracting the two gives its scalar numerator, $\Tr\bqty*{\bm{\Pi}_b\pqty*{u}\widetilde{\bm{A}}\pqty*{u}}$, without assigning a unique individual-band eigenvector at $\Gamma$. For a wavevector-independent operator that annihilates the acoustic subspace, this symmetric interpolation retains the quadratic onset; linear interpolation of their nodal values would introduce an artificial term proportional to $\vqty*{u}$. The construction applies with or without the optional acoustic dispersion model, provided the grid resolves a smoothly aligned acoustic subspace. Outside this region, eigenvector products use linear interpolation and their accuracy remains generally second order.

\subsection{Layer models and mirror sectors}
\label{S-sec:two-dimensional}

On bicubic leaves, analytic line integration leaves one transverse coordinate for numerical quadrature. Just above a saddle lying inside a grid square, the inverse-gradient spectral weight can vary rapidly across these lines even after partitioning at face crossings. Transverse intervals are therefore refined by bisection, comparing the two half-interval estimates with the whole-interval estimate. The DOS path controls changes in $g$, while the Green's-function path controls changes in $\Re G$. The local absolute tolerances scale with the interval and line lengths. Bisection has its own depth limit, separate from the quadtree depth. This test controls quadrature refinement for the given interpolant. The requested tolerance may remain unmet at the bisection depth limit. Input-grid refinement separately tests interpolation accuracy. The corresponding scalar contributions to projected DOS, delta-function weights, and two-dimensional three-phonon weights use the DOS path's refined intervals for consistent contractions.

If the mirror representation $\bm{M}$ satisfies $\bm{M}^2=\bm{I}$ and commutes with the dynamical matrix at each wavevector, the phonons split into sectors with eigenvalues $+1$ and $-1$. \textsc{TresSerols} diagonalizes the mirror operator inside numerically degenerate subspaces and rotates the eigenvectors and velocity matrices consistently. Interpolation and pair selection then proceed separately in each sector. Point contacts are eligible for pair blocks in two dimensions, but competing proposals sharing a band remain scalar; the corner-gap priority of Sec.~\ref{S-sec:pair-selection} applies only in three dimensions. Crossings between opposite sectors require no joint block, and arbitrary mixtures returned by an eigensolver do not contaminate the sector assignment. In a layer where reflection exchanges atoms, the sector labels describe the symmetry of the full displacement pattern and need not imply purely in-plane or out-of-plane polarization.

The acoustic window uses this symmetry information to retain the expected acoustic scaling. For a stress-free layer, the two in-plane acoustic branches are linear, while the flexural acoustic branch is quadratic. The scalar window model has the form
\begin{equation}
  W_b\pqty*{\bm{q}}=
    \sum_{d\in\Bqty*{2,4,6,8}}\sum_{i+j=d}
       a_{b,ij}q_1^i q_2^j,
  \label{S-eq:layer-acoustic-model}
\end{equation}
with the degree-two terms removed for a designated flexural branch. When eigenvectors are supplied, a joint acoustic matrix model can instead retain polarization mixing, and its leading quadratic part is constrained to vanish on the flexural subspace. The model order is selected according to the data available in the fitting window. The polynomial entries of a joint matrix need not individually have the even-power structure of the scalar eigenvalue fit.

The matrix coefficients are fitted to values and gradients in frames aligned with the acoustic subspace at $\Gamma$. Each Hermitian matrix residual enters through its Frobenius norm, counting both entries of every off-diagonal pair, so the fitting objective is invariant under a common unitary change of acoustic frame.

Radial integration around $\Gamma$ resolves these models with area element proportional to $r\dl{r}$. For the scalar even polynomial, the substitution $s=r^2$ reduces the radial denominator to a polynomial of degree at most four. Its roots give the DOS, and partial fractions give the principal-value integral; numerical angular quadrature is split where the isosurface meets the window boundary. Joint models use the corresponding determinant and matrix numerators. The resulting low-frequency laws follow directly from $g_\omega\propto\omega^{d/p-1}$ for a branch with $\omega\propto q^p$ in dimension $d$: in a layer, linear branches contribute terms proportional to $\omega$, while the quadratic flexural branch contributes a nonzero constant. Bilinear interpolation supplies the projected numerators in ordinary cells. Within a joint acoustic window, the operator in the smooth frame is fitted with its constant term fixed by the $\Gamma$ node, as in Eq.~\eqref{eq:anchored-acoustic-numerator} of the main text. For an individually modelled branch that is the only zero-frequency mode in its mirror sector, its eigenvector at $\Gamma$ is unique up to phase, and that node similarly anchors its polar numerator fit. This includes the flexural branch of a planar layer in the odd sector. If a joint model cannot be used and an individually modelled branch remains degenerate at $\Gamma$ within its sector, the polar fallback is unanchored and the library issues a warning; the corresponding low-frequency projected quantities require a separate convergence check.

\begin{figure}[tbp]
  \centering
  \includegraphics[width=90mm]{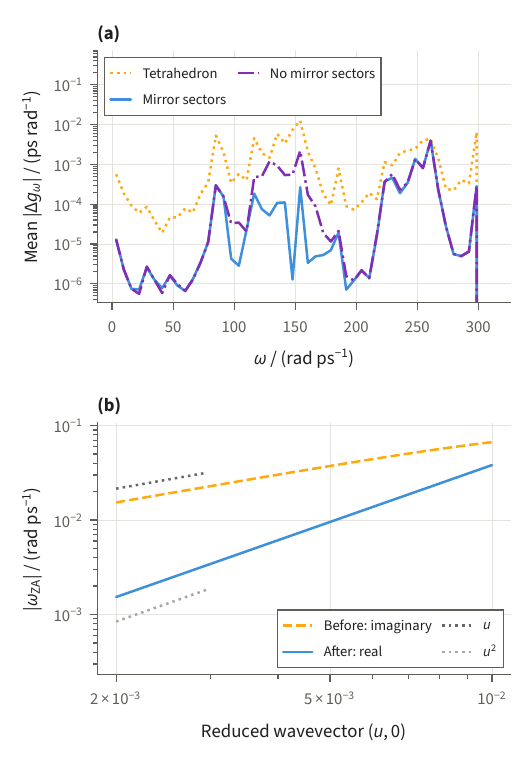}
  \caption{Two distinct layer controls. (a) Graphene DOS discrepancies averaged over $20$ successive frequency samples, equivalent to \SI{1}{\tera\hertz} windows before angular-frequency conversion, on the same $24^2$ inputs with and without mirror sectors. (b) Direct \ce{MoS2} ZA frequencies before and after rotational enforcement: the raw branch is imaginary in this interval, while the corrected branch is real and quadratic. Magnitudes are plotted; dotted guides show $u$ and $u^2$.}
  \label{S-fig:flexural-low-frequency}
\end{figure}

Figure~\ref{S-fig:flexural-low-frequency} separates two effects that ordinary DOS overlays conceal. Mirror sectors reduce graphene's interpolation discrepancies near band contacts, while rotational enforcement changes the actual long-wavelength dispersion of the supplied \ce{MoS2} force constants. The latter compares the matched exports of Ref.~\cite{mahendran2024}, whose provenance is given in \ref{app:phonon-inputs} of the main text. A fitted acoustic window cannot repair force constants describing an unintended linear or imaginary ZA branch~\cite{carrete2016,lin2022}.

\section{Scattering normalization and solver checks}

The main text gives the elastic transition kernels, optical theorem, and conventions for three-phonon rates. The remaining details connect these expressions to normalized Bloch states, supplied force-constant vertices, and the solver outputs used in the comparisons.

\subsection{Isotope amplitudes and single-site resummation}
\label{S-sec:defect-tmatrix}

For normalized Bloch states in $N_c$ cells, the mass perturbation on atom $\kappa$ in cell $\bm{n}$ has matrix element
\begin{equation}
  \mel*{\lambda'}{\bm{V}_{\bm{n}\kappa s}\pqty*{W}}{\lambda}
   =-\frac{W}{N_c}\frac{m_{\kappa s}-\overline m_\kappa}{\overline m_\kappa}
       e^{2\pi i\pqty*{\bm{u}-\bm{u}'}\cdot\bm{n}}
       \bm{e}_{\kappa\lambda'}^\dagger\bm{e}_{\kappa\lambda}.
  \label{S-eq:isotope-transition-amplitude}
\end{equation}
Here $s$ labels the isotope species, and $\bm{V}$ has units of squared frequency. On the elastic shell the normal-mode coordinate amplitude converts a wave-equation matrix element $V_{\lambda'\lambda}$ to the one-phonon Hamiltonian matrix element and golden-rule rate:
\begin{equation}
  h_{\lambda'\lambda}=\frac{\hbar V_{\lambda'\lambda}}{2\sqrt{\omega_\lambda\omega_{\lambda'}}},\qquad
  w_{\lambda'\leftarrow\lambda}
    =\frac{\pi\vqty*{V_{\lambda'\lambda}}^2}{2\omega_\lambda\omega_{\lambda'}}
       \delta\pqty*{\omega_\lambda-\omega_{\lambda'}}.
  \label{S-eq:wave-equation-golden-rule}
\end{equation}
Independent isotope averaging removes interference between sites. Summing their squared amplitudes leaves $1/N_c$ for one discrete final mode; the final-wavevector sum cancels it when converted to the normalized reciprocal measure. The isotope variance is defined in Eq.~\eqref{eq:tamura-transition-kernel} of the main text. Finally, $\delta\pqty*{\omega_\lambda-\omega_{\lambda'}}=2\omega_\lambda\delta\pqty*{\omega_\lambda^2-W_{\lambda'}}$ gives the Tamura formula in Eq.~\eqref{eq:tamura-rate} of the main text~\cite{tamura1983}. These steps account for the frequency prefactor without an implicit extra grid-count factor.

The same on-site host Green's matrix permits a single-isotope resummation. With $\bm{V}_{\kappa s}=-W\pqty*{m_{\kappa s}-\overline m_\kappa}\bm{I}_3/\overline m_\kappa$, the optical theorem gives
\begin{equation}
  \tau_{\lambda,\mathrm{iso},t}^{-1}
   =-\frac1{\omega_\lambda}\sum_{\kappa,s}f_{\kappa s}
       \Im\bqty*{\bm{e}_{\kappa\lambda}^\dagger
           \bm{t}_{\kappa s}\pqty*{\omega_\lambda^2}\bm{e}_{\kappa\lambda}}.
  \label{S-eq:isotope-tmatrix-rate}
\end{equation}
The first term in $\bm{t}=\bm{V}+\bm{V}\bm{g}\bm{V}+\cdots$ is Hermitian and has no imaginary part. The second term recovers Tamura's formula after averaging. Keeping the inverse treats each isotope scatterer to all orders about the mean-mass host, while still omitting correlated scattering between different sites.

\begin{figure}[tbp]
  \centering
  \includegraphics[width=90mm]{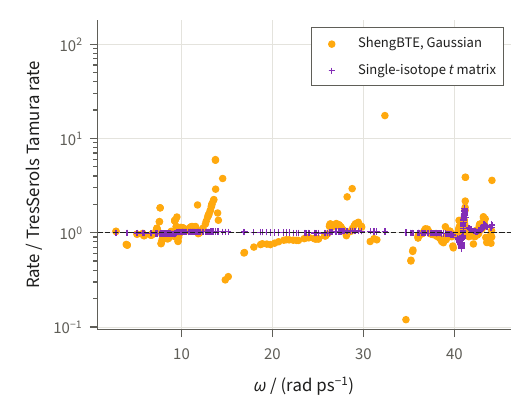}
  \caption{InAs isotope-rate ratios on matched $12^3$ inputs. Points are irreducible modes, with symmetry and degeneracy averages as specified in the text; unrelated modes are not connected. The denominator is the \textsc{TresSerols} Tamura rate. Zero-frequency modes, denominators below \num{1e-12} of the largest rate, and nonpositive numerator rates are excluded. The single-isotope inverse and the Gaussian treatment change different parts of the calculation, so their departures from one are not errors against a common exact rate.}
  \label{S-fig:isotope-scattering}
\end{figure}

Figure~\ref{S-fig:isotope-scattering} applies these contractions to matched InAs inputs exported by \textsc{ShengBTE}. Reconstructed frequencies are checked against the export before integration; both use the same nonanalytic electrostatic correction~\cite{gonze1997}. Rates are evaluated for equivalent incident wavevectors before averaging the final results and then averaging within degenerate subspaces. The host Green's matrix is not point-group averaged. This tests data conversion. With the phonon inputs held fixed, the comparison shows how the integration method affects the isotope-scattering rates.

\subsection{Broader incident-mode sampling in BAs}
\label{S-app:bas-modes}

\begin{figure}[tbp]
  \centering
  \includegraphics[width=90mm]{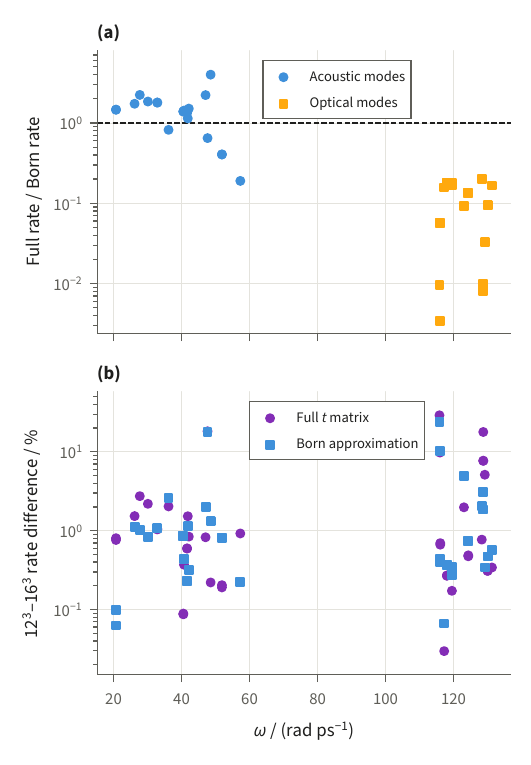}
  \caption{Neutral $\mathrm{C}_{\mathrm{B}}$ scattering in \ce{BAs} on a $4^3$ incident mesh. (a) Full-to-Born rate ratios using the $16^3$ host grid. (b) Absolute changes from $12^3$ to $16^3$, relative to the latter result. Rates are averaged over equivalent wavevectors and degenerate incident modes. Four subspaces with both rates below \num{e-6} of their respective maxima across the two host grids are excluded from the ratios. Host-grid changes provide a convergence check; the independent reference in Fig.~\ref{fig:defects} of the main text covers the low-frequency anchors.}
  \label{S-fig:bas-modes}
\end{figure}

A separate calculation samples all positive-frequency modes on a $4^3$ incident mesh, using $12^3$ and $16^3$ host integration grids with the same defect perturbation. The defect point group and exact degeneracies reduce the $381$ nonzero-frequency branch states to $45$ distinct incident subspaces. Final rates are averaged over equivalent wavevectors and within degenerate subspaces; the host Green's matrices are evaluated without point-group averaging. Figure~\ref{S-fig:bas-modes} compares the full and Born rates throughout this sample. Four subspaces have both rates below \num{e-6} of their respective maxima across the two host grids and are omitted from the ratio display, where near-zero denominators amplify numerical differences.

Repeated scattering enhances several acoustic rates and suppresses most optical rates relative to Born, by a factor approaching $300$ in the most pronounced sampled case. Among the $41$ displayed subspaces, $34$ full rates change by less than \SI{5}{\percent} between the two host grids, with a median change of \SI{0.76}{\percent}. Several optical rates remain sensitive to refinement, with a largest displayed change of \SI{29}{\percent}. These comparisons extend the range of the calculation and show where further host refinement is needed. The independent contour validation remains restricted to the four low-frequency incident modes in Fig.~\ref{fig:defects} of the main text.

\subsection{Cubic vertices and composite-band sampling}
\label{S-sec:three-phonon}

For the absorption and emission signs in Sec.~\ref{sec:three-phonon} of the main text, let $\Phi^{\pqty*{3}}_{\kappa a,\kappa' b,\kappa'' c}\pqty*{\bm{R},\bm{R}'}$ couple atom $\kappa$ in cell zero to atoms $\kappa'$ and $\kappa''$ in cells $\bm{R}$ and $\bm{R}'$. The periodic-gauge cubic vertex is~\cite{li2014}
\begin{equation}
  \begin{aligned}
    \mathcal{V}^{s}_{\lambda\lambda'\lambda''}
      &=\sum_{\substack{\kappa,\kappa',\kappa'';a,b,c\\\bm{R},\bm{R}'}}
        \frac{\Phi^{\pqty*{3}}_{\kappa a,\kappa' b,\kappa'' c}\pqty*{\bm{R},\bm{R}'}}
             {\sqrt{m_\kappa m_{\kappa'}m_{\kappa''}}}
        e_{\kappa a,\lambda}e^s_{\kappa' b,\lambda'}e^*_{\kappa'' c,\lambda''}\\
      &\qquad\times\exp\bqty*{2\pi i\pqty*{s\bm{u}'\cdot\bm{R}-\bm{u}''\cdot\bm{R}'}}.
  \end{aligned}
  \label{S-eq:three-phonon-vertex}
\end{equation}
Here $e^+=e$ and $e^-=e^*$ for the second phonon; the first is annihilated and the third created. Only cell translations occur in the explicit Fourier phase, consistently with the periodic gauge. The vertex, occupations, and inverse-frequency factors enter the caller's numerator, as in Eqs.~\eqref{eq:three-phonon-kernel} and~\eqref{eq:three-phonon-rate} of the main text; they are not part of the returned shell weights.

An incident node of a regular $\Gamma$-centred grid maps each second-phonon node to a third-phonon node. The composite band in Eq.~\eqref{eq:composite-frequency} of the main text therefore needs no extra phonon evaluations. Its derivative is
\begin{equation}
  \diffp{\mathcal{E}^{s}_{b'b''}}{u'_a}
    =s\bqty*{\diffp{\omega_{b''}}{u_a}\pqty*{\bm{u}+s\bm{u}'}
                 -\diffp{\omega_{b'}}{u_a}\pqty*{\bm{u}'}}.
  \label{S-eq:composite-gradient}
\end{equation}
At positive frequencies, the constituent derivatives follow from $\diffp{W}{u_a}/\pqty*{2\omega}$. The ordinary nodal moments defined in Eq.~\eqref{eq:weighted-node-sum} of the main text then give the three-phonon contraction. For each composite band, the sum of its weights integrates to one over its complete frequency range. Absorption composites can have negative frequencies, so integration only over positive queries need not recover that normalization.

Near an acoustic tip, each incident cube is split into three pyramids; cubes containing two distinct tips are first divided into octants. Geometrically spaced radial panels resolve the frequency cone, with the smallest interval extending to $2^{-10}$ of the pyramid height by default. Its radial volume is about \num{e-9} of the pyramid. On each panel, $4^3$ composite-frequency samples determine a tricubic interpolant. Tipped factors use the acoustic model; other factors use ordinary frequency patches. The integration includes the coordinate Jacobian and maps quadrature points back to the original nodal basis. Panel refinement tests this additional interpolation. In layers, triangles and bicubic panels play the corresponding role. Mirror sectors determine mode ordering; anharmonic selection rules still enter through the supplied vertex.

The two-phonon DOS test in Fig.~\ref{fig:three-phonon}a of the main text uses $801$ queries over \SIrange{0}{200}{\radian\per\pico\second} at $\bm{u}=\pqty*{1/4,1/4,0}$. The Gaussian control uses $\sigma^2=\sum_a\pqty*{h_a\diffp{\mathcal{E}^s}{u'_a}}^2/12$, unit scaling, and a width floor of \SI{1e-3}{\radian\per\pico\second}, following \textsc{ShengBTE}'s cell-variance estimate~\cite{li2012,li2014}. The reference is the $32^3$ weight calculation. This benchmark tests convergence of the energy-shell integration for a fixed phonon model.

\subsection{Gaussian-tail normalization and mode-resolved errors}
\label{S-app:three-phonon-reference}

The solver comparison uses \textsc{ShengBTE} 2.1.0 and its \textsc{TresSerols} integration variant. Both methods use the same phonon frequencies and group velocities from the \textsc{almaBTE} Si force constants, with no vertex or occupation factors. \textsc{ShengBTE}'s reported combination is $P_3=2\pqty*{P_3^++P_3^-/2}/3$. We compare $N_qP_{3,\lambda}$ at the common $4^3$ wavevectors, removing the grid-count factor in \textsc{ShengBTE}'s output before computing the relative $L^1$ norm. Modes are matched in reduced coordinates and sorted identically, with averages within degenerate subspaces. Zero-frequency incident modes and processes containing a zero-frequency second or third phonon are omitted.

\textsc{ShengBTE} truncates $e^{-\Delta\omega^2/\sigma^2}/\pqty*{\sqrt\pi\sigma}$ at $\vqty*{\Delta\omega}\le2\sigma$ without renormalization~\cite{li2014}. Its retained mass $c_G=\operatorname{erf}\pqty*{2}=\num{0.995322265}$ is independent of width. Table~\ref{S-tab:gaussian-normalization} shows how this normalization affects the mode-resolved discrepancies. For mode values $x_i$ and references $y_i$, the corrected norm is $\sum_i\vqty*{x_i/c_G-y_i}/\sum_i y_i$: division precedes the absolute difference. Rescaling an aggregate $L^1$ error would not give this quantity.

\begin{table}[tbp]
  \centering
  \small
  \caption{Relative $L^1$ discrepancies of default-width Gaussian phase spaces from the $32^3$ \textsc{TresSerols} reference, evaluated on a common grid of $4^3$ incident wavevectors. Tail normalization divides each Gaussian mode value by $\operatorname{erf}\pqty*{2}$ before forming the norm.}
  \label{S-tab:gaussian-normalization}
  \begin{tabular}{@{}rrr@{}}
    \toprule
    $n$ & Raw / \si{\percent} & Normalized / \si{\percent} \\
    \midrule
    12 & \num{2.531} & \num{2.372} \\
    16 & \num{1.754} & \num{1.563} \\
    24 & \num{0.869} & \num{0.683} \\
    32 & \num{0.756} & \num{0.582} \\
    \bottomrule
  \end{tabular}
\end{table}

The five tested width scalings, $0.1$, $0.5$, $1$, $1.5$, and $2$, give normalized $32^3$ mode discrepancies ranging from \SI{0.58}{\percent} to \SI{6.48}{\percent}. Fig.~\ref{fig:three-phonon}b of the main text compares these with the weight-based results.

\section{Independent numerical references}
\label{S-app:reference-data}

We check the assembly of projected quantities by verifying, for example, that the projected densities of states sum to the total DOS. To assess accuracy, we compare against independent reference calculations. We use analytic results for simple band models and standard numerical quadrature at energies outside the spectrum, where the integrands are smooth. For low-frequency acoustic modes, we obtain reference isosurfaces by evaluating the dynamical matrix directly from the force constants. Comparisons across the full spectrum use tetrahedron calculations on dense grids. The remaining sampling error in those references also contributes to the differences we report.

\subsection{Analytic and smooth-integrand references}
\label{S-app:model-references}

One-dimensional cosine bands provide closed-form counts, densities of states, and retarded Green's functions. For $W\pqty*{u}=W_m\sin^2\pqty*{\pi u}$, with $W_m>0$,
\begin{equation}
  G\pqty*{z}=\frac{1}{\sqrt{z\pqty*{z-W_m}}},
  \label{S-eq:chain-reference}
\end{equation}
where the analytic branch is fixed by $G\pqty*{z}\sim1/z$ at infinity and continuation through the upper half-plane. This tests both signs of the real part and the retarded imaginary part. The square-lattice DOS can similarly be evaluated with complete elliptic integrals. Near its saddle, the implementation evaluates the complementary elliptic parameter directly, avoiding cancellation in forming a number close to one. The simple-cubic DOS is obtained by convolution of the one-dimensional and square-lattice densities, with the integration interval split at the latter's band edges and logarithmic singularity. \textsc{SciPy} provides the special functions and adaptive quadrature used in these independent model calculations~\cite{virtanen2020}.

For the exact simple-cubic dispersion $E_{\mathrm{sc}}=4\sum_a\sin^2\pqty*{\pi u_a}$, symmetry also fixes the cosine-weighted reference:
\begin{equation}
  \int\cos\pqty*{2\pi u_1}\delta\pqty*{E-E_{\mathrm{sc}}}\dl{\mu}
     =\pqty*{1-E/6}g\pqty*{E}.
  \label{S-eq:cosine-reference}
\end{equation}
On an energy shell, $\sum_a\cos\pqty*{2\pi u_a}=3-E/2$, and all three coordinates contribute equally. Figure~\ref{S-fig:projected-quantities}b tests interpolation of this numerator from its nodal values, rather than the exponential phase treatment used by spatial Green's matrices.

For the CsCl model specified in \ref{app:analytic-models}, individual-band gradients at degenerate grid nodes are formed in a basis that diagonalizes $\bm{V}_1+2\bm{V}_2+3\bm{V}_3$. This makes the input data independent of the eigensolver's arbitrary choice of basis. The chosen squared frequencies, $W=-0.3$ and $W=11$ in the model's units, lie outside its spectrum. The matrix resolvent and its lattice-phase numerator are then smooth periodic functions. A direct average over a $40\times40\times40$ grid supplies the reference, with refinement checks to establish convergence at those energies. Periodic trapezoidal quadrature converges geometrically for integrands analytic in a strip around the real domain~\cite{trefethen2014}. This makes an off-spectrum test particularly sensitive to errors in interpolation of the eigenvector products and handling of lattice phases, without introducing an energy-shell quadrature into the reference.

\subsection{Independent checks of certified scalar leaves}
\label{S-app:scalar-oracle}

An optional C++ reference evaluator checks the production transverse quadrature on certified scalar leaves. It uses the library's leaf decomposition, but independently evaluates the polynomial, roots and analytic line kernels in extended precision, switching to quadruple precision near coalescing roots. Its transverse integration uses geometric partitions near singularities and adaptive panels of $15$-point Gauss--Kronrod rules. Comparing two half-panel rules with one whole-panel rule supplies the practical error estimate. Refinement stops at the requested tolerance or a panel cap; the output records the estimate, number of line evaluations, and non-finite values, so incomplete references can be identified.

The evaluator is enabled with \texttt{TRES\_SEROLS\_BUILD\_ORACLE} and requires the header-only \textsc{Boost.Multiprecision} facilities. It is an analysis executable, not a production integration path or a mandatory dependency. A requested tolerance and panel cap are command-line parameters; optional per-patch progress logging helps diagnose long reference runs. Because it shares the leaf decomposition, agreement checks integration on those leaves, not the interpolation itself, unresolved leaves, or the separate pair and acoustic models.

Polynomial controls independently reduce one or two coordinates analytically, leaving a one-dimensional integral evaluated with converged \textsc{SciPy} quadrature. Face-minimum and saddle tests include exact critical energies, adjacent representable energies, and all coordinate orientations. These test the limiting geometry as well as ordinary interior energies. Captured \textsc{Algoim} count and DOS evaluations provide a further comparison on certified Si patches, with refinement of the reference quadrature checked separately. None of these references introduces an \textsc{Algoim} runtime dependency. The direct-force-constant references below provide the distinct check on the physical acoustic and defect calculations.

\subsection{Bulk-silicon spectrum and principal-value controls}
\label{S-app:dense-references}

The broad-spectrum DOS norm in the main text uses a $64^3$ \textsc{Phonopy} tetrahedron reference evaluated directly at the same $401$ queries as every coarse-grid plan. It spans $0\le W\le\SI{10500}{\radian\squared\per\pico\second\squared}$ and excludes $W\le\SI{30}{\radian\squared\per\pico\second\squared}$ from the relative $L^2$ norm. The reference is not an interpolation of a frequency table. This distinction matters near sharp features: the separate-band, pair, and full DOS discrepancies must use the same direct-query evaluation to be comparable.

The principal-value control instead uses a finely tabulated $64^3$ DOS and a numerical Hilbert transform. \textsc{Phonopy}'s ordinary frequencies and densities convert according to
\begin{equation}
  g_W\pqty*{W}
    =\frac{g_f\pqty*{\sqrt W/\pqty*{2\pi}}}{4\pi\sqrt W},
  \qquad
  g_\omega\pqty*{\omega}
    =\frac{g_f\pqty*{\omega/\pqty*{2\pi}}}{2\pi}.
  \label{S-eq:reference-frequency-conversion}
\end{equation}
The DOS spacing is \SI{0.005}{\tera\hertz}. The transformed squared-frequency grid is the union of $6000$ full-range points and $1000$ points below \SI{450}{\radian\squared\per\pico\second\squared}. For support $\bqty*{a,b}$, singularity subtraction gives
\begin{equation}
  \Re G\pqty*{W}
   =\int_a^b\frac{g_W\pqty*{t}-g_W\pqty*{W}}{W-t}\dl{t}
       +g_W\pqty*{W}\log\vqty*{\frac{W-a}{b-W}}.
  \label{S-eq:reference-hilbert-subtraction}
\end{equation}
The removable value is $-\diff{g_W}{W}$, estimated from a spline. This control has both frequency-interpolation and transform errors, especially near van Hove singularities. The real-part plan norm therefore also excludes $W\le\SI{30}{\radian\squared\per\pico\second\squared}$. It checks the broad-spectrum principal value but cannot replace an independent acoustic reference.

\subsection{An independent low-frequency reference for bulk silicon}
\label{S-app:low-frequency-reference}

The main text derives the finite-mesh Debye bias in Sec.~\ref{sec:acoustic-gamma}, including the isotropic coefficient ratio in Eq.~\eqref{eq:tetrahedron-debye-ratio}. This section constructs an independent reference that avoids the bias.

A dense tetrahedron spectrum is consequently insufficient to validate the asymptotic acoustic response. We instead evaluate the retarded trace directly from the silicon force constants for $\omega$ between \SI{0.01}{\radian\per\pico\second} and \SI{5}{\radian\per\pico\second}, using an independent program based on \textsc{NumPy} and \textsc{SciPy}~\cite{harris2020,virtanen2020}, outside the library's interpolation engine.

For this reference, let $\bm{k}=\bm{B}\bm{u}$ denote Cartesian reciprocal coordinates in \textsc{Phonopy}'s convention without the $2\pi$ factor, with $V_k=\vqty*{\det \bm{B}}$ and $\dl{u_1,u_2,u_3}=\dl{k_1,k_2,k_3}/V_k$. The force constants give a finite Fourier sum,
\begin{equation}
  \bm{D}\pqty*{\bm{u}}=\sum_t \bm{B}_t
       e^{2\pi i\bm{u}\cdot\bm{r}_t},\qquad
  \bm{D}_h\pqty*{\bm{u}}
       =\frac{\bm{D}\pqty*{\bm{u}}
                    +\bm{D}\pqty*{\overline{\bm{u}}}^\dagger}{2}.
  \label{S-eq:reference-fourier-continuation}
\end{equation}
Here $\bm{r}_t$ are shortest-image vectors in direct-lattice reduced coordinates. The coefficients include mass normalization, the multiplicities of equivalent shortest vectors, and conversion to squared-angular-frequency units. The second expression agrees with \textsc{Phonopy}'s Hermitian matrix on the real domain and remains analytic at complex wavevector. Hermitianizing $\bm{D}\pqty*{\bm{u}}$ with its own adjoint at complex $\bm{u}$ would destroy this analyticity. A real-wavevector comparison checks the reconstructed matrix against \textsc{Phonopy}. Along each radial direction, a Taylor expansion of this Fourier sum accelerates repeated evaluations; its truncation is chosen using a next-term threshold of \num{1e-17}. This is an evaluation of the force-constant model, without fitting its bands to the coarse input grid.

Writing $\bm{\mathcal{D}}\pqty*{\bm{k}}=\bm{D}_h\pqty*{\bm{B}^{-1}\bm{k}}$, define
\begin{equation}
  F\pqty*{\bm{k},W}
     =\Tr\bqty*{\pqty*{\pqty*{W+i0^+}\bm{I}
                          -\bm{\mathcal{D}}\pqty*{\bm{k}}}^{-1}}.
  \label{S-eq:reference-resolvent-trace}
\end{equation}
A smooth radial cutoff $\chi\pqty*{s}$ equals one for $s\le S_1$ and zero for $s\ge S_2$, with all derivatives continuous. It partitions the trace integral into
\begin{equation}
  \begin{aligned}
    G_{\mathrm{in}}\pqty*{W}
       &=\frac{1}{V_k}\int_{\mathbb{S}^2}\dl{\Omega}
          \int_0^{S_2}s^2\chi\pqty*{s}
          F\pqty*{s\widehat{\bm{k}},W}
          \dl{s},\\
    G_{\mathrm{out}}\pqty*{W}
       &=\int_{\mathrm{BZ}}\pqty*{1-\chi\pqty*{\norm*{\bm{k}\pqty*{\bm{u}}}}}
          F\pqty*{\bm{k}\pqty*{\bm{u}},W}\dl{u_1,u_2,u_3}.
  \end{aligned}
  \label{S-eq:reference-partition}
\end{equation}
Here $\bm{k}\pqty*{\bm{u}}$ is the Cartesian representative nearest an image of $\Gamma$, so the cutoff is periodic. The silicon parameters are $S_1=\SI{0.10}{\per\angstrom}$ and $S_2=\SI{0.15}{\per\angstrom}$. The outer radius is below the Brillouin-zone inradius, and checks on the acoustic velocities, a spherical shell, and the outer mesh verify that the energy shells of interest lie inside the region where $\chi=1$. The outer integrand is real, smooth, and periodic, so a $\Gamma$-centred $64\times64\times64$ trapezoidal sum converges rapidly. The smooth cutoff gives convergence faster than any algebraic power of the mesh spacing.

In the inner region the positive radial poles of the retarded resolvent lie just above the real axis. The path can therefore be deformed below them, provided that no other singularity is crossed. Using a logarithmic radial parameter $\tau$,
\begin{equation}
  s\pqty*{\tau}=s_*e^\tau\pqty*{1-i\alpha\beta\pqty*{\tau}},
  \qquad
  \diff{s}{\tau}
       =s\pqty*{\tau}
           -i\alpha s_*e^\tau\diff{\beta}{\tau},
  \label{S-eq:reference-contour}
\end{equation}
where $s_*=\SI{1}{\per\angstrom}$ fixes the units and $\alpha=0.4$. The smooth bump $\beta$ equals one around the acoustic poles and returns to zero over ramps of unit width in $\tau$, before the cutoff begins to change. Its central window extends from $0.5\sqrt W/c_{\max}$ to $\min\pqty*{2\sqrt W/c_{\min},S_1/e}$ in radius, where $c_{\min}$ and $c_{\max}$ are the extreme long-wavelength slopes. This condition keeps the nonanalytic cutoff on the real part of the path. Localizing the deformation also avoids obtaining a small imaginary part through cancellation of much larger contributions. The weight on the contour is $s^2\diff{s}{\tau}\dl{\tau}$, and the trace is evaluated by full matrix inversions at complex wavevectors. Both parts of the retarded Green's function are obtained together, without finite broadening or a numerical Hilbert transform.

Composite Gauss--Legendre quadrature uses panels of width $0.25$ in $\tau$, with $24$ nodes per panel, from $s_{\min}=\SI{1e-9}{\per\angstrom}$ to $S_1$. The omitted inner ball has a negligible contribution, whose leading acoustic term is added analytically. The real interval from $S_1$ to $S_2$ uses $48$ Gauss--Legendre nodes. Angular integration uses a Lebedev rule with $770$ directions and degree of exactness $47$~\cite{lebedev1999}. Real-axis eigensystems are shared between query energies; only the nodes in each energy's deformed window require complex inversions.

Convergence is checked by raising the Lebedev degree of exactness to $59$ ($1202$ directions), reducing $\alpha$ to $0.3$, increasing the radial node count to $32$ per panel, and refining the outer grid to $80\times80\times80$. Repeating these checks at $W=\SI{1e-4}{\radian\squared\per\pico\second\squared}$, \SI{0.05}{\radian\squared\per\pico\second\squared}, and \SI{25}{\radian\squared\per\pico\second\squared} gives maximum relative changes below \num{5e-8} in $\Re G$ and \num{2e-10} in $\Im G$. The endpoint values reproduce the stored comparison data to better than \num{1e-9} relative. These variations assess quadrature sensitivity. A separate physical check uses the acoustic limit $W_b\pqty*{s\widehat{\bm{k}}}\sim \mu_b\pqty*{\widehat{\bm{k}}}s^2$, which predicts
\begin{equation}
  g_W\pqty*{W}\sim A\sqrt W,\qquad
  A=\frac{1}{2V_k}\int_{\mathbb{S}^2}
       \sum_{b=1}^{3}
       \mu_b\pqty*{\widehat{\bm{k}}}^{-3/2}\dl{\Omega}.
  \label{S-eq:reference-debye-coefficient}
\end{equation}
The coefficients $\mu_b$ are estimated from direct dynamical-matrix evaluations at two small radii and Richardson extrapolation, separately from the contour integral. For this silicon model, $A\simeq\SI{1.56732e-5}{\pico\second\cubed\per\radian\cubed}$. An additional check integrates at $W+i\eta$ along the real radial axis and extrapolates several small positive $\eta$ values to zero. Agreement between these routes supports use of the contour result as a reference at frequencies inaccessible to uniform-grid comparisons.

\begin{figure}[tbp]
  \centering
  \includegraphics[width=90mm]{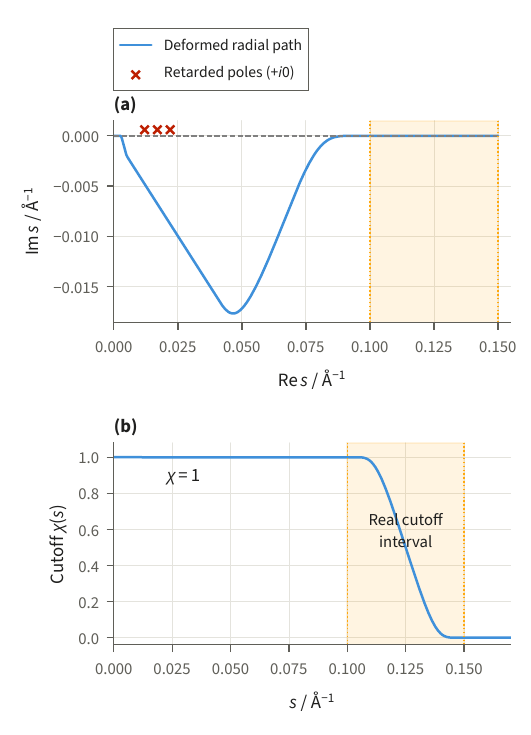}
  \caption{Construction of the independent low-frequency reference. (a) Localized downward radial deformation with amplitude $\alpha=0.4$; the three positive retarded poles are schematic and are shown slightly above the axis for visibility. (b) Smooth cutoff, with $S_1=\SI{0.10}{\per\angstrom}$ and $S_2=\SI{0.15}{\per\angstrom}$. The orange interval remains on the real axis, so the deformation does not pass through the changing cutoff. The diagram illustrates the geometry rather than silicon pole positions at a particular query frequency.}
  \label{S-fig:reference-contour}
\end{figure}

The deformation and its separation from the cutoff interval are illustrated in Fig.~\ref{S-fig:reference-contour}.

The low-frequency limit of the transport DOS of Eq.~\eqref{eq:velocity-dos} follows from the same dispersion without integration over the zone. Each acoustic branch is homogeneous of degree one near $\Gamma$, $\omega_s\pqty*{t\bm{u}}=t\,\omega_s\pqty*{\bm{u}}$, so that
\begin{equation}
  \lim_{\omega\to0^+}\frac{\operatorname{Tr}\bm{M}_\omega\pqty*{\omega}}{g_\omega\pqty*{\omega}}
    =\frac{\sum_s\oint\norm*{\nabla_{\bm{u}}\omega_s}^2\omega_s^{-3}\dl{\Omega}}
          {\sum_s\oint\omega_s^{-3}\dl{\Omega}},
  \label{S-eq:velocity-dos-limit}
\end{equation}
with both integrals over the unit sphere of reduced directions. We evaluate them with \textsc{Phonopy} frequencies at $\norm*{\bm{u}}=\num{e-3}$, gradients by central differences with step \num{e-6}, and a product rule of $200$ Gauss--Legendre nodes in the polar cosine and $400$ azimuthal nodes. Reducing $\norm*{\bm{u}}$ to \num{3e-4} or the step tenfold changes the limit by less than \num{2e-5}.

\subsection{BAs defect reference checks}
\label{S-app:defect-reference}

The physical perturbation and input data are specified in \ref{app:defect-inputs}. The Python calculation obtains eigenvectors and dynamical-matrix derivatives from \textsc{Phonopy} in the periodic gauge. It requests a $6\times6\times6$ spatial box through \texttt{phonon\_greens\_matrix}, then extracts the same $477$ displacement coordinates for every calculation. This contains all $311$ lattice separations required by the finite perturbation, up to Hermitian reversal; no point-group reconstruction or averaging of Green's-function blocks is used. Query energies are processed one at a time, with the library streaming its temporary node weights by plane. The production runs use four native threads with single-threaded \textsc{BLAS}. Integrating the four query energies takes about \SI{29.2}{\second} on $12\times12\times12$ and \SI{43.0}{\second} on $16\times16\times16$, with process peaks of \SI{526}{MiB} and \SI{754}{MiB}, respectively. Times exclude input sampling and the subsequent scattering solves. These are low-frequency requests, for which the optical bands contribute only a smooth principal-value background; they do not predict the cost of a complete scattering spectrum.

The external \textsc{almaBTE} adapter supplies tetrahedron nodal weights using the same symmetrized \textsc{Phonopy} host frequencies. The Python contraction combines those weights with the same periodic-gauge eigenvectors and lattice phases as the \textsc{TresSerols} calculation. Principal-value and spectral weights are Fourier transformed separately, retaining their complex real-space entries, before assembling the finite-support matrices. This avoids mixing the two kernels if approximate nodal weights do not preserve time reversal exactly. The tetrahedron calculation interpolates $W=\omega^2$, including the squared-frequency acoustic bias discussed in Sec.~\ref{S-sec:acoustic-gamma}. Both methods use the identical $477$-coordinate perturbation and average the final rates over the same symmetry-equivalent incident wavevectors.

The independent matrix reference extends the construction of \ref{S-app:low-frequency-reference} to the exact finite interatomic force-constant (IFC) Fourier sum, retaining individual primitive-cell matrix elements and lattice phases. The periodic-gauge Fourier coefficients carry integer cell translations. With $S_1=\SI{0.10}{\per\angstrom}$ and $S_2=\SI{0.15}{\per\angstrom}$, the inner path is $s\pqty*{r}=r\bqty*{1-i\alpha\pqty*{1-r/S_1}^2}$ for $0\le r\le S_1$, followed by the real cutoff interval. Gauss--Legendre quadrature uses $r=S_1x^2$ to concentrate nodes near the origin. The base calculation uses an outer $40\times40\times40$ grid, a Lebedev rule with $974$ angular directions and degree of exactness $53$, $144$ radial nodes, and $\alpha=0.3$. Joint refinement to an outer $48\times48\times48$ grid, a Lebedev rule with $1454$ directions and degree of exactness $65$, $192$ radial nodes, and $\alpha=0.25$, and a separate change of the partition to $\pqty*{S_1,S_2}=\pqty*{0.08,0.13}\,\si{\per\angstrom}$, change the Born and full rates by less than \SI{0.02}{\percent} at all four incident frequencies.

We also check the reference without deforming the radial contour. Direct root searches locate the three acoustic crossings on each angular ray, and their projectors and radial derivatives give the spectral integral. For the principal value, subtracting the corresponding simple poles leaves a regular real-axis quadrature, with the subtracted terms integrated analytically. Degenerate crossings are treated in one common subspace. At both endpoints of the plotted interval, the real-axis construction differs from the primary contour rates by less than \SI{0.004}{\percent}. Agreement between the real-axis and contour calculations checks for artifacts caused by the contour deformation. The reference relies on access to the finite IFC Fourier sum and on acoustic shells confined to the inner sphere, so it is a specialized validation calculation rather than a replacement for the library's general grid-based integration.

\subsection{Reference calculations for layers and wires}
\label{S-app:lowdim-counts}

The layer spectra use \textsc{Phonopy} frequencies on $24\times24$ and $600\times600$ grids, with a single point along the nonperiodic reciprocal direction. For \ce{MoS2}, the tetrahedra reduce to linear triangles because the frequencies are constant in that direction. We accumulate their piecewise-linear DOS directly on the common frequency grid, choosing the triangle diagonal from \textsc{Phonopy}'s tetrahedra and avoiding storage of all grid-point and query-frequency weights. On $24\times24$, this reduction reproduces \textsc{Phonopy}'s tetrahedron spectrum to within \num{1.5e-12} states per \si{\tera\hertz} in maximum absolute difference. Refining the \ce{MoS2} reference from $600\times600$ to $1200\times1200$ changes it by \SI{0.053}{\percent} in the normalized $L^1$ measure of Eq.~\eqref{S-eq:normalized-dos-error}; the $24\times24$ \textsc{TresSerols} discrepancy against that finer reference is \SI{0.18}{\percent}.

For a layer, direct evaluations of the dynamical matrix locate the acoustic isofrequency contour along rays. While each enclosed region is star-shaped about $\Gamma$, its area in reduced coordinates gives the count of states:
\begin{equation}
  N_{\mathrm{ac}}\pqty*{f}
      =\frac{1}{2}\sum_{b\in\mathrm{ac}}
         \int_0^{2\pi}r_b\pqty*{\phi,f}^2\dl{\phi}.
  \label{S-eq:reference-layer-count}
\end{equation}
For graphene, the reference uses $256$ equally spaced directions and $48$ bisection steps to locate each crossing, with a direct diagonalization at each step. For \ce{MoS2}, the reference uses $512$ directions and $40$ bisection steps; halving the angular sampling changes the count by less than \num{1e-12} relative over the plotted interval. These references use no bicubic or acoustic-window interpolation. The number of directions controls the angular error, and the construction is restricted to frequencies for which the three lowest bands remain the relevant acoustic states and the radial crossings are unique.

For the nanotube, the lowest four sorted frequencies are sampled at the midpoints of $8000$ intervals covering half the one-dimensional zone; time-reversal symmetry supplies the other half. The fraction below the requested frequency gives the reference count, with an absolute resolution of $1/8000$ per band. This finite counting resolution is taken into account when interpreting low-frequency discrepancies. Sorting includes the low optical doublet where it falls below the nominal acoustic branches, consistently with the sorted-band input to the library.

\section{Electronic integration and observable controls}
\label{S-sec:electronic-bands}

\subsection{Common-fit silicon and histogram resolution}

The main text compares integrations of one \textsc{BoltzTraP2} Fourier fit, not different reconstructions of the DFT bands~\cite{madsen2018}. Evaluating the finite series and its derivatives reconstructs the full periodic input at $17^3$ and supplies the refinement grids. Fitted individual-band derivatives at degenerate nodes need not equal the velocities of \textsc{VASP}'s arbitrary eigenbasis. All integration methods use the common fitted data, isolating the integration step.

The reference uses $81^3$ inputs. A $193^3$ tetrahedron check agrees within \num{7.8e-4} for DOS and \num{3.6e-4} for the transport distribution. The linear and optimized weight implementations reproduce \textsc{Phonopy} and \textsc{libtetrabz} to \num{3e-14}~\cite{togo2023,kawamura2014}. The default \textsc{BoltzTraP2} histogram uses its selected $47^3$ FFT evaluation with \SI{171}{\milli\electronvolt} bins; the finer histogram uses $94^3$ with \SI{43}{\milli\electronvolt} bins. Histograms are evaluated as piecewise-constant functions, not interpolated between their bin centres.

\begin{figure}[tbp]
  \centering
  \includegraphics[width=90mm]{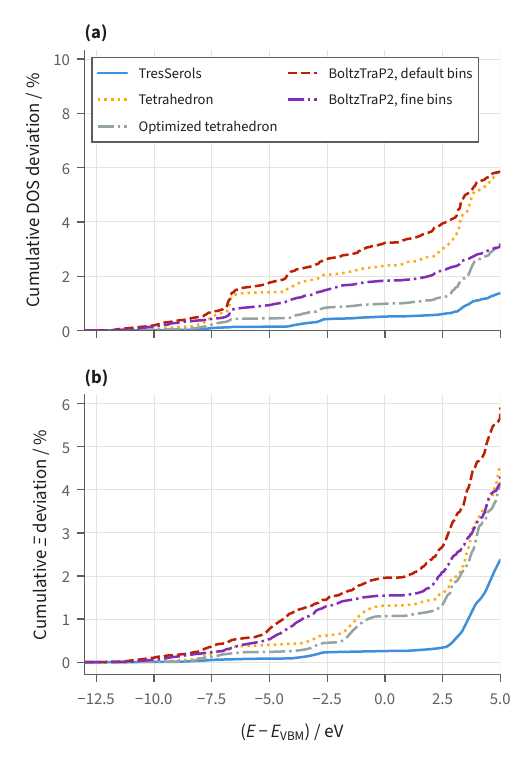}
  \caption{Cumulative contributions to the $17^3$ Si electronic discrepancies for (a) DOS and (b) transport distribution. The denominator in Eq.~\eqref{S-eq:normalized-dos-error} is the reference norm over the entire interval, so each endpoint equals the full $L^1$ discrepancy. The two histogram variants use different FFT meshes and bin widths; the three local interpolation methods use identical $17^3$ nodes.}
  \label{S-fig:silicon-electronic-dos}
\end{figure}

All discrepancies use the common \SI{10}{\milli\electronvolt} queries over \SIrange{-13}{5}{\electronvolt} relative to the valence edge. Their cumulative form is
\begin{equation}
  \mathcal{E}_Q\pqty*{E_k}
     =\frac{\sum_{j\le k}\vqty*{Q_j-Q_{\mathrm{ref},j}}}
            {\sum_j\vqty*{Q_{\mathrm{ref},j}}},\qquad Q\in\Bqty*{g,\mathit{\Xi}}.
  \label{S-eq:normalized-dos-error}
\end{equation}
Its endpoint is the full-interval normalized $L^1$ discrepancy. Figure~\ref{S-fig:silicon-electronic-dos} locates its contributions across the spectrum and distinguishes histogram resolution from local interpolation. For queries exactly on reconstructed histogram edges, the plot uses the higher-energy bin; the discrete norm can change slightly with this boundary convention, while its energy-integral limit is unaffected. Narrower bins reduce averaging bias but do not remove sampling noise.

The numerator representation is a separate control. Interpolating nodal squared velocities trilinearly gives a \SI{5.0}{\percent} transport-DOS discrepancy at $17^3$, compared with \SI{2.4}{\percent} when differentiating the Hermite patch. Smooth patch gradients are third-order accurate, but sorted-band crossings can still limit the spectral convergence. A generic crossing rounds the band kink over a cell and can leave a first-order local error in its energy window. Although these Si results show no limiting floor over the tested grids, they do not establish uniform fourth-order convergence through all electronic contacts.

\subsection{Direct iron data and reference checks}
\label{S-sec:iron}

The fixed-potential Fe calculation uses direct \textsc{VASP} gradients. On $9^3$, centred differences with steps $\pm\num{e-4}$ along each reduced axis differ by median and maximum amounts of \SI{0.13}{\percent} and \SI{1.3}{\percent} of a typical gradient. All methods use a common \SI{1}{\milli\electronvolt} energy grid and trapezoidal integration to evaluate the electron count and band energy. The self-consistent Fermi level fixes the energy origin; at fixed electron count, the reported energy differences are independent of that choice. The DFT inputs are specified in \ref{app:electronic-inputs} of the main text.

The $81^3$ reference is checked with $65^3$: changes are \SI{0.02}{\milli\electronvolt} in Fermi level, \SI{0.10}{\milli\electronvolt} in band energy, $\num{6e-5}\,\mu_{\mathrm{B}}$ in moment, \SI{0.24}{\percent} in Fermi-level DOS, and below \SI{e-3}{\percent} in plasma frequency. Optimized tetrahedra on $81^3$ differ by at most \SI{0.06}{\milli\electronvolt} in Fermi level and energy, $\num{4e-5}\,\mu_{\mathrm{B}}$ in moment, and \SI{0.1}{\percent} in the two spectral observables.

Table~\ref{S-tab:iron} reports the signed deviations and the moment and Fermi-level DOS omitted from the convergence plot in the main text. The transport distribution in Eq.~\eqref{eq:transport-distribution} of the main text gives the cubic plasma energy
\begin{equation*}
  \hbar\omega_{\mathrm{p}}=\sqrt{e^2\sum_\sigma\mathit{\Xi}_\sigma\pqty*{E_{\mathrm{F}}}/\pqty*{\epsilon_0\Omega_c}}.
\end{equation*}
Gaussian and Marzari--Vanderbilt smearing~\cite{fu1983,marzari1999} retain the self-consistent width of \SI{0.1}{\electronvolt}, while the target occupations are at zero temperature. The reported deviations include the bias from the fixed smearing width. Determining the smearing methods' zero-width limits would require extrapolation in both grid spacing and smearing width. The irregular pointwise DOS and moment convergence also qualify the gains visible in Fermi level and band energy.

\begin{table}[tbp]
  \centering
  \small
  \setlength{\tabcolsep}{3pt}
  \caption{Signed Fe deviations from the $81^3$ reference on $n^3$ grids. The DOS includes both spins; band energy is per primitive cell. Fixed-width Gaussian and Marzari--Vanderbilt (MV) results include smearing bias.}
  \label{S-tab:iron}
  \begin{tabular}{@{}llrrrrrr@{}}
    \toprule
    Observable & $n$ & \textsc{TresSerols} & Tetrahedron & Bl\"ochl & Optimized & Gaussian & MV \\
    \midrule
    \multirow{3}{*}{$\Delta m/\pqty*{\num{e-3}\,\mu_{\mathrm{B}}}$} & 9 & \num{+3.1} & \num{-16.3} & \num{-16.3} & \num{-5.56} & \num{+8.97} & \num{+9.9} \\
     & 17 & \num{+0.82} & \num{-3.32} & \num{-3.32} & \num{+0.0373} & \num{+13.9} & \num{+12.8} \\
     & 49 & \num{+0.0122} & \num{-0.342} & \num{-0.342} & \num{+0.105} & \num{-0.105} & \num{-2.84} \\
    \midrule
    \multirow{3}{*}{$\Delta E_{\mathrm{F}}/\si{\milli\electronvolt}$} & 9 & \num{-9.12} & \num{-36.5} & \num{-36.5} & \num{-30.6} & \num{-9.27} & \num{-9.28} \\
     & 17 & \num{-1.38} & \num{-8.87} & \num{-8.87} & \num{-4.52} & \num{+15} & \num{+13.8} \\
     & 49 & \num{-0.0437} & \num{-1.67} & \num{-1.67} & \num{-0.2} & \num{+3.15} & \num{-1.53} \\
    \midrule
    \multirow{3}{*}{$\Delta U/\si{\milli\electronvolt}$} & 9 & \num{+4.99} & \num{+81.1} & \num{+31.1} & \num{+16.3} & \num{+10.3} & \num{+7.24} \\
     & 17 & \num{+0.421} & \num{+22.4} & \num{+6.5} & \num{+2.02} & \num{+0.942} & \num{-1.76} \\
     & 49 & \num{-0.0425} & \num{+2.42} & \num{+0.272} & \num{+0.0386} & \num{+2.24} & \num{-0.852} \\
    \midrule
    \multirow{3}{*}{$\pqty*{\Delta g/g_{\mathrm{ref}}}/\si{\percent}$} & 9 & \num{-1.08} & \num{+36.4} & \num{+36.4} & \num{+23.1} & \num{+42.2} & \num{+61.8} \\
     & 17 & \num{+3.79} & \num{+9.99} & \num{+9.99} & \num{+10.4} & \num{-15.2} & \num{-18.5} \\
     & 49 & \num{-0.137} & \num{+0.706} & \num{+0.706} & \num{-0.186} & \num{-7.68} & \num{-6.75} \\
    \midrule
    \multirow{3}{*}{$\pqty*{\Delta\omega_{\mathrm{p}}/\omega_{\mathrm{p,ref}}}/\si{\percent}$} & 9 & \num{-1.86} & \num{+3.07} & \num{-0.606} & \num{+2.98} & \num{+28.2} & \num{+40.8} \\
     & 17 & \num{-0.368} & \num{-1.39} & \num{-2.43} & \num{-0.905} & \num{-15.1} & \num{-23.8} \\
     & 49 & \num{-0.0141} & \num{-0.306} & \num{-0.338} & \num{-0.28} & \num{-2.03} & \num{-0.542} \\
    \bottomrule
  \end{tabular}
\end{table}

\section{Benchmark protocols and calling conventions}

\subsection{Workloads, hardware, and memory}
\label{S-sec:runtime-memory}

\begingroup
\setlength{\emergencystretch}{2em}
The tables report timings for the workloads specified below. Measurements use \textsc{TresSerols} on an Intel Core i7-13700H, \textsc{GCC} 15.2.0 with \texttt{-O3}, and single-threaded \textsc{BLAS}. \textsc{Phonopy}'s \textsc{Rayon} pool uses one thread, except in the matched two-core comparison, where it uses two. The environment is \textsc{CPython} 3.12.11, \textsc{NumPy} 2.5.3, \textsc{SciPy} 1.18.1, \textsc{OpenBLAS} 0.3.34, and \textsc{Phonopy} 4.5.0. Runs use four native threads unless specified otherwise. The timing workloads use scalar depth three, pair depth one, acoustic depth two, and \texttt{gamma\_acoustic\_radius=2}. Times are medians of three sequential fresh-process runs; peak resident set sizes are maxima over the same three runs.
\par\endgroup

The Si workflow table uses $1000$ DOS frequencies with a \SI{5}{\percent} band-range margin, or $999$ squared-frequency Green's-function queries including a low-frequency window. The \textsc{Phonopy} workflow evaluates its $32^3$ DOS in batches of $16$ frequencies. Per-band controls deliberately omit pair and acoustic treatments and therefore have different accuracy from the full phonon calculation. The reported process peaks include the accumulators used to make reductions reproducible across thread counts.

\begin{table}[tbp]
  \centering
  \small
  \caption{Silicon integration times and process peak resident memory. Times exclude generation of the phonon inputs. Each workload runs in a separate process; the memory increase is measured above its baseline after imports and loading the force constants, \SIrange{140}{156}{MiB}, depending on the workload. The per-band rows integrate every band separately, without the pair and acoustic treatments. The meshes and outputs differ as specified in the text, so this is a comparison of the stated workflows rather than a timing comparison at equal accuracy.}
  \label{S-tab:silicon-cost}
  \setlength{\tabcolsep}{4pt}
  \begin{tabular}{@{}lcrrr@{}}
    \toprule
    Calculation & Mesh & Time / \si{\second} & Peak / \si{MiB} & Increase / \si{MiB} \\
    \midrule
    \textsc{Phonopy} DOS & $32\times32\times32$ & \num{60.5} & \num{209} & \num{53} \\
    \textsc{TresSerols} DOS & $12\times12\times12$ & \num{85.8} & \num{225} & \num{85} \\
    \textsc{TresSerols} Green's function & $12\times12\times12$ & \num{258.0} & \num{298} & \num{158} \\
    \textsc{TresSerols} DOS, per band & $12\times12\times12$ & \num{37.8} & \num{165} & \num{25} \\
    \textsc{TresSerols} Green's function, per band & $12\times12\times12$ & \num{83.4} & \num{166} & \num{26} \\
    \bottomrule
  \end{tabular}
\end{table}

The accuracy--cost comparison instead fixes $401$ squared-frequency queries and the direct $64^3$ reference in Sec.~\ref{S-app:dense-references}. Both implementations use two native threads. \textsc{Phonopy} accumulates eight frequencies at a time. Preparation includes the richer eigenvector and derivative inputs for \textsc{TresSerols}; reference generation is excluded. Thus the $27$-fold input reduction at the stated threshold and the measured integration-time difference can be assessed separately.

\begin{table}[tbp]
  \centering
  \small
  \caption{Silicon DOS accuracy and measured cost at common query points; error denotes the relative $L^2$ discrepancy. Input preparation includes grid sampling and, for \textsc{TresSerols}, eigenvectors and velocity matrices. Total time also includes loading the force constants. Peak memory is the process resident set size, including imports. Both methods run with two native threads and single-threaded \textsc{BLAS}. Our benchmark script evaluates the \textsc{Phonopy} tetrahedron DOS in batches of eight query frequencies to limit temporary memory. Times are medians of three fresh-process runs, and peaks are their maxima. Reference generation is excluded from the workload times.}
  \label{S-tab:silicon-matched-cost}
  \setlength{\tabcolsep}{3pt}
  \begin{tabular}{@{}lcrrrrr@{}}
    \toprule
    Method & Mesh & Error / \si{\percent} & Preparation / \si{\second} & Integration / \si{\second} & Total / \si{\second} & Peak / \si{MiB} \\
    \midrule
    \textsc{TresSerols} & $12\times12\times12$ & \num{1.008} & \num{0.500} & \num{49.7} & \num{50.2} & \num{191} \\
    \textsc{TresSerols} & $16\times16\times16$ & \num{0.783} & \num{0.919} & \num{50.2} & \num{51.1} & \num{220} \\
    Tetrahedron & $12\times12\times12$ & \num{8.593} & \num{0.016} & \num{1.2} & \num{1.3} & \num{110} \\
    Tetrahedron & $32\times32\times32$ & \num{1.596} & \num{0.235} & \num{20.7} & \num{21.0} & \num{147} \\
    Tetrahedron & $48\times48\times48$ & \num{0.687} & \num{0.771} & \num{67.9} & \num{68.7} & \num{243} \\
    \bottomrule
  \end{tabular}
\end{table}

Matrix requests depend strongly on query position relative to the spectrum. The two $6^3$ BAs controls use $W=\SI{0.075}{\radian\squared\per\pico\second\squared}$ and $\SI{2000}{\radian\squared\per\pico\second\squared}$, respectively. Optical bands provide a smooth far-spectrum background in the former. The CsCl queries are $W\in\Bqty*{-0.3,0.05,3.7,11}$. The four-frequency BAs sweeps retain full spatial boxes before extraction of the $477$ defect coordinates, and exclude subsequent scattering solves.

\begin{table}[tbp]
  \centering
  \small
  \caption{Real-space Green's matrices with \textsc{TresSerols}, using four native threads and the same depth settings as Table~\ref{S-tab:silicon-cost}. All grids and spatial boxes are cubic. Times exclude input preparation and subsequent scattering solves; the first three rows give medians of three fresh-process runs, and the last two give medians of three sweeps, each comprising four separate single-energy calls. Peak memory is the largest process resident set size recorded, including imports, inputs, and output matrices. Both models have six displacement coordinates per cell, so the $2^3$ and $6^3$ boxes request $48\times48$ and $1296\times1296$ matrices, respectively, for each energy and each spectral part.}
  \label{S-tab:projected-cost}
  \setlength{\tabcolsep}{4pt}
  \begin{tabular}{@{}lccrrr@{}}
    \toprule
    Case & Input grid & Spatial box & $N_E$ & Time / \si{\second} & Peak / \si{MiB} \\
    \midrule
    \ce{BAs}, low $W$ & $6^3$ & $2^3$ & $1$ & \num{2.5} & \num{145} \\
    \ce{BAs}, interior $W$ & $6^3$ & $2^3$ & $1$ & \num{13.9} & \num{376} \\
    CsCl model & $8^3$ & $2^3$ & $4$ & \num{4.8} & \num{173} \\
    \ce{BAs}, acoustic sweep & $12^3$ & $6^3$ & $4$ & \num{29.2} & \num{526} \\
    \ce{BAs}, acoustic sweep & $16^3$ & $6^3$ & $4$ & \num{43.0} & \num{754} \\
    \bottomrule
  \end{tabular}
\end{table}

Both algorithms bound temporary storage by processing frequencies in chunks. A full grid-by-band-by-frequency tetrahedron-weight tensor is optional: with sixteen query frequencies per batch, the $32^3$ Si workflow's two largest weight tensors total \SI{48}{MiB}, within its \SI{209}{MiB} process peak. For the three-dimensional projected path, completed node planes are contracted with eigenvectors and released, retaining at most three planes and local acoustic weights. Energy chunks further bound temporary storage. Parallel accumulation and contraction require additional buffers, including batches of acoustic ray moments that are combined in a fixed order. The \texttt{projected\_memory\_mb} option controls the allocation of temporary weight buffers. Eigenvectors and velocity matrices require $O\pqty*{n^2N_q}$ input storage, and the returned spatial matrices contribute additional memory.

For InAs, two selected $16$-frequency requests are compared with the corresponding $96$-frequency production batches. The largest differences are \num{2.2e-11} for the principal-value matrix and \num{9.5e-14} for the spectral matrix, normalized by the largest matrix element at each frequency. This checks query grouping separately from host-grid convergence.

\subsection{Array contracts and compiled interfaces}
\label{S-sec:implementation}

The build requires a C++17 compiler with \textsc{OpenMP} support. \textsc{CMake} fetches pinned versions of the core C++ dependencies, including the header-only \textsc{Boost.Math} component used for mathematical constants.

The C++ interface accepts non-owning array views with explicit strides. Compatible \textsc{NumPy} arrays, C arrays, and Fortran arrays can therefore be read in their existing memory layout, including strided views, without an obligatory copy or transposition. Python converts inputs to double-precision real or complex arrays when necessary. On a three-dimensional grid, the Python band arrays have shapes \texttt{(n\_bands, Na, Nb, Nc)} and \texttt{(n\_bands, Na, Nb, Nc, 3)} for values and reduced-coordinate gradients. The grid contains one periodic fundamental domain, without duplicating its endpoint. The same functions dispatch to the one- or two-dimensional engine when the arrays have fewer spatial axes.

The minimal scalar call is given in the main text. In the same notation, \texttt{band\_\allowbreak{}velocity\_\allowbreak{}dos} and \texttt{phonon\_velocity\_dos} return the transport tensor; their optional \texttt{lattice} argument converts reduced coordinates to Cartesian components.

Table~\ref{S-tab:phonon-inputs} distinguishes the inputs required by each phonon request. In particular, velocity matrices are derivatives of the dynamical matrix in the eigenbasis, not just diagonal group velocities; their gauge conversion is given in Sec.~\ref{sec:periodic-gauge} of the main text. For arrays generated elsewhere, the exported helpers \texttt{remove\_position\_phases} and \texttt{velocity\_\allowbreak{}matrices\_\allowbreak{}to\_\allowbreak{}periodic\_\allowbreak{}gauge} implement these transformations.

\begin{table}[tbp]
  \centering
  \small
  \renewcommand{\arraystretch}{1.1}
  \caption{Inputs and selection of the three-dimensional phonon treatments. All rows require squared frequencies $W$ and their reduced-coordinate gradients.}
  \label{S-tab:phonon-inputs}
  \begin{tabular}{@{}>{\raggedright\arraybackslash}p{0.23\linewidth}>{\raggedright\arraybackslash}p{0.28\linewidth}>{\raggedright\arraybackslash}p{0.42\linewidth}@{}}
    \toprule
    Capability & Additional inputs & Selection \\
    \midrule
    Scalar DOS or trace Green's function & None & Each band separately without eigenvectors. \\
    Touching-pair blocks & Eigenvectors; velocity matrices optional & Automatic in eligible cells when eigenvectors are supplied. \\
    Projected DOS, matrix Green's functions, or matrix node weights & Eigenvectors & Reuses the selected scalar and joint treatments. \\
    Transport DOS & None & Uses the gradients of the selected treatments; optional lattice for Cartesian components. \\
    Acoustic block near $\Gamma$ & Eigenvectors and velocity matrices & Enabled explicitly with \texttt{gamma\_acoustic\_radius}; requires $\Gamma$ on the grid and an isolated acoustic subspace. \\
    \bottomrule
  \end{tabular}
\end{table}

\needspace{25\baselineskip}
The helper \texttt{phonopy\_grid} samples a $\Gamma$-centred mesh, returning eigenvalues, reduced-coordinate gradients, eigenvectors, and velocity matrices in the periodic gauge. It uses each node's reciprocal image nearest $\Gamma$, matching \textsc{Phonopy}'s convention for its nonperiodic nonanalytic correction in polar crystals. Negative eigenvalues denote unstable modes, and gradients come from dynamical-matrix derivatives. The example uses a \textsc{Phonopy} calculation \texttt{ph} with loaded force constants, frequencies in \si{\radian\per\pico\second}, and squared-frequency matrix queries. Callers may instead supply arrays directly without \textsc{Phonopy}.
\par\noindent\begin{minipage}{\linewidth}
\begin{Verbatim}[commandchars=\\\{\},frame=lines,bgcolor=ivory]
\PY{k+kn}{import}\PY{+w}{ }\PY{n+nn}{numpy}\PY{+w}{ }\PY{k}{as}\PY{+w}{ }\PY{n+nn}{np}
\PY{k+kn}{from}\PY{+w}{ }\PY{n+nn}{tres\PYZus{}serols}\PY{+w}{ }\PY{k+kn}{import} \PY{p}{(}
    \PY{n}{BlockOptions}\PY{p}{,} \PY{n}{phonopy\PYZus{}grid}\PY{p}{,} \PY{n}{phonon\PYZus{}dos}\PY{p}{,}
    \PY{n}{phonon\PYZus{}greens\PYZus{}matrix}\PY{p}{,}
\PY{p}{)}

\PY{n}{grid} \PY{o}{=} \PY{n}{phonopy\PYZus{}grid}\PY{p}{(}\PY{n}{ph}\PY{p}{,} \PY{p}{(}\PY{l+m+mi}{12}\PY{p}{,} \PY{l+m+mi}{12}\PY{p}{,} \PY{l+m+mi}{12}\PY{p}{)}\PY{p}{,} \PY{n}{chunk}\PY{o}{=}\PY{l+m+mi}{512}\PY{p}{)}
\PY{n}{omega} \PY{o}{=} \PY{l+m+mi}{2} \PY{o}{*} \PY{n}{np}\PY{o}{.}\PY{n}{pi} \PY{o}{*} \PY{n}{np}\PY{o}{.}\PY{n}{linspace}\PY{p}{(}\PY{l+m+mf}{0.1}\PY{p}{,} \PY{l+m+mf}{16.0}\PY{p}{,} \PY{l+m+mi}{32}\PY{p}{)}
\PY{n}{W\PYZus{}query} \PY{o}{=} \PY{n}{omega}\PY{o}{*}\PY{o}{*}\PY{l+m+mi}{2}
\PY{n}{blocks} \PY{o}{=} \PY{n}{BlockOptions}\PY{p}{(}\PY{n}{pair\PYZus{}max\PYZus{}depth}\PY{o}{=}\PY{l+m+mi}{1}\PY{p}{,}
                      \PY{n}{acoustic\PYZus{}max\PYZus{}depth}\PY{o}{=}\PY{l+m+mi}{2}\PY{p}{)}
\PY{n}{options} \PY{o}{=} \PY{n+nb}{dict}\PY{p}{(}\PY{n}{gamma\PYZus{}acoustic\PYZus{}radius}\PY{o}{=}\PY{l+m+mi}{2}\PY{p}{,} \PY{n}{blocks}\PY{o}{=}\PY{n}{blocks}\PY{p}{,}
               \PY{n}{num\PYZus{}threads}\PY{o}{=}\PY{l+m+mi}{4}\PY{p}{)}
\PY{n}{d} \PY{o}{=} \PY{n}{phonon\PYZus{}dos}\PY{p}{(}\PY{n}{grid}\PY{p}{,} \PY{n}{omega}\PY{p}{,} \PY{o}{*}\PY{o}{*}\PY{n}{options}\PY{p}{)}
\PY{n}{g} \PY{o}{=} \PY{n}{phonon\PYZus{}greens\PYZus{}matrix}\PY{p}{(}
    \PY{n}{grid}\PY{p}{,} \PY{n}{W\PYZus{}query}\PY{p}{,} \PY{n}{progress}\PY{o}{=}\PY{k+kc}{True}\PY{p}{,} \PY{o}{*}\PY{o}{*}\PY{n}{options}\PY{p}{,}
\PY{p}{)}
\PY{n}{G} \PY{o}{=} \PY{n}{g}\PY{o}{.}\PY{n}{pv} \PY{o}{\PYZhy{}} \PY{l+m+mi}{1}\PY{n}{j} \PY{o}{*} \PY{n}{np}\PY{o}{.}\PY{n}{pi} \PY{o}{*} \PY{n}{g}\PY{o}{.}\PY{n}{delta}
\end{Verbatim}

\end{minipage}\par\noindent
\texttt{BlockOptions} groups the settings for contact detection, subspace continuity, finite differences, and subdivision of joint blocks. The scalar depth remains a separate \texttt{max\_depth} argument. The acoustic option requires an isolated, continuous acoustic frame and raises \texttt{GammaIsolationError} if that check fails. Omitting it leaves the scalar/pair route, whose acoustic limit needs separate assessment. Results include the selected scalar and joint channels; \texttt{summary()} and \texttt{stats} describe that partition. The run records the acoustic frequencies supplied at $\Gamma$ before setting them to zero and warns when the discrepancy is significant. These diagnostics appear in run summaries and in the \texttt{notes} and \texttt{warnings} attributes of Python results. Library warnings in Python use \texttt{TresSerolsWarning}, a subclass of \texttt{UserWarning}. Progress callbacks identify stages and chunks and can cancel by raising an exception.

\Needspace{15\baselineskip}
For compiled applications, the \textsc{CMake} package exports the \texttt{tres\_serols::tres\_serols} target and, when enabled, the \texttt{tres\_serols::fortran} target. The C interface exposes array pointers, dimensions, and strides, returns status codes, and provides a thread-local error message. Variable-sized phonon results are accessed through opaque handles with explicit release functions. The higher-level Fortran module uses \texttt{iso\_c\_binding}, derived types for options and results, and optional status and message arguments. Its natural-order band arrays have shapes \texttt{(Na, Nb, Nc, n\_bands)} and \texttt{(3, Na, Nb, Nc, n\_bands)}; spectra place the query-energy axis first. Thus a Fortran caller can use its own arrays directly:
\par\noindent\begin{minipage}{\linewidth}
\begin{Verbatim}[commandchars=\\\{\},frame=lines,bgcolor=ivory]
\PY{k}{use }\PY{n+nb}{iso\PYZus{}c\PYZus{}binding}\PY{p}{,}\PY{+w}{ }\PY{k}{only}\PY{p}{:}\PY{+w}{ }\PY{k+kt}{c\PYZus{}double}
\PY{k}{use }\PY{n}{tres\PYZus{}serols}\PY{p}{,}\PY{+w}{ }\PY{k}{only}\PY{p}{:}\PY{+w}{ }\PY{n}{spectra\PYZus{}options\PYZus{}t}\PY{p}{,}\PY{+w}{ }\PY{n}{band\PYZus{}dos}

\PY{k+kt}{real}\PY{p}{(}\PY{k+kt}{c\PYZus{}double}\PY{p}{)}\PY{p}{,}\PY{+w}{ }\PY{k}{allocatable}\PY{+w}{ }\PY{k+kd}{::}\PY{+w}{ }\PY{n+nb}{count}\PY{p}{(}\PY{p}{:}\PY{p}{,}\PY{+w}{ }\PY{p}{:}\PY{p}{)}\PY{p}{,}\PY{+w}{ }\PY{n}{dos}\PY{p}{(}\PY{p}{:}\PY{p}{,}\PY{+w}{ }\PY{p}{:}\PY{p}{)}
\PY{k}{type}\PY{p}{(}\PY{n}{spectra\PYZus{}options\PYZus{}t}\PY{p}{)}\PY{+w}{ }\PY{k+kd}{::}\PY{+w}{ }\PY{k}{options}

\PY{k}{options}\PY{p}{\PYZpc{}}\PY{n}{degeneracy}\PY{+w}{ }\PY{o}{=}\PY{+w}{ }\PY{l+m+mf}{2.0\PYZus{}c\PYZus{}double}
\PY{k}{options}\PY{p}{\PYZpc{}}\PY{n}{num\PYZus{}threads}\PY{+w}{ }\PY{o}{=}\PY{+w}{ }\PY{l+m+mi}{4}
\PY{k}{call }\PY{n}{band\PYZus{}dos}\PY{p}{(}\PY{n}{values}\PY{p}{,}\PY{+w}{ }\PY{n}{gradients}\PY{p}{,}\PY{+w}{ }\PY{n}{energies}\PY{p}{,}\PY{+w}{ }\PY{n+nb}{count}\PY{p}{,}\PY{+w}{ }\PY{n}{dos}\PY{p}{,}\PY{+w}{ }\PY{k}{options}\PY{p}{)}
\end{Verbatim}

\end{minipage}\par\noindent
Here the input arrays have already been populated by the host program. C++ and Python report invalid inputs through exceptions; the Fortran interface can return the corresponding error to the caller. The test workflows cover \textsc{GCC}, \textsc{Clang}/\textsc{Flang}, and \textsc{Intel oneAPI}. Fast-math compiler options are unsupported because the root finders require standard floating-point semantics. Therefore, the build system selects the precise floating-point model for the Intel compilers.

Python releases its global interpreter lock during numerical calls. \textsc{OpenMP} distributes bands, cells, pyramids, or queries according to the path; callers should allocate thread counts explicitly when running independent calls concurrently. Contributions from cells are accumulated in fixed chunks, with a partition and summation order independent of the thread count. Projected weights and acoustic moments are also assembled in a fixed order. For a fixed build and machine, identical inputs, query lists, and batching produce numerical outputs that agree bit for bit across repeated runs and \textsc{OpenMP} thread counts. The C++ and Python tests, together with C and Fortran interface tests, check these contracts and assembly identities; the references in Sec.~\ref{S-app:reference-data} address numerical accuracy independently.

\clearpage
\bibliographystyle{elsarticle-num}
\bibliography{references}
\end{document}